\documentclass[%
 reprint,
nofootinbib,%
 amsmath,amssymb,
 aps,
floatfix,
]{revtex4-2}

\usepackage{graphicx}
\usepackage{dcolumn}
\usepackage{bm}
\usepackage{multirow}
\usepackage{hyperref}

\hypersetup{
    colorlinks = true,    
    linkcolor = blue,     
    citecolor = blue,     
    urlcolor = blue,      
}
\begin{document}

\preprint{APS/123-QED}

\title{\textbf{\textbf{Testing Dyonic Black Holes in Kalb–Ramond Gravity through Black Hole Shadows and Photon Rings}}}

\author{
  Chengzhen Li$^{1}$,
  Meirong Tang$^{1}$,
  Zhaoyi Xu$^{1}$\thanks{Corresponding author: zyxu@gzu.edu.cn }
}
\email{zyxu@gzu.edu.cn(corresponding author) }

\affiliation{$^{1}$ College of Physics, Guizhou University, Guiyang, Guizhou 550025, China}

\date{\today}

\begin{abstract}
We investigate the geometry and observable features of a static, spherically symmetric dyonic black hole in Lorentz-symmetry-breaking Kalb–Ramond (KR) gravity. The solution is characterized by the Lorentz-symmetry-breaking parameter \(\ell\) and the electric and magnetic charges \(Q\) and \(p\). We trace null geodesics backward from an observer’s image plane and distinguish direct, lensing, and photon-ring contributions by the number of intersections with the accretion disk. The corresponding transfer functions, observed intensity profiles, and two-dimensional images are calculated for three phenomenological disk-emission models. We examine the dependence of the photon-sphere radius, critical impact parameter, and image morphology on the three parameters. We also compare the model predictions with the Event Horizon Telescope (EHT) shadow-diameter estimates for M87* and Sgr A*. Conditional constraints are derived through single-parameter scans and a three-dimensional Markov chain Monte Carlo (MCMC) analysis. In the parameter ranges considered, increasing \(\ell\), \(|Q|\), or \(|p|\) reduces the photon-sphere, event-horizon, and innermost stable circular orbit radii. The mass-normalized shadow diameter, however, decreases with increasing \(|Q|\) and \(|p|\), whereas it increases with \(\ell\). The posterior distribution places the general-relativistic limit \(\ell=0\) within the \(1\sigma\) credible interval. The current EHT shadow-diameter measurements provide only weak constraints on the electric and magnetic charges. Our analysis shows how Lorentz-symmetry-breaking and the two charge parameters jointly influence the photon-ring structure and optical appearance of the black hole, offering theoretical predictions that may be tested with future high-resolution observations.

\end{abstract}

\maketitle
\section{Introduction}
\label{sec:level1}

Black holes, regarded as astrophysical systems of an extreme nature within general relativity (GR), serve as natural laboratories for investigating the fundamental laws of physics under strong gravitational conditions, where spacetime geometry is highly curved. Although GR has been subjected to numerous precise tests under weak-field conditions, including those conducted within the Solar System \cite{ref1,ref2,ref3,ref4}, the spacetime structure close to the event horizon, where the gravitational field is strong, may exhibit significant deviations from its predictions \cite{ref5,ref6,ref7,ref8}. In 2019, the EHT Collaboration released the first image of M87$^*$, revealing the supermassive black hole residing at the center of the giant elliptical galaxy M87 \cite{ref9,ref10,ref11}. Subsequently, high-resolution images of Sgr A$^*$ were released in 2022; this object is the supermassive black hole residing at the center of the Milky Way \cite{ref12,ref13,ref14}. These images revealed ring-like emission structures and central brightness depressions on scales comparable to the event horizons. They provide important observational evidence for the existence of black hole shadows and open up the possibility of probing the spacetime geometry near black holes and testing strong-field gravitational theories through shadow measurements and the fine structures of photon rings that may be embedded within them.

Photon rings are important observational features of null-geodesic dynamics in the strong-gravity regime. As the impact parameter of a photon approaches its critical value, the photon can orbit the black hole multiple times before escaping to infinity, thereby producing higher-order image features in the presence of emitting sources such as accretion flows \cite{ref15,ref16,ref89,ref91,ref92}. The geometric properties of photon rings are primarily determined by the spacetime geometry of the black hole and are relatively insensitive to the specific emission models of the accretion flow. By contrast, their observed intensities depend more strongly on the radiative properties of the accretion flow \cite{ref15,ref17,ref93}. In recent years, photon rings have been used to constrain the parameters of various non-Kerr black holes, including hairy black holes \cite{ref18,ref19}, parametrized Schwarzschild black holes \cite{ref20}, and more general stationary, axisymmetric black holes \cite{ref21}. Some studies have further explored the possibility of testing the no-hair theorem through photon-ring observations \cite{ref19}. Meanwhile, the theoretical properties of photon rings have also been systematically investigated \cite{ref22,ref23}. 

On the observational side, Broderick et al. \cite{ref24} analyzed the 2017 EHT observations of M87$^*$ using a hybrid imaging approach that combines a geometric narrow-ring model with flexible image-reconstruction components. They extracted a narrow ring-like emission component consistent with the expected properties of the first-order photon ring and interpreted it as a secondary image produced by gravitational lensing. Exploring photon rings can advance fundamental physics by providing observational signatures for testing GR and various modified theories of gravity \cite{ref25,ref26,ref27,ref94}, thereby potentially improving our understanding of gravity under extreme conditions. As an important feature of black holes, theoretical modeling of photon rings provides a valuable framework for testing gravitational theories \cite{ref28}, while also offering a means of investigating strong gravitational lensing and accretion-disk physics in the vicinity of black holes. Therefore, photon rings provide an ideal probe for investigating Lorentz-symmetry-breaking effects in KR gravity.

Lorentz-symmetry-breaking is considered a possible low-energy effective phenomenon arising in certain theories of quantum gravity, such as string theory \cite{ref29,ref30,ref31}. The Standard-Model Extension (SME) offers a systematic effective field theory framework to describe Lorentz-symmetry-breaking effects \cite{ref32,ref33,ref34}. Within this theoretical framework, the KR antisymmetric rank-two tensor field can develop a nonvanishing vacuum expectation value, consequently triggering spontaneous Lorentz-symmetry-breaking and modifying gravitational dynamics through nonminimal couplings \cite{ref35,ref36,ref37,ref38,ref95}. Recent studies of black hole solutions in KR gravity have explored several configurations, such as static spherically symmetric black holes \cite{ref37,ref38,ref39}, slowly rotating black holes \cite{ref40,ref41}, and charged black holes \cite{ref39,ref42}. These studies have examined various aspects, including black hole geometry, geodesic motion, and thermodynamic phase transitions. However, systematic investigations of the optical appearance of dyonic KR black holes under illumination by thin accretion disks remain limited, particularly with regard to the fine structures of photon rings and their observed intensities.

Although magnetic monopoles have not yet been experimentally detected within the Standard Model, their existence is theoretically motivated by grand unified theories (GUTs) \cite{ref43,ref44,ref45} and string theory \cite{ref46,ref47,ref48,ref49}. In KR gravity models that allow for magnetic charge, investigating dyonic black holes is not only a natural extension of studies of electrically charged black hole solutions, but also provides theoretical predictions for possible magnetic-charge effects that may be probed by future observations.

In Ref. \cite{ref50}, Lin et al. derived an exact static and spherically symmetric dyonic black hole solution in the framework of Lorentz-symmetry-breaking KR gravity. Their analysis also provided analytical expressions for the photon-sphere radius, black hole shadow radius, and innermost stable circular orbit (ISCO). Ahmed et al. \cite{ref51} further extended this dyonic KR black hole solution by incorporating a Letelier cloud of strings and investigated its quasinormal modes (QNMs), constraints from quasi-periodic oscillations (QPOs) and EHT shadow observations, as well as its thermodynamic properties. However, neither of these studies addressed the fine structures of photon rings, transfer functions, or observed intensity distributions for black holes illuminated by accretion disks. Building on the dyonic black hole solution in KR gravity presented in Ref. \cite{ref50}, the present work systematically investigates the optical appearance of thin accretion disks and derives observational constraints on the model parameters using EHT data. We employ backward ray tracing, following approaches adopted in previous studies of Minkowski-deformed hairy black holes \cite{ref19} and Konoplya–Zhidenko parametrized black holes \cite{ref28}. This numerical technique is widely used in black hole imaging studies \cite{ref15,ref52,ref53,ref54} and enables us to obtain photon-ring structures and optical images of dyonic KR black holes under different accretion-disk emission models.

Compared with previous studies \cite{ref40,ref51,ref55,ref56,ref57}, the contributions of this work can be summarized in two main aspects. First, regarding the objects under investigation, previous studies have focused on shadow deformations of slowly rotating KR black holes \cite{ref40}, the optical appearance of thin accretion disks around purely electrically charged KR black holes \cite{ref55}, and the effects of plasma on the imaging of KR black holes \cite{ref56}. In contrast, the present work extends the investigation to dyonic KR black holes and systematically examines how the inclusion of the magnetic charge parameter \(p\), together with the electric charge \(Q\), affects the fine structures and imaging features of photon rings. Compared with purely electrically charged models, the dyonic model provides an additional degree of freedom for exploring the influence of magnetic charge on photon-ring structures and related observational signatures, thereby offering a theoretical framework for investigating possible magnetic-charge effects.

Second, regarding the research content and methodology, unlike Ref. \cite{ref40}, which investigated shadows of rotating black holes, and Ref. \cite{ref57}, which considered charged rotating black holes, this work focuses on static, spherically symmetric dyonic black holes. We systematically analyze the effects of the Lorentz-symmetry-breaking parameter \(\ell\), electric charge \(Q\), and magnetic charge \(p\) on the transfer functions and observed intensity distributions, and compare how these parameters modify the optical features of the resulting images. Although Ref. \cite{ref55} employed a backward ray-tracing approach and transfer-function formalism similar to those used here, its investigation was restricted to purely electrically charged black holes and did not include the magnetic charge degree of freedom or systematically compare the effects of both charges on the observed intensity distributions. In addition, the calculations of the redshift factor, observed intensity, and shadow diameter in the present work incorporate the modifications associated with the non-asymptotically flat spacetime induced by Lorentz-symmetry-breaking. In this way, these corrections are consistently taken into account in the calculation of the relevant observables. Although Ref. \cite{ref56} discussed the effects of plasma and accretion models on black hole imaging, it did not investigate the dyonic parameter space or the fine structures of photon rings. Compared with Ref. \cite{ref51}, the present work does not include a Letelier cloud of strings or address QPOs and thermodynamic properties. Instead, it focuses on the photon-ring structures, transfer functions, and two-dimensional optical appearance of dyonic black holes illuminated by thin accretion-disk emission models.

Furthermore, existing constraints on the Lorentz-symmetry-breaking parameter \(\ell\) in KR gravity have been obtained from both weak-field tests, including classical Solar System experiments and Gravity Probe B (GP-B) \cite{ref41,ref58}, and strong-field probes, such as the orbital motion of the S2 star and EHT black hole shadow observations \cite{ref55,ref57,ref59}. The resulting constraints can differ by more than ten orders of magnitude, depending on the observational method and physical regime considered. Moreover, most existing strong-field constraints have been derived for neutral or purely electrically charged KR black holes \cite{ref37,ref38,ref39,ref50,ref55}, while the influence of the magnetic charge \(p\) has rarely been investigated systematically. Therefore, after deriving constraints on the parameters of dyonic KR black holes, we compare our results with those obtained in previous studies and summarize the corresponding constraint ranges for the relevant parameters.

The remainder of this paper is organized as follows. In Sec.~\ref{sec:level2}, working in the \(\Lambda=0\) case, we start from the metric of a dyonic KR black hole and calculate its basic properties, including the event-horizon radius, photon-sphere radius, critical impact parameter, and ISCO. In Sec.~\ref{sec:level3}, we derive the null-geodesic equations, classify the geodesics according to their winding numbers, and plot the corresponding null-geodesic trajectories for different parameter values. In Sec.~\ref{sec:level4}, we adopt three phenomenological accretion-disk emission models, characterized by quadratic-power-law decay, cubic-power-law decay, and slow decay, respectively. By combining backward ray tracing with the transfer-function formalism, we calculate the total observed intensity \(I_{\mathrm{obs}}(b)\) and simulate two-dimensional optical images. We also use the EHT shadow-diameter data for M87$^*$ and Sgr A$^*$ to obtain conditional constraints through single-parameter scans, followed by a joint three-dimensional MCMC analysis to derive the joint posterior distributions of \(\ell\), \(Q\), and \(p\). In Sec.~\ref{sec:level5}, we discuss the potential of photon rings as probes of Lorentz-symmetry-breaking gravity and outline possible directions for future research. Throughout this work, we adopt geometrized units with \(c=G=1\), set the black hole mass to \(M=1\), and use the metric signature \((-,+,+,+)\).

\section{The Dyonic Black Hole Solution in KR Gravity}
\label{sec:level2}

An exact static and spherically symmetric dyonic black hole solution was obtained in Ref. \cite{ref50} through the introduction of a nonminimal coupling between the KR field and the electromagnetic field, with the black hole carrying both electric and magnetic charges, within the framework of Lorentz-symmetry-breaking KR gravity. More specifically, the dyonic solution in Ref. \cite{ref50} is obtained under specific nonminimal coupling conditions between the Kalb–Ramond and electromagnetic fields. In the notation of Ref. \cite{ref50}, these conditions are
\begin{equation}
\gamma_1+\gamma_2=\frac{\xi}{2},
\qquad
\gamma_2=\frac{\xi}{2B^2\xi-2},
\end{equation}
where \(\gamma_1\) and \(\gamma_2\) characterize the nonminimal electromagnetic couplings, \(\xi\) is the nonminimal gravitational coupling constant, and \(B\) denotes the norm parameter of the Kalb–Ramond vacuum expectation value. We adopt the same normalization convention as Ref. \cite{ref50} and define the dimensionless Lorentz-symmetry-breaking parameter by
\begin{equation}
\ell\equiv\frac{\xi B^2}{2}.
\end{equation} 
Taking the cosmological constant to be zero, \(\Lambda=0\), and assuming that the KR field is governed by a quadratic self-interaction potential, namely,
\begin{equation}
V = \frac{1}{2}\lambda X^2,
\label{eq:potential}
\end{equation}
where \(\lambda\) denotes a Lagrange multiplier, the line element corresponding to the dyonic black hole solution takes the following form
\begin{equation}
ds^2 = -F(r)dt^2 + \frac{dr^2}{F(r)} + r^2 \left( d\theta^2 + \sin^2\theta d\phi^2 \right),
\label{eq:metric}
\end{equation}
with
\begin{equation}
F(r) = \frac{1}{1-\ell} - \frac{2M}{r} + \frac{Q^2}{(1-\ell)^2 r^2} + \frac{p^2}{(1-2\ell)r^2}.
\label{eq:metric_function}
\end{equation}
Here, \(M\) denotes the mass parameter of the black hole, while \(Q\) and \(p\) represent the electric and magnetic charges, respectively. The parameter \(\ell\) quantifies the degree of Lorentz-symmetry breaking induced by the nonminimal coupling between the KR field and gravity \cite{ref50}.

It can be seen from Eq. \eqref{eq:metric_function} that, in the limit \(r \to \infty\), the metric function approaches \(F(r) \to \frac{1}{1-\ell} \neq 1\). This indicates that the spacetime is no longer asymptotically flat, i.e., it does not approach Minkowski spacetime asymptotically. This departure from asymptotic flatness is a direct consequence of the Lorentz-symmetry-breaking parameter \(\ell\). When \(\ell=0\), with \(Q \neq 0\) and \(p \neq 0\), the metric reduces to that of a dyonic Reissner–Nordström black hole. In the limit \(\ell=Q=p=0\), it further reduces to the Schwarzschild solution. Although Ref. \cite{ref50} considers both the \(\Lambda=0\) and \(\Lambda\neq 0\) cases, the present work is restricted to \(\Lambda=0\) and massless photons \((\varepsilon=0)\). The cases with \(\Lambda\neq 0\) and massive particles are beyond the scope of this work.

The event horizon is a key geometric structure characterizing the strong gravitational field of a black hole. The event-horizon radius \(r_h\) is determined by the positive roots of \(F(r)=0\). Substituting Eq. \eqref{eq:metric_function} into this condition yields the quadratic equation
\begin{equation}
\frac{1}{1-\ell}r_h^2 - 2Mr_h + \frac{Q^2}{(1-\ell)^2} + \frac{p^2}{1-2\ell} = 0.
\label{eq:horizon_quadratic}
\end{equation}
The condition for the existence of real roots is
\begin{equation}
M^2 \geq \frac{1}{1-\ell} \left[ \frac{Q^2}{(1-\ell)^2} + \frac{p^2}{1-2\ell} \right],
\label{eq:real_root_condition}
\end{equation}
where equality corresponds to an extremal black hole.

\begin{figure*}[t]
    \centering

    \begin{minipage}[t]{0.48\textwidth}
        \centering
        \includegraphics[width=\linewidth]{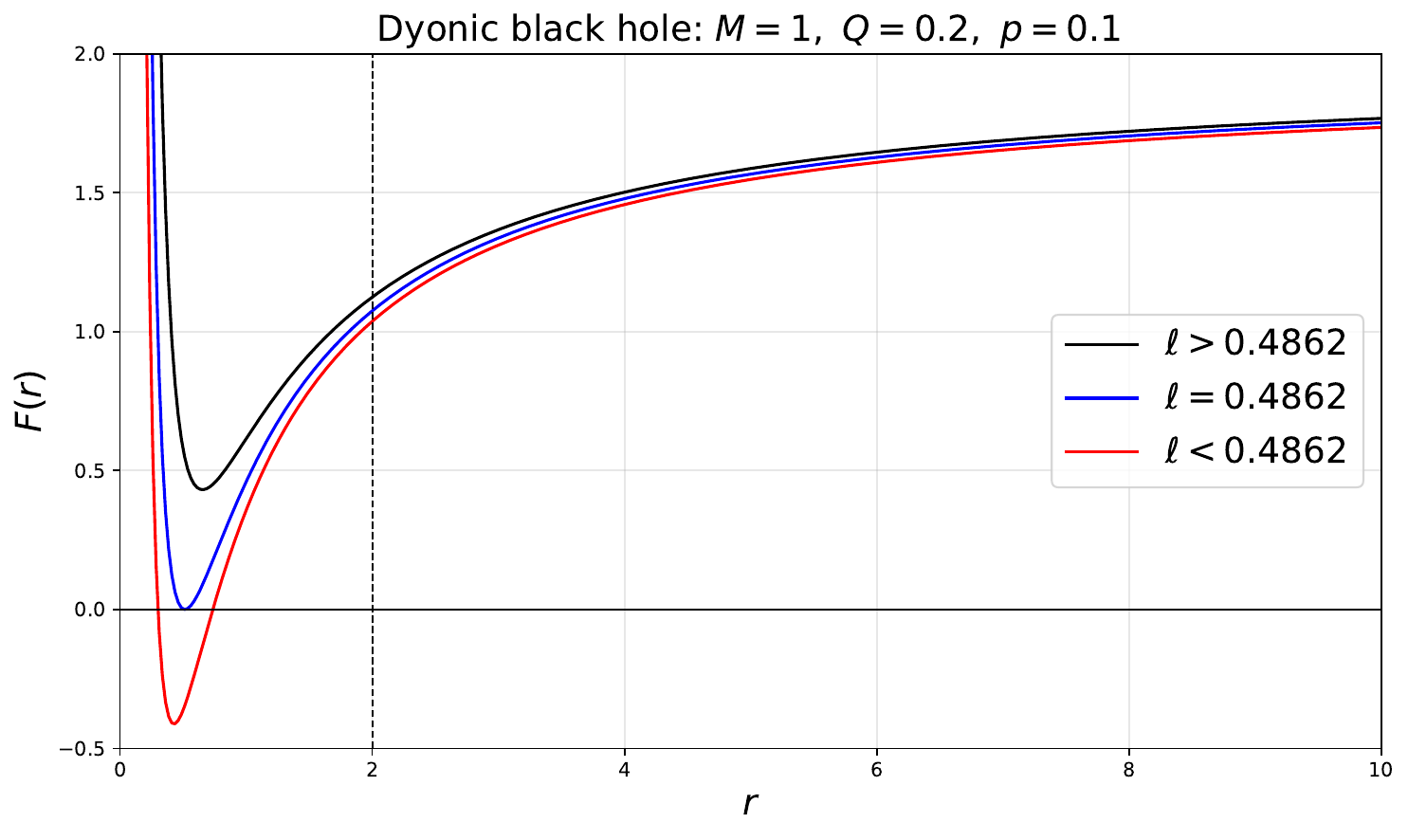}

        \makebox[\linewidth][c]{(a)}
    \end{minipage}
    \hfill
    \begin{minipage}[t]{0.48\textwidth}
        \centering
        \includegraphics[width=\linewidth]{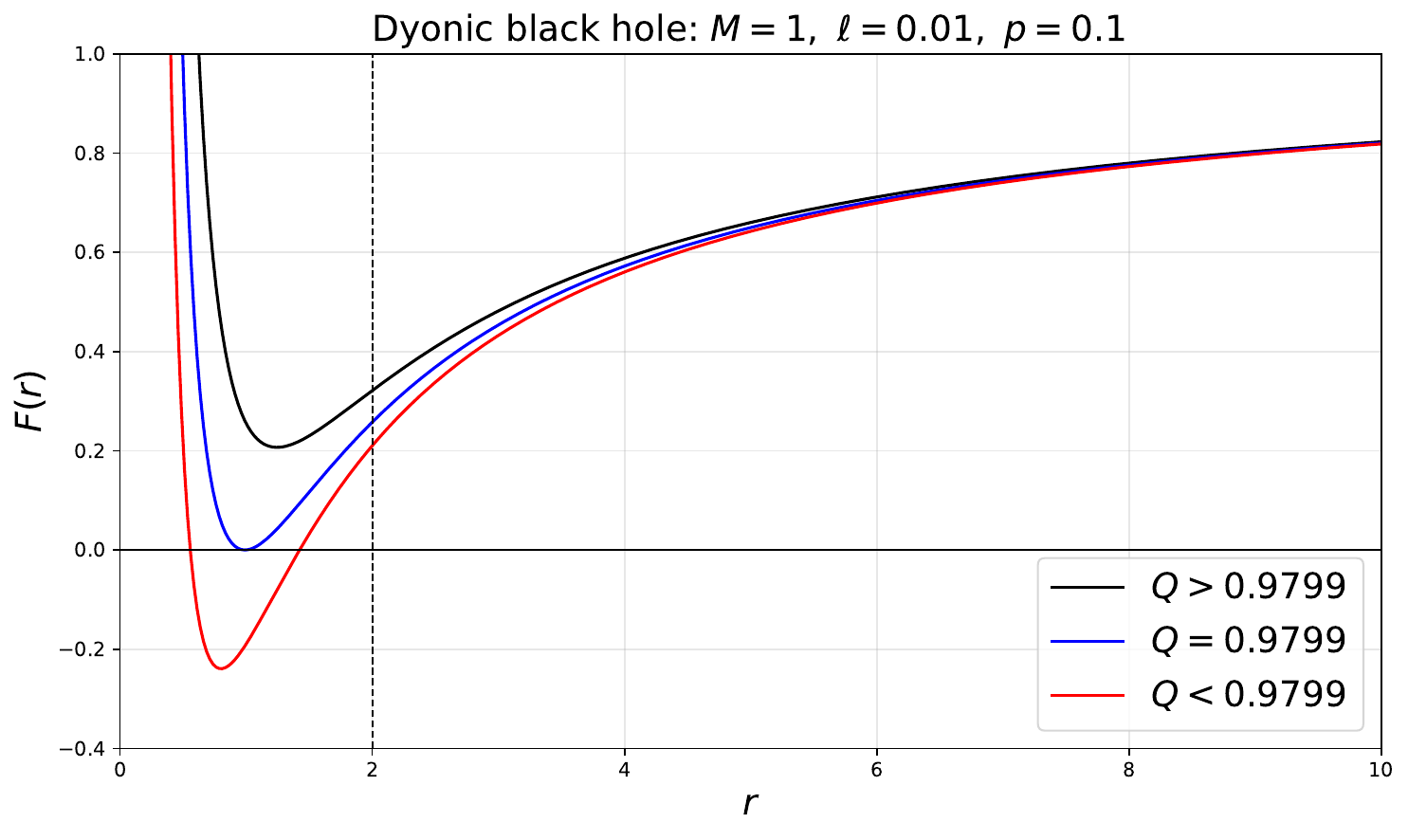}

        \makebox[\linewidth][c]{(b)}
    \end{minipage}

    \vspace{0.8em}

    \begin{minipage}[t]{0.48\textwidth}
        \centering
        \includegraphics[width=\linewidth]{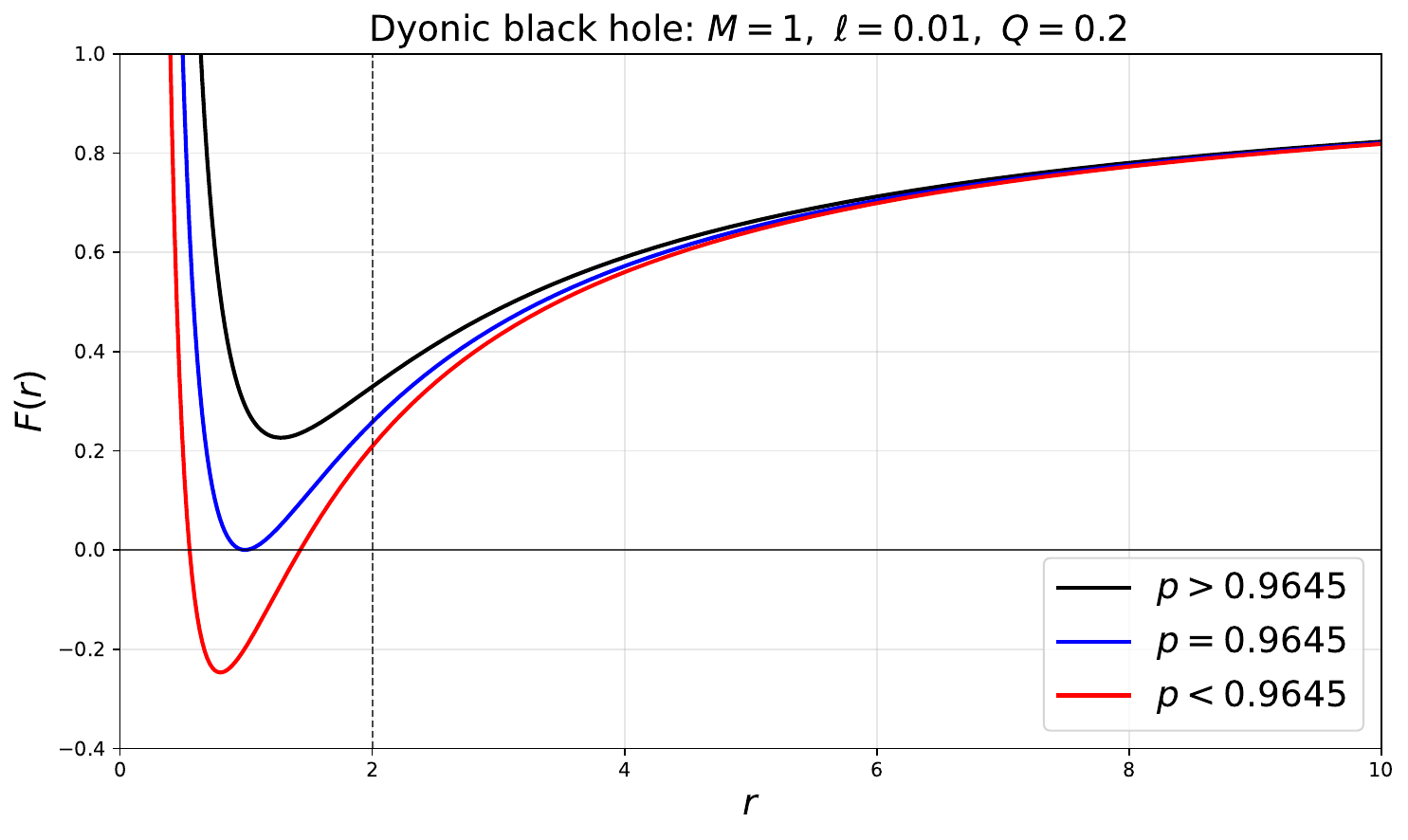}

        \makebox[\linewidth][c]{(c)}
    \end{minipage}

    \caption{The metric function \(F(r)\) for different values of the model parameters: (a) varying the Lorentz-symmetry-breaking parameter \(\ell\), with \(Q=0.2\) and \(p=0.1\) fixed; (b) varying the electric charge \(Q\), with \(\ell=0.01\) and \(p=0.1\) fixed; and (c) varying the magnetic charge \(p\), with \(\ell=0.01\) and \(Q=0.2\) fixed.}
    \label{fig:F_r_curves}
\end{figure*}

It is worth emphasizing that the allowed values of the Lorentz-symmetry-breaking parameter \(\ell\) can differ significantly across observational scales. In the weak-field regime, Solar System experiments, such as the perihelion precession of Mercury and the deflection of light, impose very stringent constraints, limiting \(\ell\) to the order of \(10^{-10}\) \cite{ref38,ref58}. However, in the strong-field regime near black holes, the constraints obtained from existing EHT shadow observations are considerably weaker. For instance, the study of purely electrically charged KR black holes in Ref. \cite{ref55} showed that the EHT data allow \(\ell\) to lie within the interval \([-0.142,\,0.047]\). Therefore, to clearly illustrate the potential effects of Lorentz-symmetry-breaking on photon rings and shadow structures in the strong-field regime, we adopt \(\ell=0.01\) and \(0.02\) as phenomenological illustrative values. Although these values are much larger than those allowed by weak-field experiments, they lie within the parameter range permitted by current EHT strong-field observations. Their purpose is to enhance and illustrate the effects of the model parameter, rather than to represent realistic values consistent with weak-field experimental constraints. This approach is consistent with that adopted in previous strong-field tests, such as Ref. \cite{ref55}. Furthermore, since the magnetic-charge term in the metric function contains the factor \((1-2\ell)^{-1}\), the value \(\ell=1/2\) must be excluded. Requiring this term to retain its conventional positive sign further gives \(\ell<1/2\). All illustrative parameter values adopted in this work satisfy this condition.

For the values of \(Q\) and \(p\), the existence of a black hole event horizon, i.e., the existence of positive real roots of \(F(r)=0\), must be ensured. For \(M=1\) and \(\ell=0.01\), the parameters must satisfy the condition obtained from Eq. \eqref{eq:real_root_condition}
\begin{equation}
\frac{Q^2}{(1-\ell)^2} + \frac{p^2}{1-2\ell} \leq M^2(1-\ell).
\label{eq:param_condition}
\end{equation}
Therefore, in the following analysis, we choose \(Q=(0.2,\,0.4,\,0.6)\) and \(p=(0.1,\,0.3,\,0.5)\). These values satisfy Eq. \eqref{eq:param_condition} and allow us to investigate how the metric function changes as the electric and magnetic charges are varied independently.

We investigate the effects of the three model parameters, \(\ell\), \(Q\), and \(p\), on the metric function. For different choices of these parameters, the metric function takes the following forms.

First, fixing \(Q=0.2\) and \(p=0.1\), while varying the Lorentz-symmetry-breaking parameter \(\ell\), we obtain
\begin{equation}
F(r) = \frac{1}{1-\ell} - \frac{2}{r} + \frac{1}{100 r^2} \left[ \frac{4}{(1-\ell)^2} + \frac{1}{1-2\ell} \right],
\label{eq:F_l_change}
\end{equation}
Next, fixing \(\ell=0.01\) and \(p=0.1\), while varying the electric charge \(Q\), the metric function becomes
\begin{equation}
F(r) = \frac{1}{0.99} - \frac{2}{r} + \frac{Q^2}{(0.99 r)^2} + \frac{1}{98 r^2}.
\label{eq:F_Q_change}
\end{equation}
Finally, fixing \(\ell=0.01\) and \(Q=0.2\), while varying the magnetic charge \(p\), we obtain
\begin{equation}
F(r) = \frac{1}{0.99} - \frac{2}{r} + \frac{0.04}{(0.99 r)^2} + \frac{p^2}{0.98 r^2}.
\label{eq:F_p_change}
\end{equation}

To illustrate the dependence of the metric function on these parameters, we fix the black hole mass at \(M=1\) and vary the Lorentz-symmetry-breaking parameter \(\ell\), the electric charge \(Q\), and the magnetic charge \(p\) separately. The corresponding profiles of \(F(r)\) are plotted in Figure ~\ref{fig:F_r_curves}.

By solving \(F(r_h)=0\) for the black hole spacetime under consideration, we can determine the locations of its event horizons. We find that, as each of the three parameters varies within a certain range, three distinct cases can occur. When the discriminant of the quadratic equation \(F(r_h)=0\) is positive, there are two distinct roots, corresponding to the red curves. According to the standard description of black hole horizons in general relativity, the smaller root \(r_-\) represents the Cauchy (inner) horizon, which is a null hypersurface associated with the causal structure of the spacetime. The larger root \(r_+\) represents the event (outer) horizon, which constitutes the classical boundary beyond which no signal can escape to infinity. When the discriminant of \(F(r_h)=0\) vanishes, the two horizons coincide, corresponding to an extremal black hole, as represented by the blue curves. If there are no real roots, the spacetime contains a naked singularity, as represented by the black curves. Since the parameter values corresponding to the latter two cases are relatively large and lie outside the parameter ranges considered in the constraints discussed above, we do not investigate these cases further in this work.

From the figure, we observe that, for the two cases in which an event horizon exists, the outer-horizon radius decreases monotonically as \(\ell\), \(Q\), and \(p\) approach their respective critical values for extremality, with the other parameters held fixed. These critical values are approximately \(\ell_{\mathrm{ext}} \simeq0.48620\), \(Q_{\mathrm{ext}} \simeq 0.9799\), and \(p_{\mathrm{ext}} \simeq 0.9645\), respectively. At each critical value, the inner and outer horizons coincide. Beyond the corresponding critical value, no positive real roots exist, and the black hole event horizon disappears. These features directly affect the subsequent properties of the photon sphere and black hole shadow.

\section{Photon Trajectories and Effective Potential around Dyonic Black Holes}
\label{sec:level3}

\subsection{\label{sec:leve3.1}Null Geodesic Equations and Effective Potential}

To investigate photon motion in the vicinity of a dyonic black hole, we obtain the equations of motion and examine the corresponding effective potential. Starting from the Lagrangian, we proceed by employing the conserved quantities and suitable variable transformations. The photon motion is governed by the Lagrangian
\begin{align}
\mathcal{L} &= \frac{1}{2} g_{\mu\nu} \dot{x}^\mu \dot{x}^\nu 
\notag\\
&\quad
= \frac{1}{2} \left[ -F(r)\dot{t}^2 + \frac{\dot{r}^2}{F(r)} + r^2 \left( \dot{\theta}^2 + \sin^2\theta \dot{\phi}^2 \right) \right],
\label{eq:Lagrangian}
\end{align}
where a dot denotes differentiation with respect to the affine parameter \(\lambda\). As the metric does not depend explicitly on the coordinates \(t\) and \(\phi\), these coordinates are cyclic, and the corresponding canonical momenta are conserved. The canonical momenta are given by
\begin{align}
p_t &= \frac{\partial \mathcal{L}}{\partial \dot{t}} = -F(r)\dot{t}, \label{eq:pt} \\
p_\phi &= \frac{\partial \mathcal{L}}{\partial \dot{\phi}} = r^2 \sin^2\theta \dot{\phi}, \label{eq:pphi} \\
p_r &= \frac{\partial \mathcal{L}}{\partial \dot{r}} = \frac{\dot{r}}{F(r)}, \label{eq:pr} \\
p_\theta &= \frac{\partial \mathcal{L}}{\partial \dot{\theta}} = r^2 \dot{\theta}. \label{eq:ptheta}
\end{align}

Owing to the spherical symmetry of spacetime, we can restrict the photon motion to the equatorial plane without loss of generality, taking \(\theta=\pi/2\) and \(\dot{\theta}=0\). This restriction leaves the physical conclusions unchanged, because any geodesic can be transformed onto the equatorial plane through an appropriate rotation of the coordinate system.

Applying the Euler–Lagrange equations,\(\frac{d}{d\lambda}\frac{\partial \mathcal{L}}{\partial \dot{x}^\mu}= \frac{\partial \mathcal{L}}{\partial x^\mu},\)
to the cyclic coordinates \(t\) and \(\phi\), we obtain
\begin{equation}
\frac{d p_t}{d\lambda} = \frac{\partial \mathcal{L}}{\partial t} = 0, \qquad \frac{d p_\phi}{d\lambda} = \frac{\partial \mathcal{L}}{\partial \phi} = 0.
\label{eq:conserved_momenta}
\end{equation}
These relations yield two conserved quantities: the energy \(E\) and the angular momentum \(L\), defined as
\begin{equation}
E = -p_t = F(r)\dot{t},
\label{eq:energy}
\end{equation}
\begin{equation}
L = p_\phi = r^2\dot{\phi}.
\label{eq:angular_momentum}
\end{equation}
Here, \(E=-p_t\) and \(L=p_\phi\) represent the conserved quantities corresponding to time-translation symmetry and axial symmetry, respectively. As the spacetime considered in this work does not satisfy the standard asymptotic flatness condition, \(E\) should not be directly identified with the photon frequency measured by a static observer at infinity. Its relation to the photon energy measured by a local observer must instead be established through the observer's four-velocity.

On the other hand, photons propagate along null geodesics, for which \(\mathcal{L}=0\). Substituting Eqs. \eqref{eq:energy} and \eqref{eq:angular_momentum} into Eq. \eqref{eq:Lagrangian}, and restricting the motion to the equatorial plane (\(\theta=\pi/2\), \(\dot{\theta}=0\)), we obtain
\begin{equation}
-F(r)\dot{t}^2 + \frac{\dot{r}^2}{F(r)} + r^2\dot{\phi}^2 = 0.
\label{eq:null_geodesic}
\end{equation}
Substituting \(\dot{t}=E/F(r)\) and \(\dot{\phi}=L/r^2\) into Eq. \eqref{eq:null_geodesic}, we arrive at the radial equation of motion for photons,
\begin{equation}
-\frac{E^2}{F(r)} + \frac{\dot{r}^2}{F(r)} + \frac{L^2}{r^2} = 0,
\label{eq:radial_eq_unorganized}
\end{equation}
which can be rearranged as
\begin{equation}
\dot{r}^2 + \frac{L^2}{r^2}F(r) = E^2.
\label{eq:radial_eq}
\end{equation}
This equation describes the evolution of the radial coordinate \(r\) along the affine parameter \(\lambda\) and takes a form analogous to the energy conservation equation in classical mechanics.

To relate the radial motion to the angular motion, we introduce the azimuthal angle \(\phi\) as the independent variable instead of the affine parameter \(\lambda\). From Eq. \eqref{eq:angular_momentum}, we have \(\dot{\phi}=L/r^2\), and hence
\begin{equation}
\dot{r} = \frac{dr}{d\phi}\dot{\phi} = \frac{dr}{d\phi}\frac{L}{r^2}.
\label{eq:dr_dphi}
\end{equation}
Substituting Eq. \eqref{eq:dr_dphi} into Eq. \eqref{eq:radial_eq}, we obtain
\begin{equation}
\left( \frac{dr}{d\phi} \right)^2 \frac{L^2}{r^4} + \frac{L^2}{r^2}F(r) = E^2.
\label{eq:eq_3_13}
\end{equation}
We now define the impact parameter \(b=L/E\) as the quotient of the photon's conserved angular momentum and conserved energy. This orbital parameter characterizes distinct null geodesics. For an asymptotically flat spacetime, \(b\) may be interpreted as the distance of closest approach of a light ray to the black hole center, as measured at infinity. It is worth noting that the KR spacetime considered in this work does not satisfy the standard asymptotic flatness condition. Accordingly, \(b\) is used here to denote the impact parameter defined through the ratio of the conserved quantities; its connection with the projected distance measured by a distant observer must be established in a local observer frame. Substituting \(b\) into Eq. \eqref{eq:eq_3_13} and rearranging, we obtain
\begin{equation}
\left( \frac{dr}{d\phi} \right)^2 = \frac{E^2 r^4}{L^2} - r^2 F(r) = \frac{r^4}{b^2} - r^2 F(r).
\label{eq:eq_3_14}
\end{equation}
To simplify the equation further, we introduce the variable \(u=1/r\), so that
\begin{equation}
\frac{dr}{d\phi} = -\frac{1}{u^2}\frac{du}{d\phi}, \qquad r^2 = \frac{1}{u^2}, \qquad r^4 = \frac{1}{u^4}.
\label{eq:variable_substitution}
\end{equation}
Substituting these relations into Eq. \eqref{eq:eq_3_14}, we find
\begin{equation}
\frac{1}{u^4} \left( \frac{du}{d\phi} \right)^2 = \frac{1}{b^2 u^4} - \frac{1}{u^2} F\left(\frac{1}{u}\right).
\label{eq:eq_3_16}
\end{equation}
Multiplying both sides by \(u^4\), we arrive at the standard null geodesic equation
\begin{equation}
\left( \frac{du}{d\phi} \right)^2 = \frac{1}{b^2} - u^2 F\left(\frac{1}{u}\right).
\label{eq:standard_null_geodesic}
\end{equation}
This equation completely specifies the trajectory of a photon confined to the equatorial plane. Its physical significance can be understood as follows: the first term on the right, \(1/b^2\), plays the role of the photon's total energy, which is fixed by the impact parameter, whereas the second term, \(u^2 F(1/u)\), can be interpreted as the effective potential. The difference between these two terms determines the photon's radial motion. When the right side of the equation vanishes, the photon reaches a radial turning point, corresponding to \(b>b_{\mathrm{ph}}\). For \(b<b_{\mathrm{ph}}\), the photon plunges directly through the event horizon. When the right-hand side is positive, radial motion is allowed. Furthermore, Eq. \eqref{eq:standard_null_geodesic} naturally motivates the definition of the effective potential
\begin{equation}
V_{\mathrm{eff}}(u) = u^2 F\left(\frac{1}{u}\right),
\label{eq:Veff_u}
\end{equation}
in terms of which the null geodesic equation can be written as
\begin{equation}
\left(\frac{du}{d\phi}\right)^2 = \frac{1}{b^2} - V_{\mathrm{eff}}(u).
\label{eq:null_geodesic_simplified}
\end{equation}

\begin{figure*}[t]
    \centering

    \begin{minipage}[t]{0.48\linewidth}
        \centering
        \includegraphics[width=\linewidth]{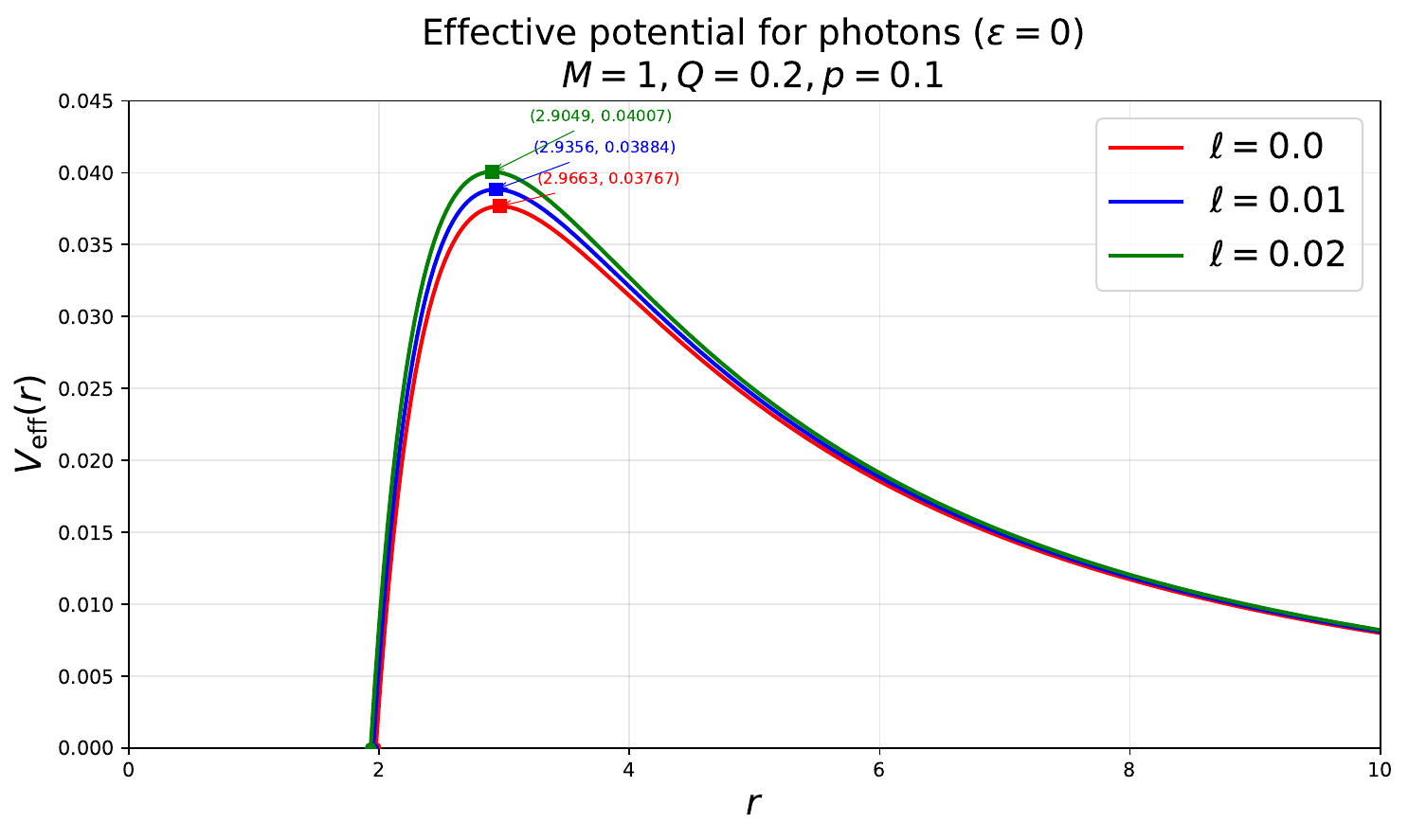}
        \makebox[\linewidth][c]{(a)}
    \end{minipage}
    \hfill
    \begin{minipage}[t]{0.48\linewidth}
        \centering
        \includegraphics[width=\linewidth]{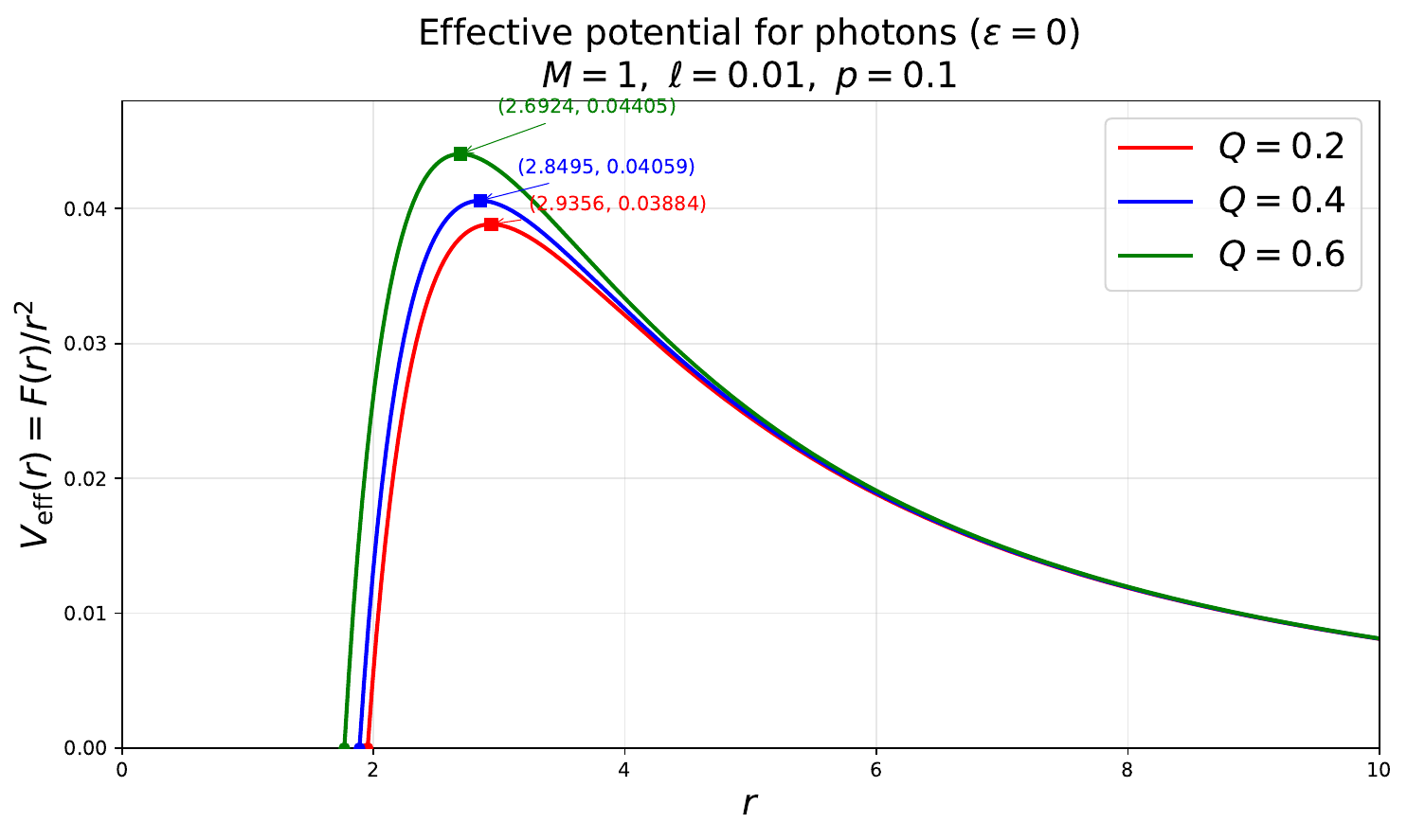}
        \makebox[\linewidth][c]{(b)}
    \end{minipage}

    \vspace{0.1em}

    \begin{minipage}[t]{0.48\linewidth}
        \centering
        \includegraphics[width=\linewidth]{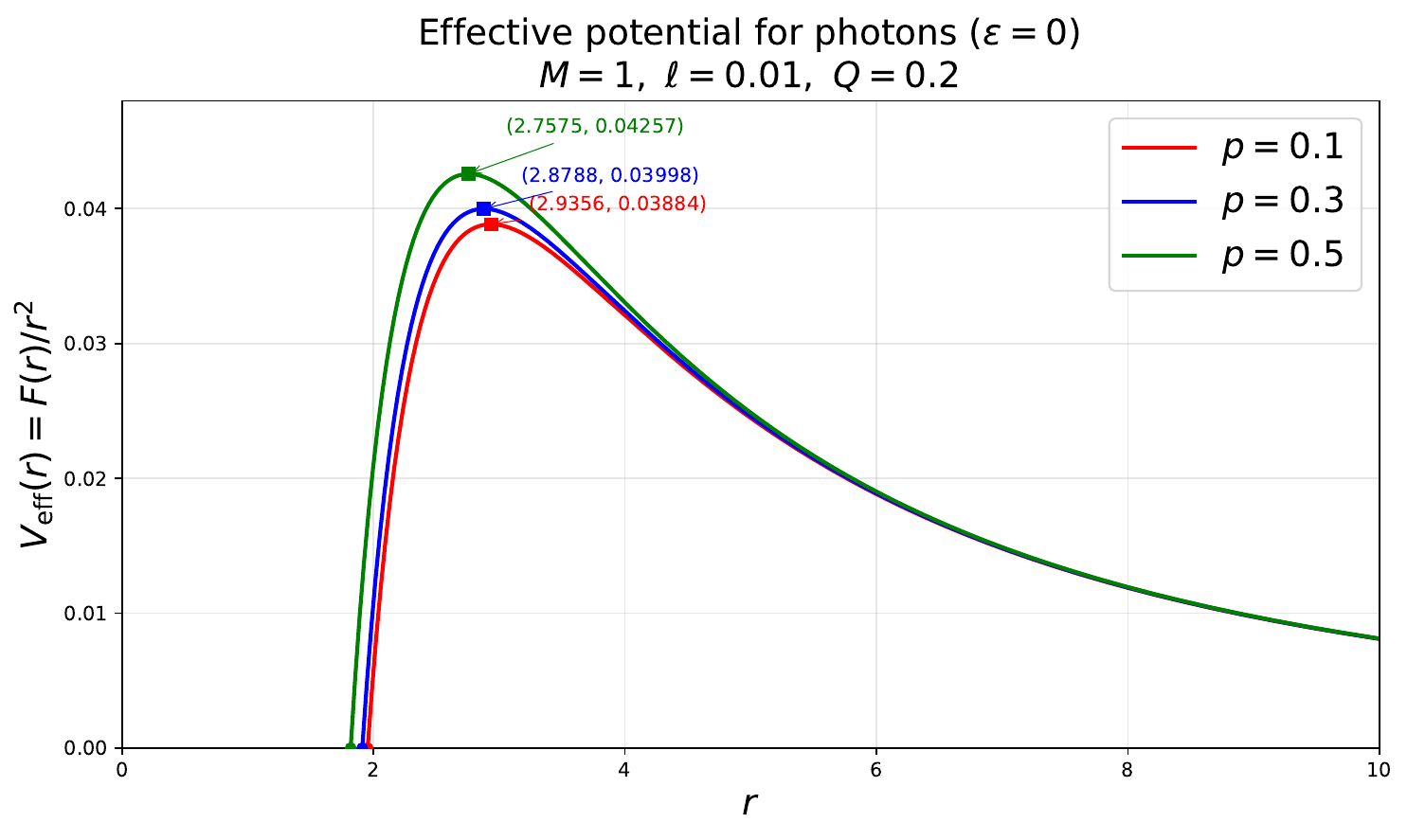}
        \makebox[\linewidth][c]{(c)}
    \end{minipage}

    \caption{The effective potential \(V_{\mathrm{eff}}(r)\) for different parameter values. (a) The Lorentz-violating parameter \(\ell\) is varied, while \(Q=0.2\) and \(p=0.1\) are fixed, with \(\ell=0.0, 0.01, 0.02\). (b) The electric charge \(Q\) is varied, while \(\ell=0.01\) and \(p=0.1\) are fixed, with \(Q=0.2, 0.4, 0.6\). (c) The magnetic charge \(p\) is varied, while \(\ell=0.01\) and \(Q=0.2\) are fixed, with \(p=0.1, 0.3, 0.5\).}
    \label{fig:Veff_curves}
\end{figure*}

It is worth emphasizing that, in the present context, circular null geodesics are identified with the photon sphere. From the perspective of the effective potential, the photon sphere corresponds to the location of its maximum. Specifically, the existence of a photon sphere requires
\begin{equation}
V_{\mathrm{eff}}(r_{\mathrm{ph}}) = \frac{1}{b_{\mathrm{ph}}^2},
\label{eq:Veff_rph}
\end{equation}
together with
\begin{equation}
\left.\frac{dV_{\mathrm{eff}}}{dr}\right|_{r=r_{\mathrm{ph}}} = 0.
\label{eq:dVeff_dr}
\end{equation}
Here, \(r_{\mathrm{ph}}\) is the photon-sphere radius, and \(b_{\mathrm{ph}}\) is the corresponding critical impact parameter. Figure ~\ref{fig:Veff_curves} shows the effective potential \(V_{\mathrm{eff}}(r)\) as a function of \(r\) for different values of the parameters \(\ell\), \(Q\), and \(p\) of the dyonic black hole.

As can be seen from Figure ~\ref{fig:Veff_curves}, both the event horizon radius \(r_{\mathrm{h}}\), given by the intersection of the effective-potential curve with the \(r\)-axis, and the photon-sphere radius \(r_{\mathrm{ph}}\), determined by the position of the maximum of the effective potential, decrease with increasing values of the parameters \(\ell\), \(Q\), and \(p\). According to Eq. \eqref{eq:Veff_rph}, the maximum value of the effective potential at the photon sphere is related to the critical impact parameter through \(V_{\rm eff}(r_{\rm ph})=1/b_{\rm ph}^{2}\). Therefore, a higher maximum of the effective potential is associated with a lower critical impact parameter, in agreement with the trends displayed in the Figure~\ref{fig:Veff_curves}.

Regarding the ISCO, Ref. \cite{ref50} explicitly showed that, for a massive test particle, the ISCO radius can be determined from the second-derivative condition on the effective potential. For \(\Lambda=0\), the ISCO radius \(r_{\mathrm{ISCO}}\) satisfies the following cubic equation \cite{ref50}
\begin{equation}
\begin{split}
0 &= \frac{M}{1-\ell}r_{\mathrm{ISCO}}^3 - 6M^2 r_{\mathrm{ISCO}}^2  - 4 \left[ \frac{Q^2}{(1-\ell)^2} + \frac{p^2}{1-2\ell} \right]^2\\
  &\quad +9M \left[ \frac{Q^2}{(1-\ell)^2} + \frac{p^2}{1-2\ell} \right] r_{\mathrm{ISCO}}.
\end{split}
\label{eq:isco_cubic}
\end{equation}
This expression is valid for \(\Lambda=0\) and motion confined to the equatorial plane. We adopt the result of Ref. \cite{ref50} and evaluate the ISCO radius numerically.

When \(Q=p=0\), Eq. \eqref{eq:isco_cubic} reduces to \(r_{\mathrm{ISCO}}=6M(1-\ell)\). This result shows that, relative to the Schwarzschild solution in general relativity, a positive Lorentz-symmetry-breaking parameter \(\ell\) decreases the ISCO radius, shifting the innermost stable circular orbit inward. Although the subsequent analysis in this work focuses primarily on photon rings formed by massless particles, the ISCO serves as a reference scale for the inner edge of the accretion disk. It is therefore used to specify the disk truncation radius in the emission models (Models I and III) discussed in Sec.~\ref{sec:level4}. To quantify these trends, we calculate the relevant geometric quantities for representative parameter combinations, and the corresponding results are reported in Table~\ref{tab:geometric_params}.

\begin{table*}[t]
  \centering
  \caption{Basic geometric parameters of the dyonic black hole in KR gravity (\(M=1\)). Here, \(r_{\mathrm{ISCO}}\) denotes the innermost stable circular orbit radius of a massive test particle and is used only as a reference scale for the accretion-disk models in the subsequent photon-ring analysis. The results for \(\ell=-0.02\) and \(-0.01\) are included to illustrate the behavior in the negative-\(\ell\) regime, whereas only \(\ell=0.01\) and \(0.02\) are considered in the subsequent plots for clarity.}
  \label{tab:geometric_params}
  \begin{ruledtabular}
  \begin{tabular}{ccccccc}
  \(\ell\) & \(Q\) & \(p\) & \(r_{\mathrm{h}}\) & \(r_{\mathrm{ph}}\) & \(b_{\mathrm{ph}}\) & \(r_{\mathrm{ISCO}}\) \\
  \hline
  -0.02 & 0.2 & 0.1 & 2.0157 & 3.0276 & 5.3104 & 6.0473 \\
  -0.01 & 0.2 & 0.1 & 1.9952 & 2.9970 & 5.2312 & 5.9858 \\
   0.00 & 0.2 & 0.1 & 1.9747 & 2.9663 & 5.1524 & 5.9243 \\
   0.01 & 0.2 & 0.1 & 1.9542 & 2.9356 & 5.0740 & 5.8628 \\
   0.02 & 0.2 & 0.1 & 1.9336 & 2.9049 & 4.9959 & 5.8012 \\
   0.01 & 0.4 & 0.1 & 1.8891 & 2.8495 & 4.9635 & 5.6712 \\
   0.01 & 0.6 & 0.1 & 1.7687 & 2.6924 & 4.7644 & 5.3286 \\
   0.01 & 0.2 & 0.3 & 1.9113 & 2.8788 & 5.0010 & 5.7361 \\
   0.01 & 0.2 & 0.5 & 1.8189 & 2.7575 & 4.8465 & 5.4695 \\
  \end{tabular}
  \end{ruledtabular}
\end{table*}

The table systematically examines the effects of the three parameters \(\ell\), \(Q\), and \(p\) on the characteristic geometric scales of the black hole. It lists four key quantities: \(r_{\mathrm{h}}\), \(r_{\mathrm{ph}}\), \(b_{\mathrm{ph}}\), and \(r_{\mathrm{ISCO}}\). A controlled comparison of the parameter sets listed in Table \ref{tab:geometric_params} shows that, within the parameter ranges considered in this work, increasing \(\ell\), \(Q\), or \(p\) leads to decreases in the event horizon radius, photon-sphere radius, and ISCO radius.

For fixed \(Q=0.2\) and \(p=0.1\), increasing \(\ell\) from \(-0.02\) to \(0.02\) results in a gradual decrease in all three characteristic radii. For example, \(r_{\mathrm{h}}\) decreases from \(2.0157\) to \(1.9336\), while \(r_{\mathrm{ISCO}}\) decreases from \(6.0473\) to \(5.8012\), corresponding to a reduction of approximately \(4.07\%\). With \(\ell=0.01\) and \(p=0.1\) fixed, increasing \(Q\) from \(0.2\) to \(0.6\) produces more pronounced decreases in the characteristic radii: \(r_{\mathrm{h}}\) decreases to \(1.7687\), and \(r_{\mathrm{ISCO}}\) decreases to \(5.3286\), corresponding to a reduction of approximately \(9.11\%\). Similarly, for fixed \(\ell=0.01\) and \(Q=0.2\), increasing \(p\) from \(0.1\) to \(0.5\) leads to a continuous decrease in all three radii. In particular, \(r_{\mathrm{ISCO}}\) decreases from \(5.8628\) to \(5.4695\), corresponding to a reduction of approximately \(6.71\%\).

Overall, within the parameter ranges investigated, increasing \(\ell\), \(Q\), or \(p\) shifts the event horizon, photon sphere, and ISCO inward, while reducing the critical impact parameter. For all parameter sets listed in Table \ref{tab:geometric_params}, the relation \(r_{\mathrm{h}}<r_{\mathrm{ph}}<r_{\mathrm{ISCO}}\) holds, illustrating the geometric ordering of the event horizon, photon sphere, and innermost stable circular orbit in the black hole configurations considered here. Furthermore, when \(\ell=0\), the electric and magnetic charges considered in this work remain nonzero. The corresponding configuration is therefore a dyonic Reissner–Nordström black hole rather than a Schwarzschild black hole. In this case, \(b_{\mathrm{ph}}=5.1524\), which differs from the critical impact parameter \(3\sqrt{3}M\) of a Schwarzschild black hole. This difference arises primarily from the modifications to the spacetime geometry induced by the electric and magnetic charges.

These results provide the geometric data needed for the subsequent classification of null geodesics and the calculation of radiative transfer functions. The ISCO radius is used as the inner truncation radius in the accretion-disk emission models (Models I and III) discussed in Sec.~\ref{sec:level4}. On this basis, we now proceed to a systematic classification of null geodesics.

\subsection{\label{sec:leve3.2}Classification and Trajectories of Null Geodesics}

In this work, we employ the backward ray-tracing method \cite{ref15,ref52,ref54} to systematically investigate the propagation of null geodesics around a dyonic black hole in Lorentz-symmetry-breaking KR gravity, and further simulate its optical appearance when illuminated by a thin accretion disk. We model the accretion disk as a geometrically and optically thin layer lying in the equatorial plane, oriented perpendicular to the observer's line of sight. The disk material is assumed to neither absorb nor scatter photons. We exclude all large-scale background radiation sources and treat the accretion disk as the sole source of illumination, with the observer located along the polar axis in the northern hemisphere of the black hole. In the strong-gravity regime, photon trajectories are significantly deflected, and some photons may cross the disk plane repeatedly before ultimately either being captured by the event horizon or reaching infinity. Such multiple intersections directly affect the total radiation flux received by the observer.

To account for this effect, we first classify null geodesics based on how many times their trajectories intersect the disk plane, and then quantitatively evaluate the contributions of different trajectory classes to the observed image brightness. As a consequence of the spacetime's spherical symmetry, each photon trajectory lies in a fixed plane. A coordinate rotation can thus be applied to align this orbital plane with the equatorial plane, thereby facilitating the solution of the geodesic equations. It should be emphasized that this coordinate choice is merely a mathematical simplification and does not imply that the geodesic orbital plane coincides with the physical accretion-disk plane. Instead, the intersections between photon trajectories and the disk are determined from the azimuthal angle swept out by the trajectories relative to the physical disk plane, which is then used to calculate the radiative contributions from different image orders.

Photon-ring formation depends strongly on the total azimuthal angle swept out by photons as they propagate around a black hole \cite{ref15,ref60,ref61,ref97}. Following the description in Ref. \cite{ref15}, we consider all null geodesics initially propagating parallel to the polar axis. The range of impact parameters depends on how frequently these geodesics cross the accretion-disk plane. This is characterized by the winding number
\begin{equation}
n(b) \equiv \frac{\Delta\phi}{2\pi},
\label{eq:intersection_number}
\end{equation}
where, in spherical polar coordinates, \(\Delta\phi\) denotes the total change in the azimuthal coordinate \(\phi\) along the entire null-geodesic trajectory.

As follows from the geodesic equation \eqref{eq:standard_null_geodesic}, the photon trajectory depends sensitively on the impact parameter \(b\). For a given value of \(b\), the total azimuthal angle \(\Delta\phi\) swept out by a photon traveling from infinity until it either escapes back to infinity or falls through the event horizon is given by \cite{ref15,ref62,ref63,ref64}:

\begin{itemize}
    \item For \(b < b_{\mathrm{ph}}\), the photon is captured by the black hole, and the total angular change is
    \begin{equation}
    \Delta\phi = \int_{0}^{u_{\mathrm{h}}} \frac{du}{\sqrt{1/b^2 - u^2 F(1/u)}},
    \label{eq:turn_angle_b_less}
    \end{equation}
    \item For \(b > b_{\mathrm{ph}}\), the photon reaches a radial turning point \(u_{\mathrm{max}}\) and then returns to infinity. The total angular change is
    \begin{equation}
    \Delta\phi = 2 \int_{0}^{u_{\mathrm{max}}} \frac{du}{\sqrt{1/b^2 - u^2 F(1/u)}}.
    \label{eq:turn_angle_b_greater}
    \end{equation}
\end{itemize}
Here, \(u_{\mathrm{h}} = 1/r_{\mathrm{h}}\), where \(r_{\mathrm{h}}\) is the event horizon radius, and \(u_{\mathrm{max}}\) is determined by
\begin{equation}
\frac{1}{b^2} = u_{\mathrm{max}}^2 F(1/u_{\mathrm{max}}).
\end{equation}
For an observer positioned along the black hole's polar axis in the northern hemisphere, the backward-traced rays require azimuthal angle changes of \(\pi/2\), \(3\pi/2\), and \(5\pi/2\) to reach their first, second, and third intersections with the accretion-disk plane, respectively. These values correspond to winding numbers \(n=1/4\), \(3/4\), and \(5/4\), respectively. Accordingly, adopting \(n=3/4\) and \(n=5/4\) as the boundaries between the direct-emission, lensing-ring, and photon-ring contributions, the photon trajectories can be classified into three categories according to the value of \(n(b)\):

\begin{itemize}
    \item Direct emission: \(n < 3/4\). The photon intersects the accretion-disk plane once before reaching the observer directly.
    \item Lensing ring: \(3/4 < n < 5/4\). The photon intersects the accretion-disk plane twice and reaches the observer after being deflected by gravitational lensing.
    \item Photon ring: \(n > 5/4\). The photon accumulates an azimuthal angle exceeding \(2.5\pi\), corresponding to more than \(1.25\) revolutions about the black hole, and crosses the accretion-disk plane on at least three occasions.
\end{itemize}

The impact-parameter intervals corresponding to the three types of emission can therefore be identified as follows: direct emission corresponds to \(b \in (b_1^-, b_2^-) \cup (b_2^+, \infty)\), the lensing-ring contribution corresponds to \(b \in (b_2^-, b_3^-) \cup (b_3^+, b_2^+)\), and the photon-ring contribution corresponds to \(b \in (b_3^-, b_3^+)\). Here, \(b_2^\pm\) and \(b_3^\pm\) are determined by \(n(b_2^\pm) = 3/4\) and \(n(b_3^\pm) = 5/4\), respectively.

\begin{figure*}[t]
    \centering
    \begin{minipage}{0.48\textwidth}
        \centering
        \includegraphics[width=\linewidth]{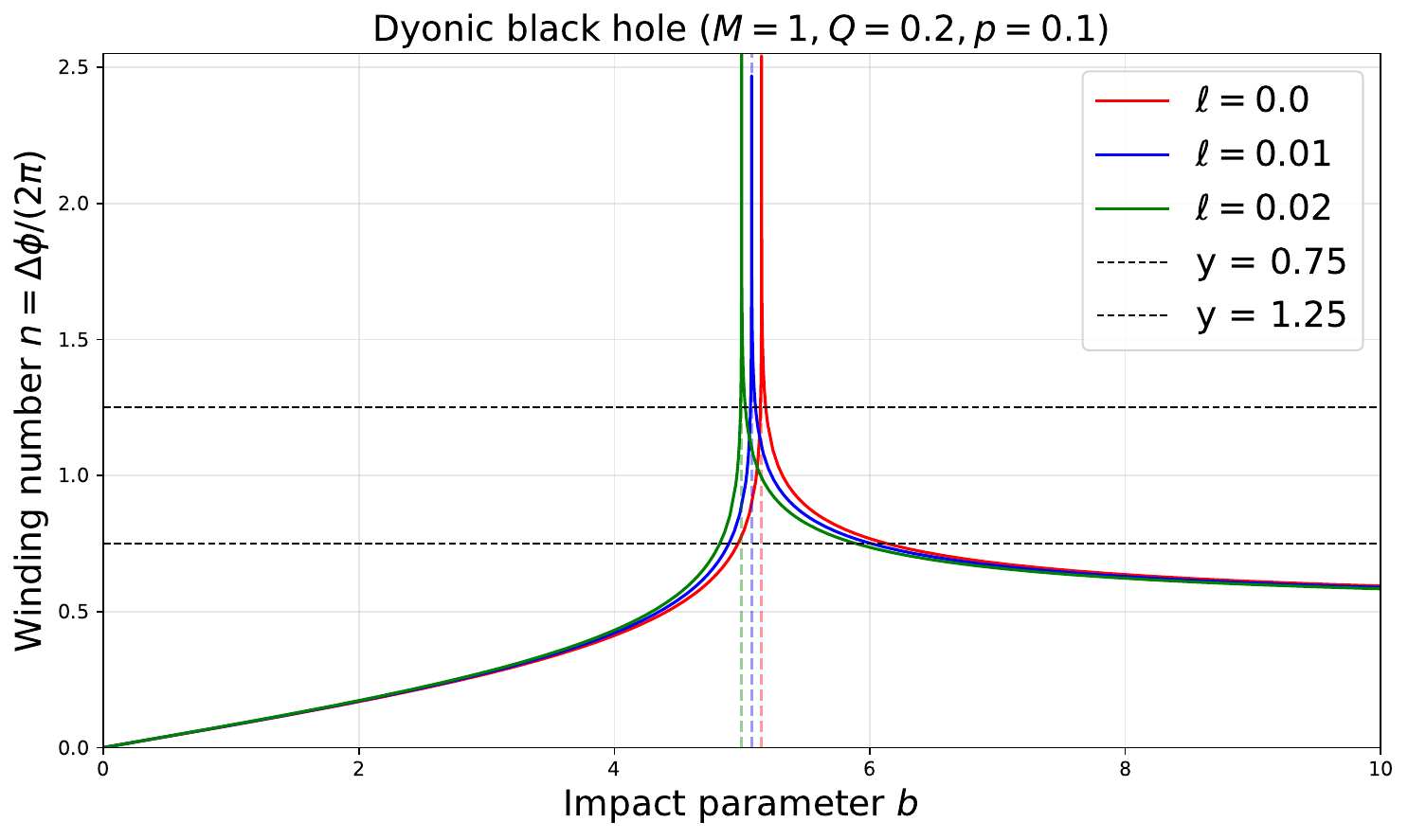}
        \makebox[\linewidth][c]{(a)}
    \end{minipage}
    \hfill
    \begin{minipage}{0.48\textwidth}
        \centering
        \includegraphics[width=\linewidth]{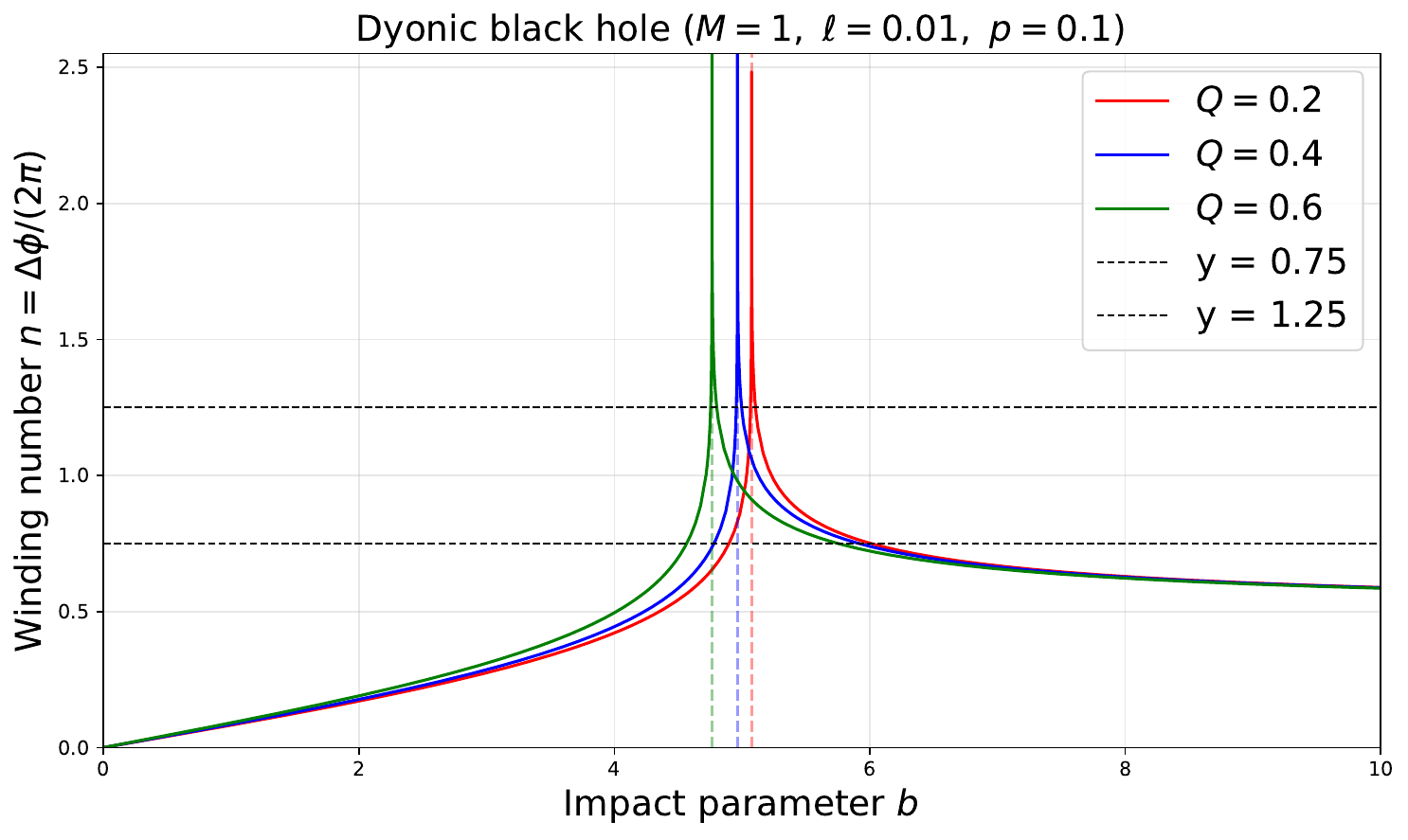}
        \makebox[\linewidth][c]{(b)}
    \end{minipage}

    \vspace{1em}

    \begin{minipage}{0.48\textwidth}
        \centering
        \includegraphics[width=\linewidth]{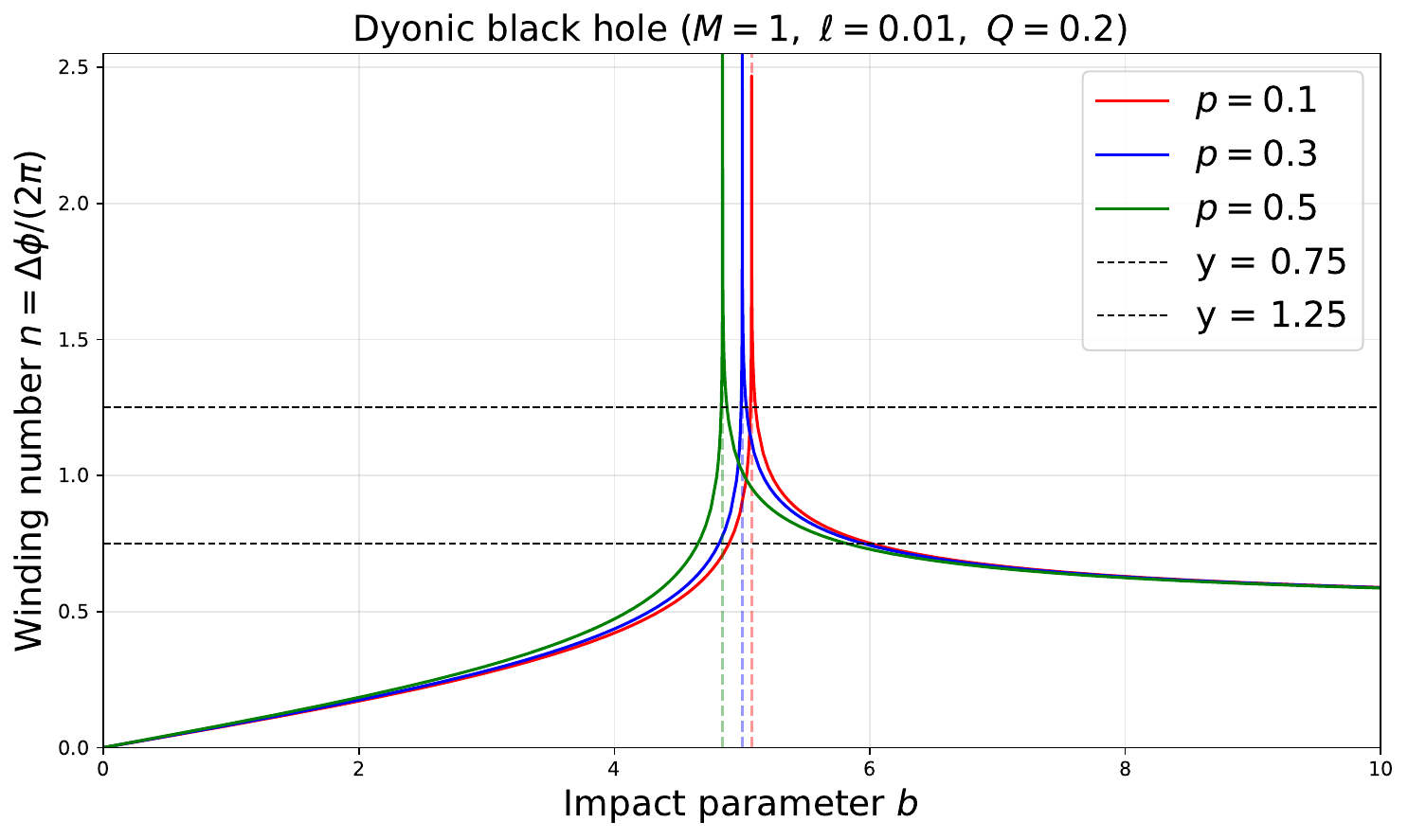}
        \makebox[\linewidth][c]{(c)}
    \end{minipage}

    \caption{Winding number \(n\) as a function of the impact parameter \(b\).
    Panel (a): \(Q=0.2\) and \(p=0.1\) are fixed, while the Lorentz-symmetry-breaking parameter varies as \(\ell=0.0, 0.01, 0.02\).
    Panel (b): \(\ell=0.01\) and \(p=0.1\) are fixed, while the electric charge varies as \(Q=0.2, 0.4, 0.6\).
    Panel (c): \(\ell=0.01\) and \(Q=0.2\) are fixed, while the magnetic charge varies as \(p=0.1, 0.3, 0.5\).
    The colored dashed curves indicate the critical impact parameter \(b_{\mathrm{ph}}\) for the corresponding parameter values.}
    \label{fig:n_b_curves}
\end{figure*}

By substituting the metric function \eqref{eq:metric_function} into Eqs. \eqref{eq:standard_null_geodesic}, \eqref{eq:intersection_number}, \eqref{eq:turn_angle_b_less}
and \eqref{eq:turn_angle_b_greater}, the winding-number profile \(n(b)\) can be obtained numerically. Figure ~\ref{fig:n_b_curves} illustrates how \(n(b)\) varies with the impact parameter \(b\) for different parameter values.

Each curve diverges at \(b=b_{\mathrm{ph}}\), where \(n\to\infty\), corresponding to the critical photon trajectory that undergoes infinitely many revolutions around the black hole. As \(b\) moves away from \(b_{\mathrm{ph}}\), the winding number \(n\) decreases rapidly. The impact parameters associated with different counts of intersections with the accretion-disk plane are presented in Table \ref{tab:impact_params}.

\begin{table*}[t]
  \centering
  \caption{Critical impact parameters \(b\) for the dyonic black hole in KR gravity with different parameter values (\(M=1\)). Consistent with Table \ref{tab:geometric_params}, the results for \(\ell=-0.02\) and \(-0.01\) are included to illustrate the behavior in the negative-\(\ell\) regime. The quantity \(\delta b=b_3^+-b_3^-\) denotes the width of the photon-ring interval.}
  \label{tab:impact_params}
  \begin{ruledtabular}
  \begin{tabular}{cccccccccc}
  \(\ell\) & \(Q\) & \(p\) &
  \(b_1^-\) & \(b_2^-\) & \(b_2^+\) &
  \(b_{\mathrm{ph}}\) & \(b_3^-\) & \(b_3^+\) &
  \(\delta b\) \\
  \hline
  -0.02 & 0.2 & 0.1 & 2.8773 & 5.1133 & 6.3798 & 5.3104 & 5.3008 & 5.3465 & 0.0457 \\
  -0.01 & 0.2 & 0.1 & 2.8455 & 5.0411 & 6.2539 & 5.2312 & 5.2221 & 5.2655 & 0.0434 \\
   0.00 & 0.2 & 0.1 & 2.8137 & 4.9691 & 6.1300 & 5.1524 & 5.1438 & 5.1849 & 0.0411 \\
   0.01 & 0.2 & 0.1 & 2.7819 & 4.8973 & 6.0081 & 5.0740 & 5.0658 & 5.1048 & 0.0390 \\
   0.02 & 0.2 & 0.1 & 2.7501 & 4.8257 & 5.8881 & 4.9959 & 4.9882 & 5.0251 & 0.0369 \\
   0.01 & 0.4 & 0.1 & 2.6947 & 4.7802 & 5.9141 & 4.9635 & 4.9545 & 4.9962 & 0.0417 \\
   0.01 & 0.6 & 0.1 & 2.5334 & 4.5663 & 5.7498 & 4.7644 & 4.7537 & 4.8014 & 0.0477 \\
   0.01 & 0.2 & 0.3 & 2.7245 & 4.8200 & 5.9458 & 5.0010 & 4.9923 & 5.0330 & 0.0407 \\
   0.01 & 0.2 & 0.5 & 2.6007 & 4.6551 & 5.8167 & 4.8465 & 4.8366 & 4.8816 & 0.0450 \\
  \end{tabular}
  \end{ruledtabular}
\end{table*}

Table \ref{tab:impact_params} presents the critical impact parameters \(b_2^-\), \(b_2^+\), \(b_3^-\), and \(b_3^+\), together with the photon-sphere impact parameter \(b_{\mathrm{ph}}\), for dyonic black holes with \(M=1\) and different values of the parameters \(\ell\), \(Q\), and \(p\). A controlled comparison of the parameter sets shows that the critical impact parameter \(b_{\mathrm{ph}}\) decreases monotonically with increasing \(\ell\), \(Q\), and \(p\). For fixed \(Q=0.2\) and \(p=0.1\), increasing \(\ell\) from \(-0.02\) to \(0.02\) reduces \(b_{\mathrm{ph}}\) from \(5.3104\) to \(4.9959\), corresponding to a relative decrease of approximately \(5.92\%\). For fixed \(\ell=0.01\) and \(p=0.1\), increasing \(Q\) from \(0.2\) to \(0.6\) reduces \(b_{\mathrm{ph}}\) to \(4.7644\), corresponding to a decrease of approximately \(6.10\%\). Similarly, for fixed \(\ell=0.01\) and \(Q=0.2\), increasing \(p\) from \(0.1\) to \(0.5\) reduces \(b_{\mathrm{ph}}\) to \(4.8465\), corresponding to a decrease of approximately \(4.48\%\).

Table \ref{tab:impact_params} also provides the width of the photon-ring interval, defined as \(\delta b=b_3^+-b_3^-\), for different parameter values. For the parameter ranges examined here, \(\delta b\) decreases with increasing \(\ell\), narrowing from \(0.0457\) at \(\ell=-0.02\) to \(0.0369\) at \(\ell=0.02\). In contrast, \(\delta b\) exhibits an overall increasing trend with increasing electric charge \(Q\) or magnetic charge \(p\). In particular, as \(Q\) increases from \(0.2\) to \(0.6\), \(\delta b\) increases from \(0.0390\) to \(0.0477\), while increasing \(p\) from \(0.1\) to \(0.5\) leads to an increase in \(\delta b\) from \(0.0390\) to \(0.0450\).

\begin{figure*}[t]
    \centering

    \begin{minipage}{0.31\textwidth}
        \centering
        \includegraphics[width=\linewidth]{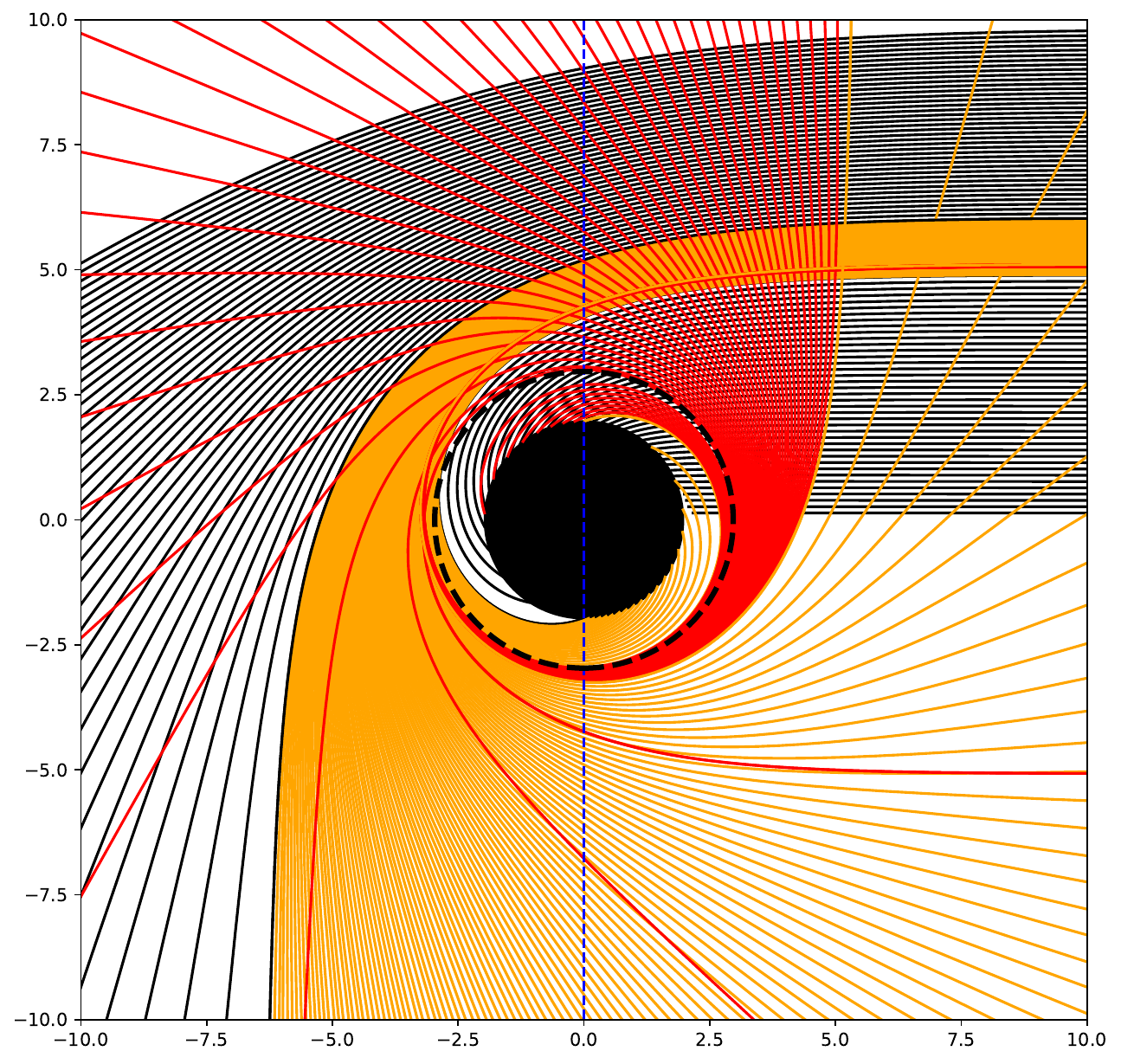}
        \makebox[\linewidth][c]{(a)}
    \end{minipage}
    \hfill
    \begin{minipage}{0.31\textwidth}
        \centering
        \includegraphics[width=\linewidth]{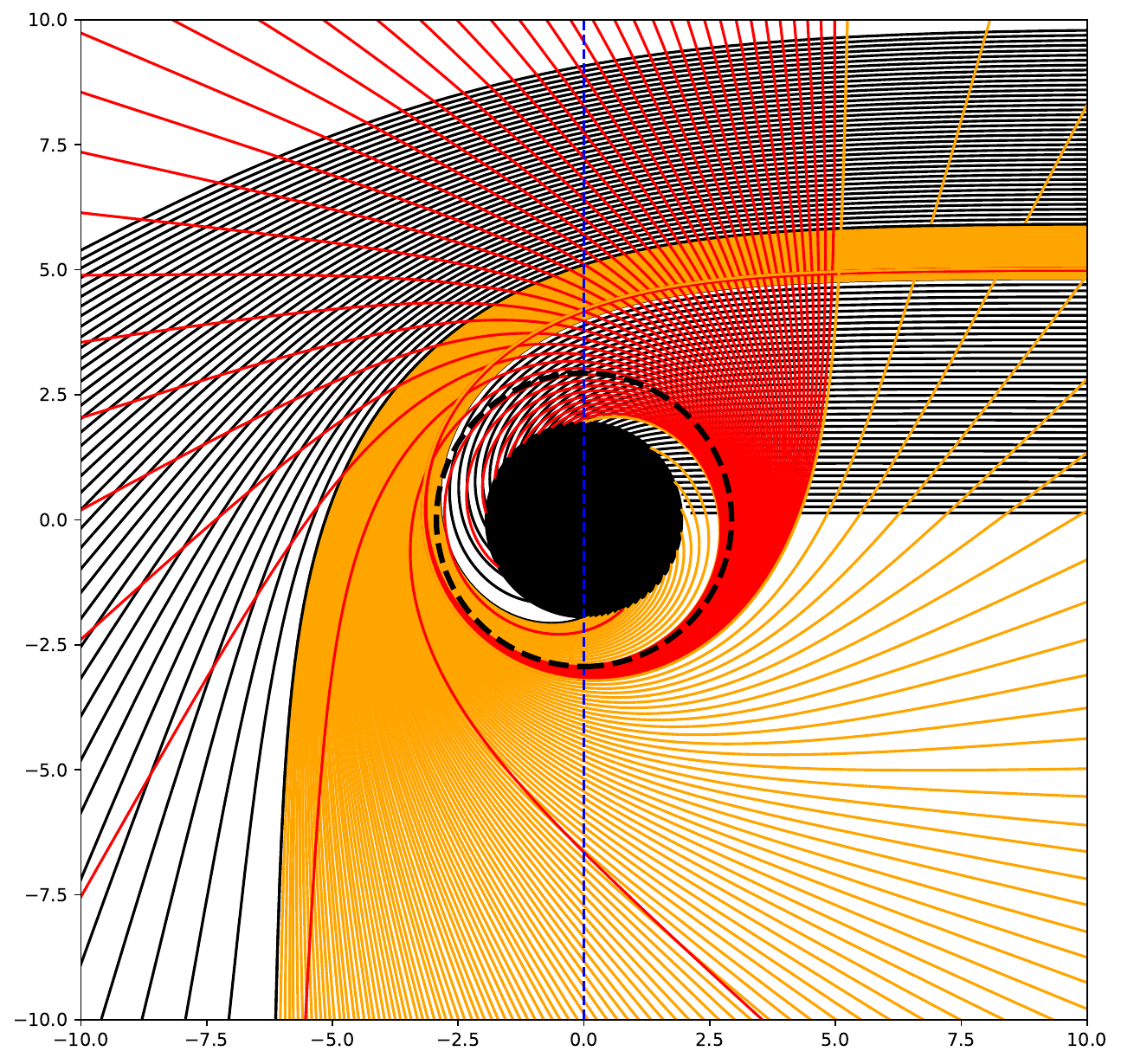}
        \makebox[\linewidth][c]{(b)}
    \end{minipage}
    \hfill
    \begin{minipage}{0.31\textwidth}
        \centering
        \includegraphics[width=\linewidth]{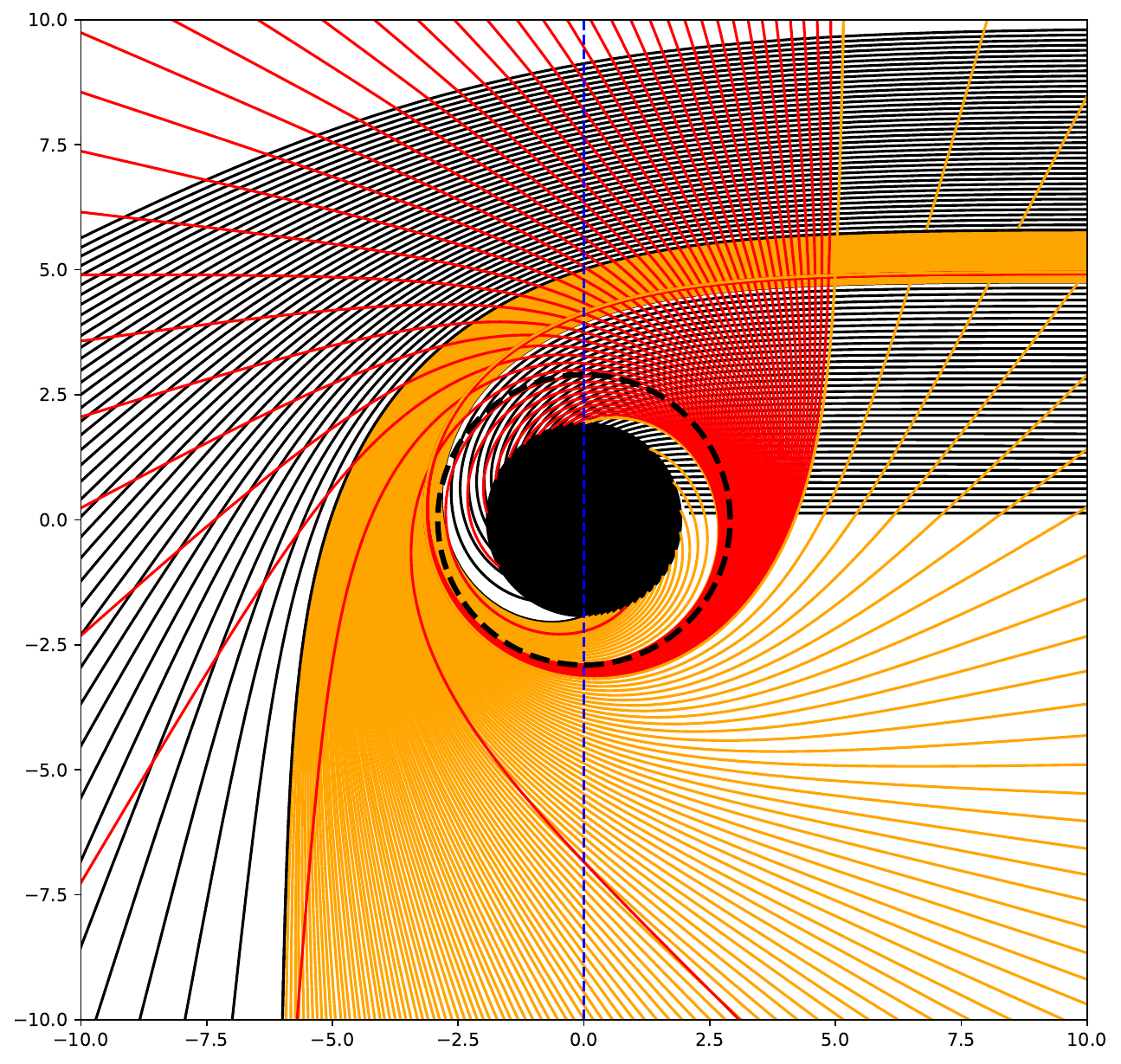}
        \makebox[\linewidth][c]{(c)}
    \end{minipage}

    \vspace{1.5em}

    \begin{minipage}{0.31\textwidth}
        \centering
        \includegraphics[width=\linewidth]{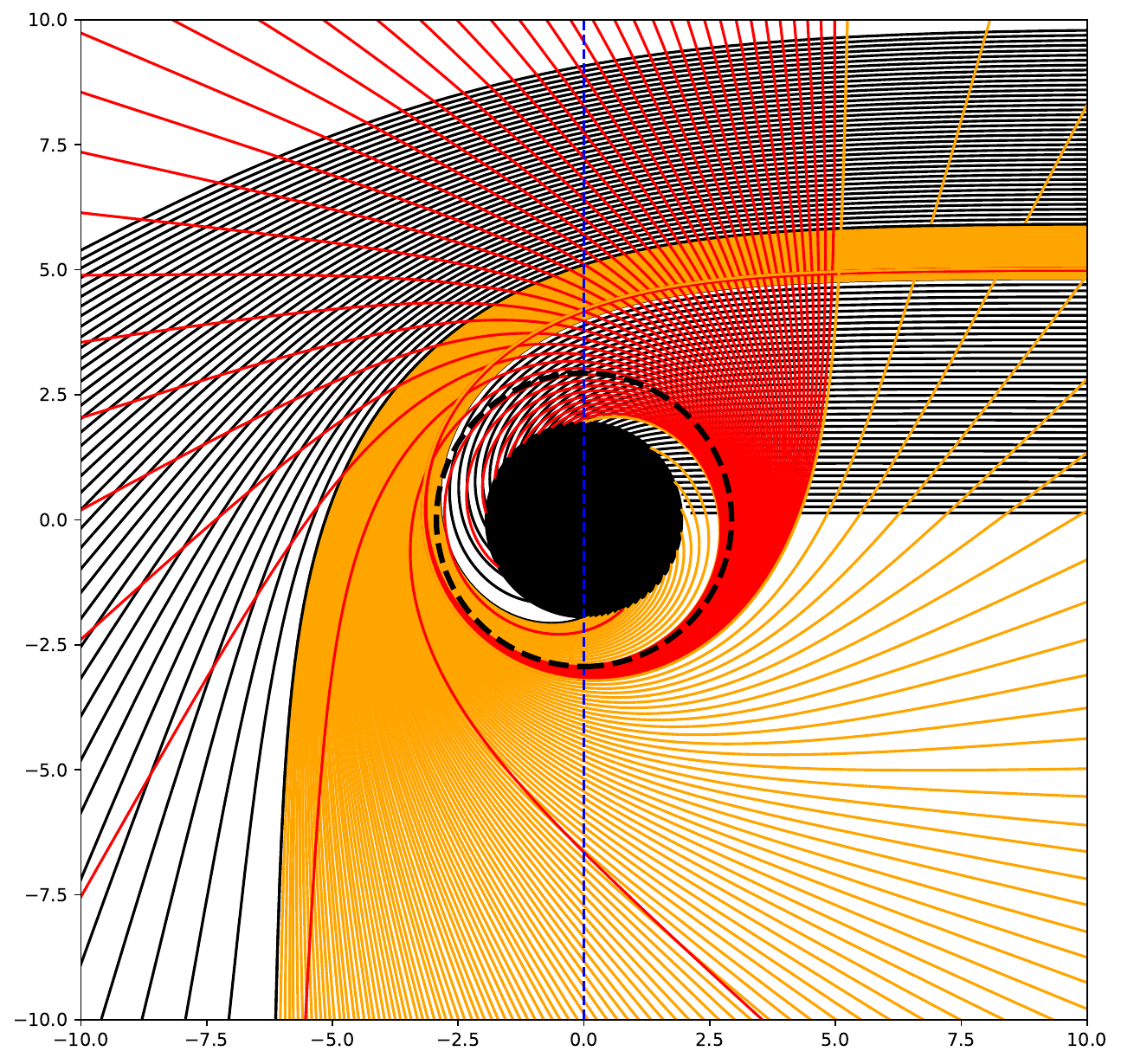}
        \makebox[\linewidth][c]{(d)}
    \end{minipage}
    \hfill
    \begin{minipage}{0.31\textwidth}
        \centering
        \includegraphics[width=\linewidth]{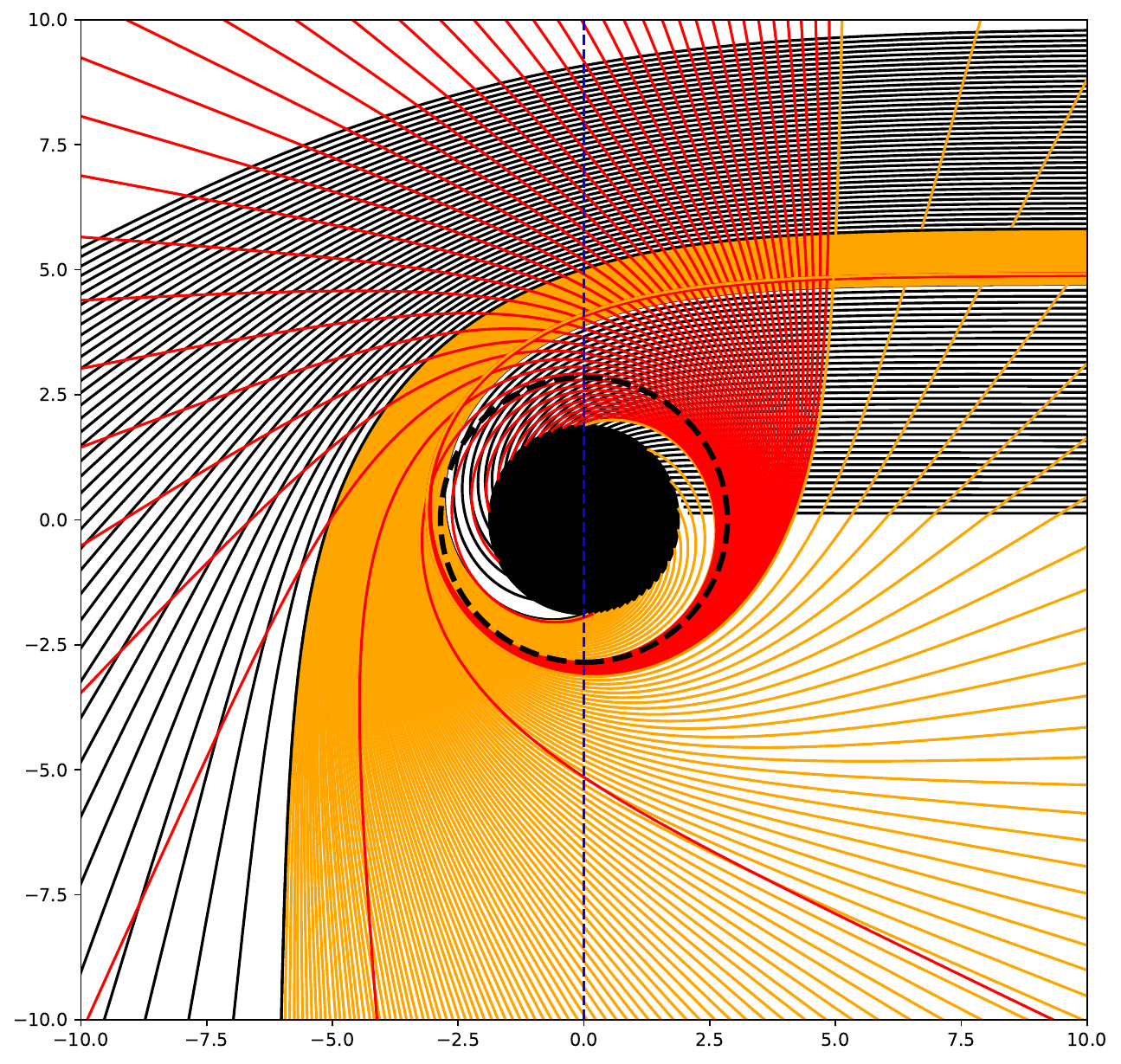}
        \makebox[\linewidth][c]{(e)}
    \end{minipage}
    \hfill
    \begin{minipage}{0.31\textwidth}
        \centering
        \includegraphics[width=\linewidth]{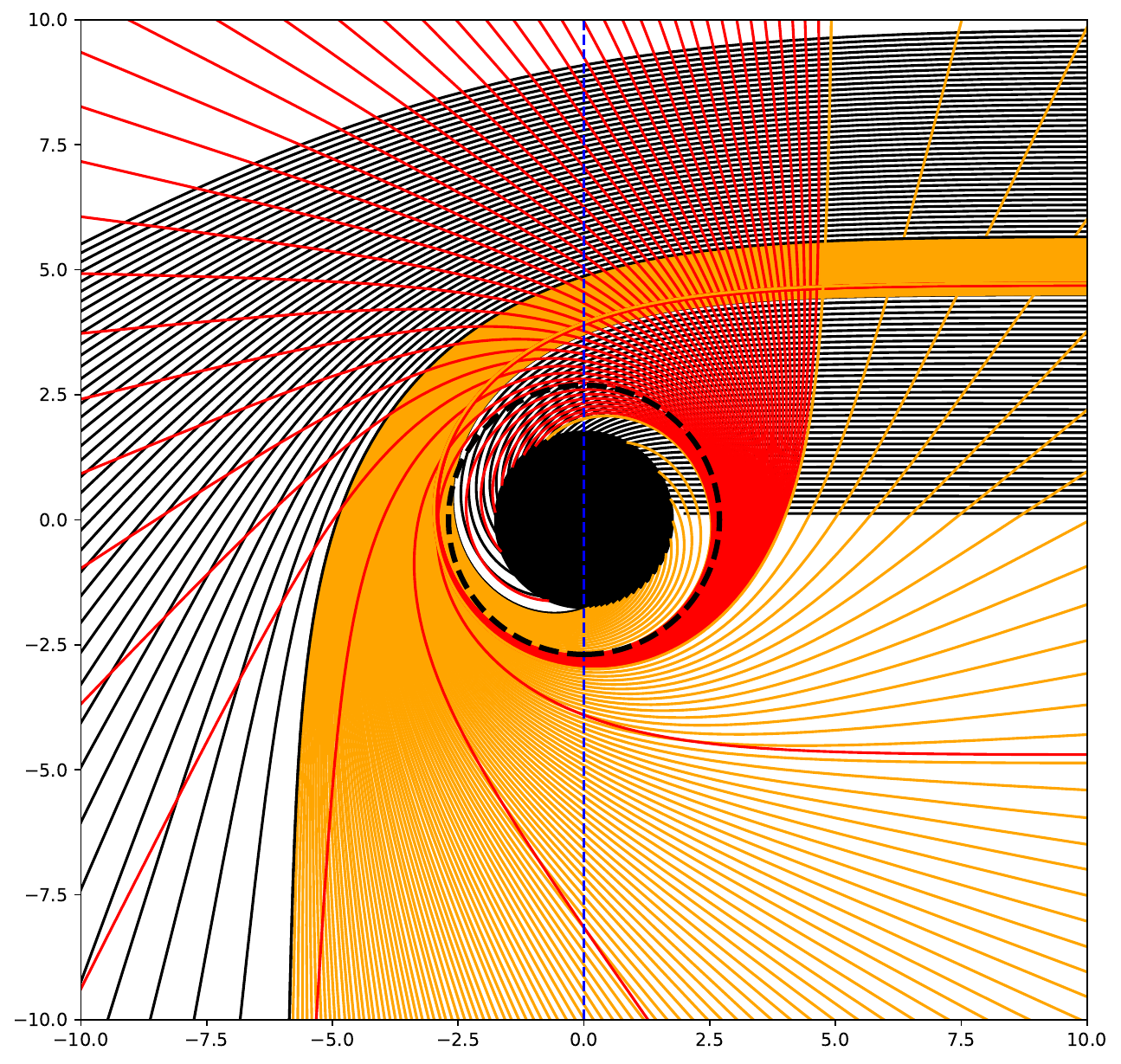}
        \makebox[\linewidth][c]{(f)}
    \end{minipage}

    \vspace{1.5em}

    \begin{minipage}{0.31\textwidth}
        \centering
        \includegraphics[width=\linewidth]{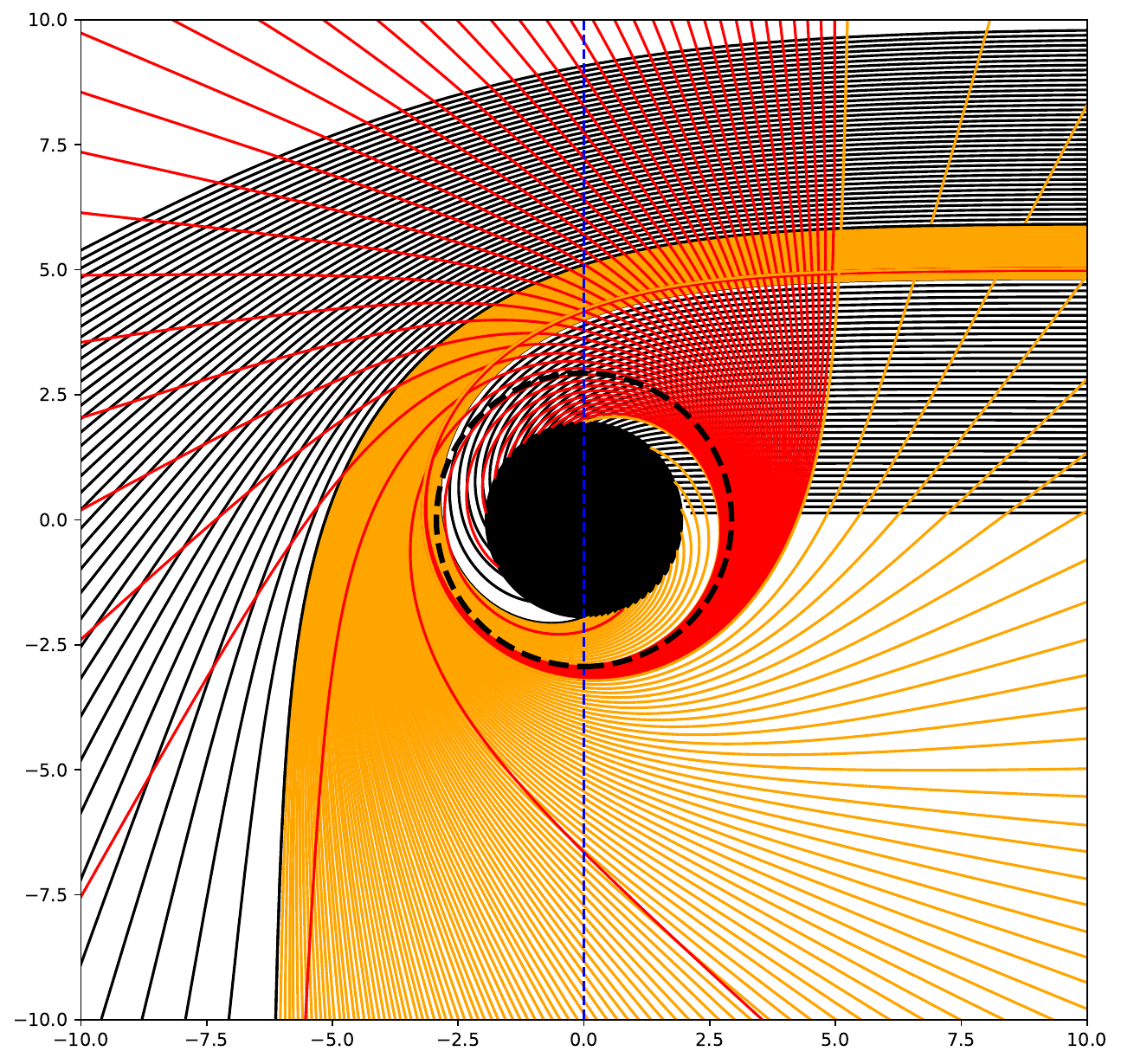}
        \makebox[\linewidth][c]{(g)}
    \end{minipage}
    \hfill
    \begin{minipage}{0.31\textwidth}
        \centering
        \includegraphics[width=\linewidth]{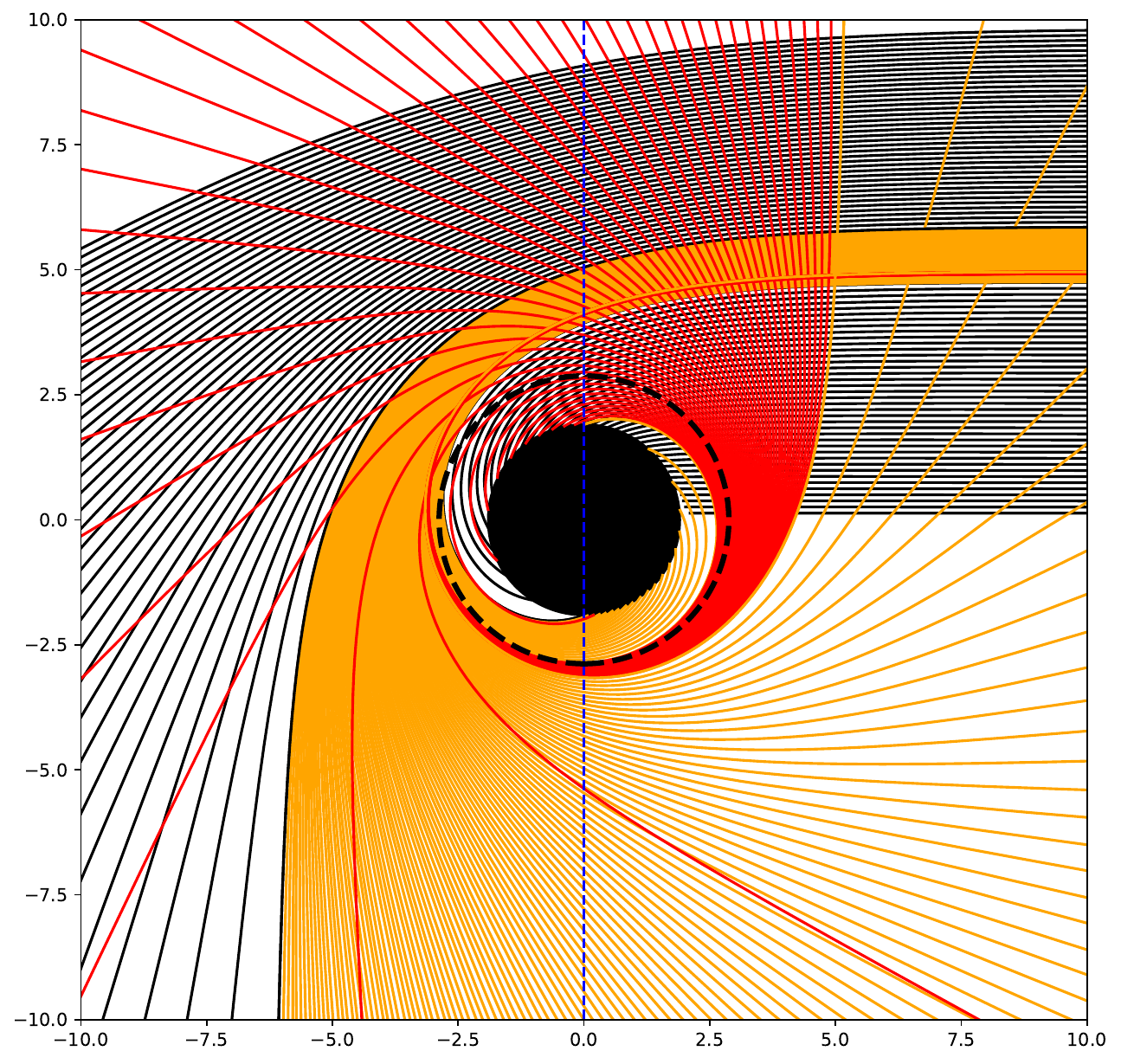}
        \makebox[\linewidth][c]{(h)}
    \end{minipage}
    \hfill
    \begin{minipage}{0.31\textwidth}
        \centering
        \includegraphics[width=\linewidth]{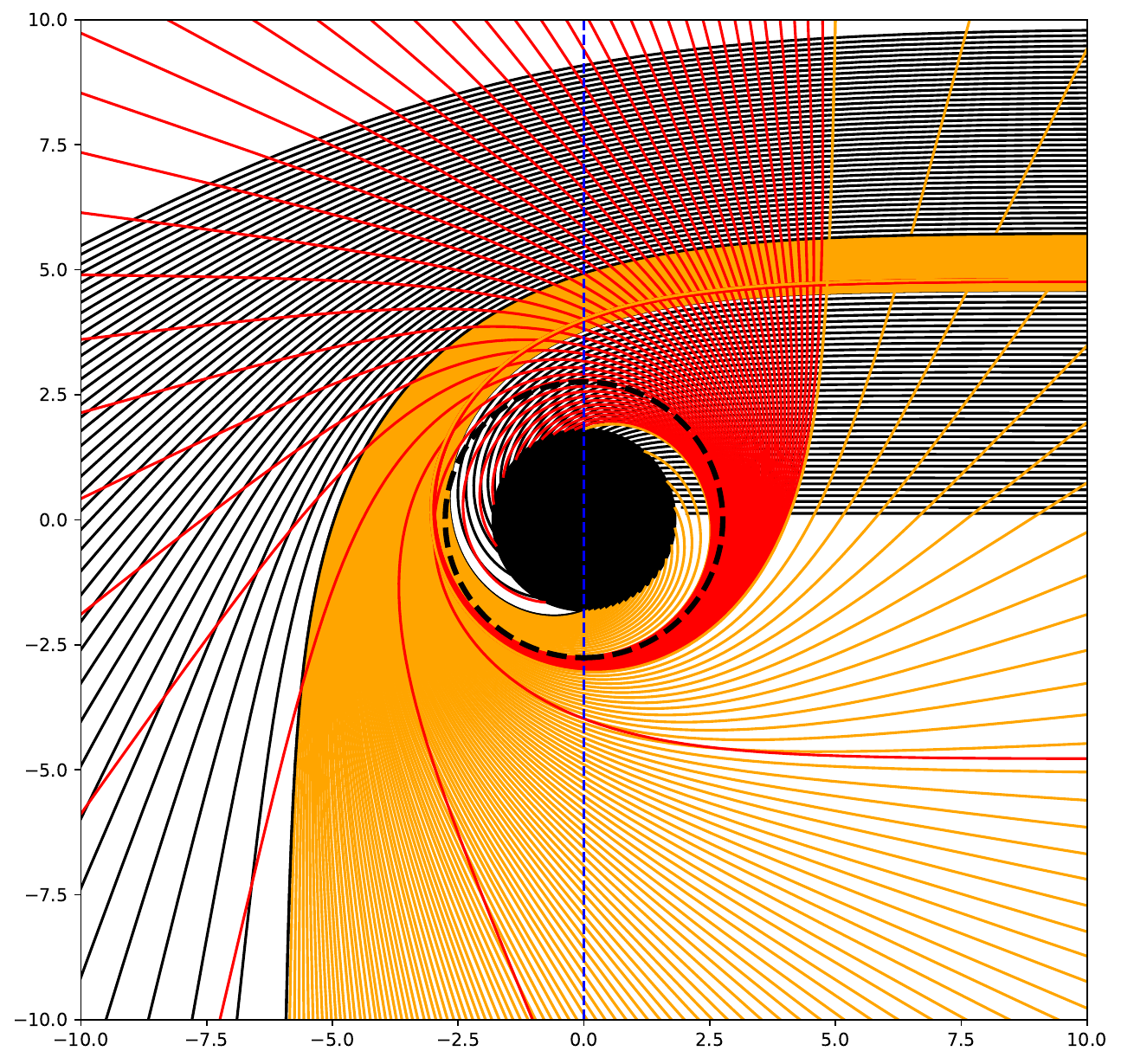}
        \makebox[\linewidth][c]{(i)}
    \end{minipage}

    \caption{Spatial distributions of null geodesics for representative parameter values. Panels (a)--(c): \(Q=0.2\) and \(p=0.1\) are fixed, while \(\ell=0.0\), \(0.01\), and \(0.02\), respectively. Panels (d)--(f): \(\ell=0.01\) and \(p=0.1\) are fixed, while \(Q=0.2\), \(0.4\), and \(0.6\), respectively. Panels (g)--(i): \(\ell=0.01\) and \(Q=0.2\) are fixed, while \(p=0.1\), \(0.3\), and \(0.5\), respectively. The black disks represent the regions inside the event horizons, the black dashed circles indicate the unstable photon spheres, and the vertical blue dashed lines denote the equatorial plane containing the accretion disk.}
    \label{fig:null_geodesics}
\end{figure*}

By employing the backward ray-tracing method in conjunction with the null geodesic equation \eqref{eq:standard_null_geodesic}, we numerically construct the null-geodesic trajectories. Figure ~\ref{fig:null_geodesics} illustrates the spatial distributions of null geodesics for representative values of the parameters \(\ell\), \(Q\), and \(p\).

In the figure, the observer is located at infinity on the right-hand side, along the north-polar direction. The curves represent null geodesics that are deflected and bent around the black hole. Three distinct trajectory types are assigned different colors based on the number of intersections with the accretion disk, as described above. The black trajectories correspond to direct emission, with \(b>b_2^+\) or \(b_1^-<b<b_2^-\), for which photons are deflected once before reaching the observer. The orange trajectories correspond to lensing rings, with \(b\in(b_2^-,b_3^-)\cup(b_3^+,b_2^+)\), for which photons travel approximately half a revolution around the black hole before escaping to the observer. The red trajectories correspond to photon rings, with \(b\in(b_3^-,b_3^+)\), for which the winding number satisfies \(n>5/4\). In this case, the photons undergo an azimuthal angular change exceeding \(1.25\) revolutions before reaching the observer.

As the impact parameter \(b\) gradually approaches \(b_{\mathrm{ph}}\) from either side, the deflection of the photon trajectories becomes increasingly pronounced. The trajectory colors consequently change in the sequence black \(\to\) orange \(\to\) red \(\to\) orange \(\to\) black. This classification scheme is consistent with the approach adopted by Gralla et al. and subsequent studies \cite{ref15,ref64,ref65}.

As illustrated in Figure  4, in the conventional asymptotically flat setting, the impact parameter \(b\) has the physical interpretation of the perpendicular distance between the asymptotic incoming direction of a light ray and the center of the black hole, commonly referred to as the impact or aiming distance. In Figure ~\ref{fig:null_geodesics}, however, \(b\) is used within our adopted coordinate representation to label different null geodesics and serves as an input parameter in the backward ray-tracing procedure. Since the spacetime considered here is not asymptotically flat in the standard sense, \(b\) should not be directly interpreted as a physical projected distance measured at infinity.

In either case, as \(b\) approaches \(b_{\mathrm{ph}}\) from either side, the deflection of the null geodesics becomes increasingly strong, and the number of intersections with the accretion disk generally increases. The winding number \(n(b)\) diverges as \(b\) approaches \(b_{\mathrm{ph}}\), whereas it decreases rapidly as \(b\) moves away from this critical value.

\section{Optical Appearance and Parameter Constraints from EHT Observations}
\label{sec:level4}

Having classified the null geodesics around dyonic black holes and analyzed their trajectories in the preceding section, we now proceed to simulate the observed intensity and the optical appearance of these black holes under illumination from a thin accretion disk. We consider an accretion disk that is geometrically thin and optically thin, lies in the equatorial plane, and emits radiation isotropically in its local rest frame. Photon absorption and scattering are neglected. The observer is placed at a large distance from the black hole along the polar axis in the northern hemisphere, and ray tracing is performed within the far-field approximation.

Within this framework, we first introduce transfer functions to establish the mapping between the impact parameter and the emission radius in the disk. We then adopt three standard toy emission models and employ backward ray tracing to calculate the contributions of different image orders to the total observed intensity. By exploiting spherical symmetry, we further construct two-dimensional optical images from the one-dimensional intensity profiles. By systematically varying the Lorentz-symmetry-breaking parameter \(\ell\), the electric charge \(Q\), and the magnetic charge \(p\), we investigate how the photon rings and the overall optical appearance respond to these parameters, aiming to identify distinguishable signatures of different parameter combinations in the observed images. Finally, we use the EHT measurements of the shadow diameters of M87$^*$ and Sgr A$^*$ to obtain preliminary observational constraints on the model parameters.

\subsection{\label{sec:leve4.1}Transfer Functions}

We define the transfer function \(r_m(b)\) as the radial coordinate corresponding to the \(m\)-th intersection of a photon with impact parameter \(b\) and the equatorial thin accretion disk \cite{ref15,ref19,ref52,ref54}. It relates a photon's impact parameter measured by the observer to its emission radius within the accretion disk, thereby providing a key link in the calculation of the observed intensity \cite{ref15,ref61}.

Within the backward ray-tracing framework, the first three transfer functions can be expressed as \cite{ref61}
\begin{align}
r_1(b) &= \frac{1}{u(\pi/2, b)}, \quad b \in (b_1^-, \infty), \label{eq:transfer_1} \\
r_2(b) &= \frac{1}{u(3\pi/2, b)}, \quad b \in (b_2^-, b_2^+), \label{eq:transfer_2} \\
r_3(b) &= \frac{1}{u(5\pi/2, b)}, \quad b \in (b_3^-, b_3^+), \label{eq:transfer_3}
\end{align}
where \(u(\phi,b)\) is a solution of the null geodesic equation \(\eqref{eq:standard_null_geodesic}\). The functions \(r_1(b)\), \(r_2(b)\), and \(r_3(b)\) give the emission radii at which a photon intersects the accretion disk for the first, second, and third times, respectively. These intersections correspond to the direct-emission, lensing-ring, and photon-ring image contributions, respectively. It is worth noting that the domains of the transfer functions for different image orders are nested. Consequently, within the impact-parameter interval associated with the photon ring, a photon can contribute to multiple image orders through successive intersections with the accretion disk.

\begin{figure*}[t]
    \centering

    \begin{minipage}{0.48\textwidth}
        \centering
        \includegraphics[width=\linewidth]{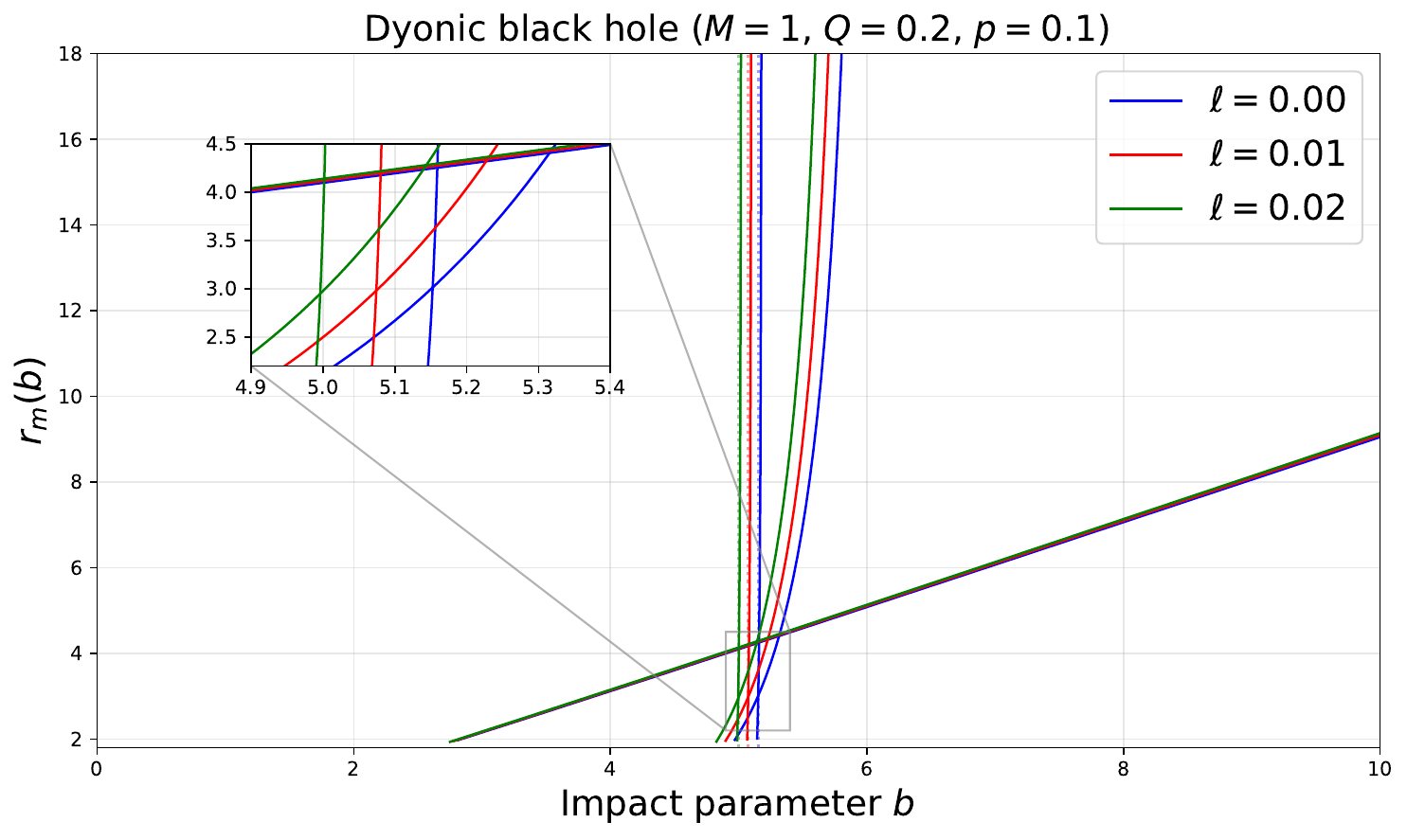}
        \makebox[\linewidth][c]{(a)}
    \end{minipage}
    \hfill
    \begin{minipage}{0.48\textwidth}
        \centering
        \includegraphics[width=\linewidth]{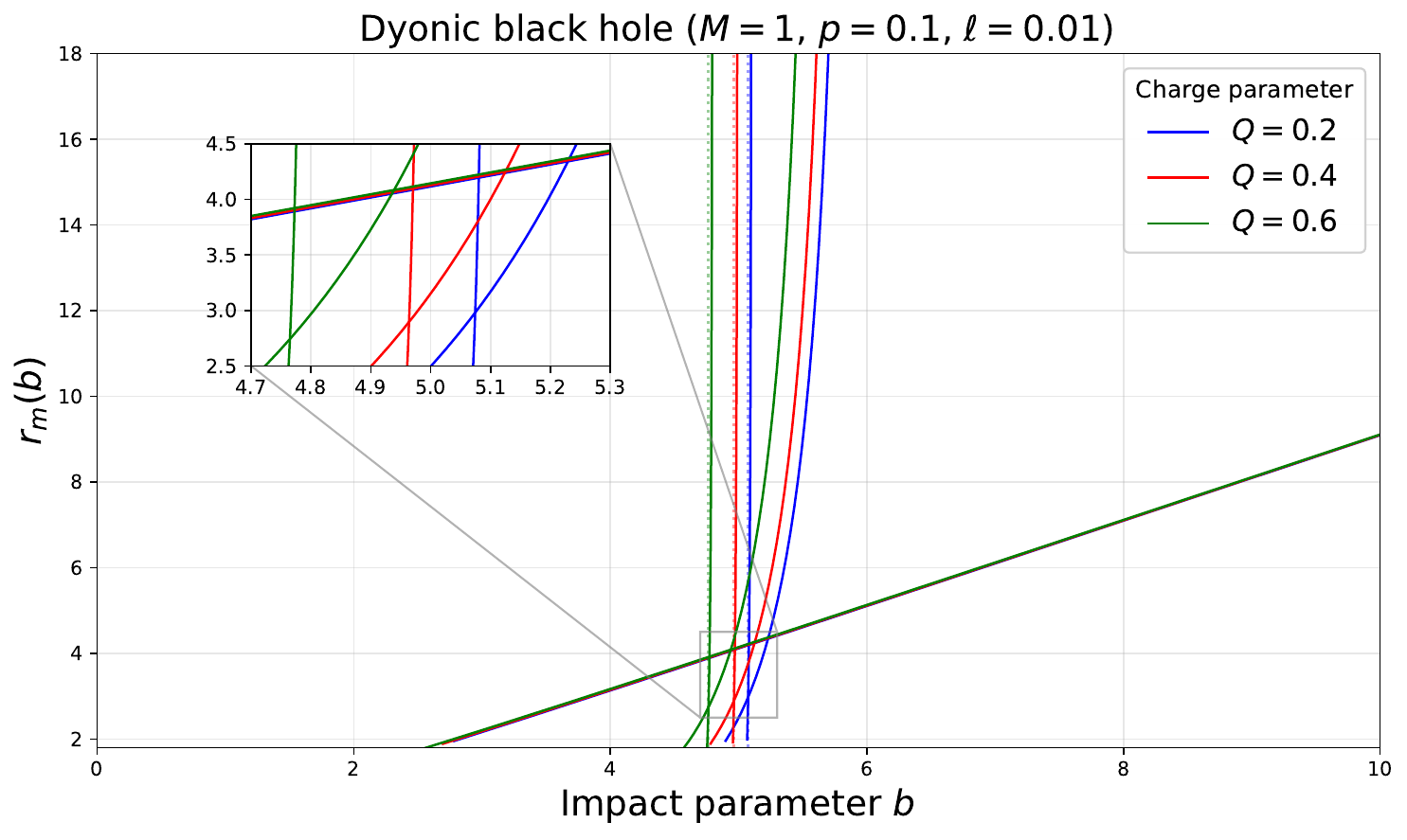}
        \makebox[\linewidth][c]{(b)}
    \end{minipage}

    \vspace{1.5em}

    \begin{minipage}{0.48\textwidth}
        \centering
        \includegraphics[width=\linewidth]{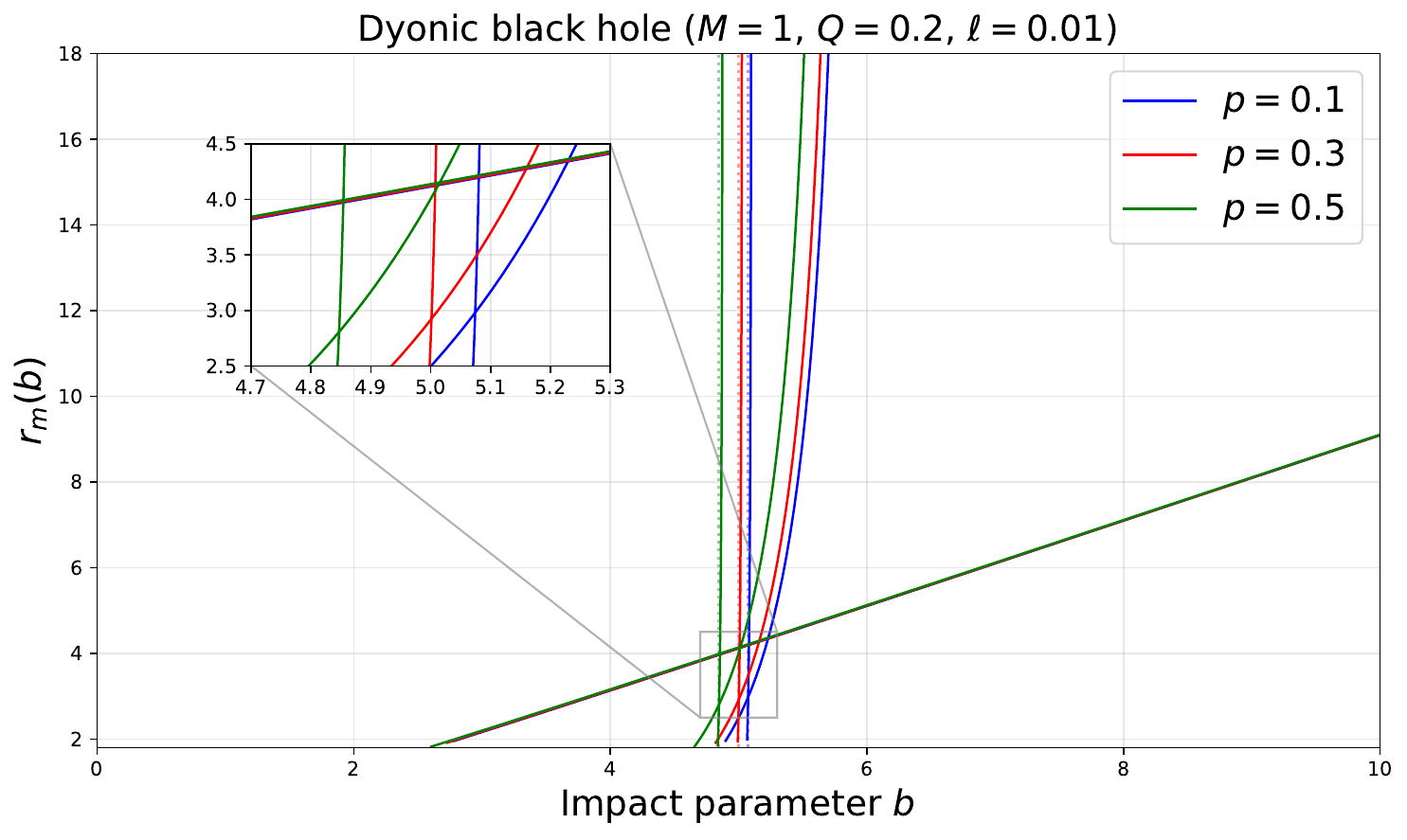}
        \makebox[\linewidth][c]{(c)}
    \end{minipage}

    \caption{Transfer functions for different values of the model parameters. (a) The Lorentz-symmetry-breaking parameter \(\ell\) is varied over \(0.00\), \(0.01\), and \(0.02\), with \(Q=0.2\) and \(p=0.1\) fixed. (b) The electric charge \(Q\) is varied over \(0.2\), \(0.4\), and \(0.6\), with \(\ell=0.01\) and \(p=0.1\) fixed. (c) The magnetic charge \(p\) is varied over \(0.1\), \(0.3\), and \(0.5\), with \(\ell=0.01\) and \(Q=0.2\) fixed.}
    \label{fig:transfer_functions}
\end{figure*}

For the first transfer function, the lower boundary \(b_1^-\) is the critical impact parameter of a captured photon whose accumulated azimuthal angle reaches exactly \(\pi/2\) before the photon crosses the event horizon. It is therefore determined by \(\Delta\phi(b_1^-)=\pi/2\), giving the domain \(b\in(b_1^-,+\infty)\). The boundaries of the domains of the second and third transfer functions are similarly determined by the critical impact parameters corresponding to \(\Delta\phi=3\pi/2\) and \(\Delta\phi=5\pi/2\), respectively. Figure ~\ref{fig:transfer_functions} shows the transfer functions for different parameter values.

As shown in the figure, each set of model parameters gives rise to three transfer-function curves, which describe the intersections of photons with the accretion disk at different image orders. The first transfer function, \(r_1(b)\), is defined over \(b\in(b_1^-,+\infty)\) and exhibits an approximately linear overall behavior. The second transfer function, \(r_2(b)\), is defined only within the interval \((b_2^-,b_2^+)\) associated with the lensing ring, and varies relatively rapidly in the critical region. The third transfer function, \(r_3(b)\), is defined within the photon-ring interval \((b_3^-,b_3^+)\) and exhibits more pronounced radial variations near the critical impact parameter.

The slope of a transfer function, \(|dr_m/db|\), characterizes how sensitively the emission radius in the accretion disk responds to changes in the observed impact parameter. Its reciprocal, \(|db/dr_m|\), characterizes the scale of the mapping of radial intervals in the disk onto the observer's image plane. A large value of \(|dr_m/db|\) means that a relatively large radial interval in the disk is mapped onto a relatively narrow interval of impact parameters, resulting in stronger demagnification. Therefore, the relatively large slope of the third transfer function, \(r_3(b)\), in the critical region indicates that the radiation associated with the photon ring occupies a narrower radial extent on the observer's image plane. However, the observed photon-ring brightness is also governed by the accretion disk's local emission profile, the gravitational redshift of photons, and the superposition of radiation from different image orders; the slope of the transfer function alone is insufficient to determine it. By contrast, the direct emission associated with the first transfer function generally extends over a broader region of the observer's image and constitutes the dominant background of the overall image.

\subsection{\label{sec:leve4.2}Accretion-Disk Emission Models}

To model the black hole images, we first need to specify the radiation profiles associated with the accretion disk. In this work, we adopt three phenomenological toy emission models widely used in the literature \cite{ref15,ref56,ref60,ref61,ref62}. The models are characterized by varying inner cutoff radii and radial decay profiles, which enables an investigation of how photon rings and their associated lensing structures respond to the radiation distribution of the accretion disk. We consider the disk to be geometrically thin and optically thin, lying in the equatorial plane and emitting isotropically in the local emission frame. Absorption and scattering of photons during propagation are neglected.

The three emission models employ different inner cutoff radii. For a standard thin accretion disk (Shakura--Sunyaev disk) \cite{ref65,ref66,ref67}, the inner edge is usually located near the ISCO. Matter inside the ISCO may undergo rapid inward plunging, and its radiative properties depend on the specific accretion model. Accordingly, Model I adopts \(r_{\mathrm{ISCO}}\) as the inner cutoff radius. In Model II, the inner cutoff radius is set to the photon-sphere radius \(r_{\mathrm{ph}}\), together with a relatively steep radial decay profile. This prescription concentrates the emission primarily in the region just outside the photon sphere, allowing us to examine how radiation from this region affects the lensing-ring and photon-ring structures \cite{ref15}. Model III sets the inner cutoff radius to the event-horizon radius \(r_{\mathrm{h}}\). This phenomenological toy model is intended to investigate how extending the emission region toward the event horizon affects the accretion-disk emission profile and its observable appearance. The three emission models are specified as follows \cite{ref62}:

Model I: Quadratic power-law decay (cutoff at \(r_{\mathrm{ISCO}}\))
\begin{equation}
I_{\mathrm{em}}(r) = 
\begin{cases}
I_0 \left[ \frac{1}{r - (r_{\mathrm{ISCO}} - 1)} \right]^2, & r > r_{\mathrm{ISCO}}, \\
0, & r \leq r_{\mathrm{ISCO}}.
\end{cases}
\label{eq:model1}
\end{equation}

Model II: Cubic power-law decay (cutoff at \(r_{\mathrm{ph}}\))
\begin{equation}
I_{\mathrm{em}}(r) = 
\begin{cases}
I_0 \left[ \frac{1}{r - (r_{\mathrm{ph}} - 1)} \right]^3, & r > r_{\mathrm{ph}}, \\
0, & r \leq r_{\mathrm{ph}}.
\end{cases}
\label{eq:model2}
\end{equation}

\begin{figure*}[t]
    \centering

    \begin{minipage}{0.31\textwidth}
        \centering
        \includegraphics[width=\linewidth]{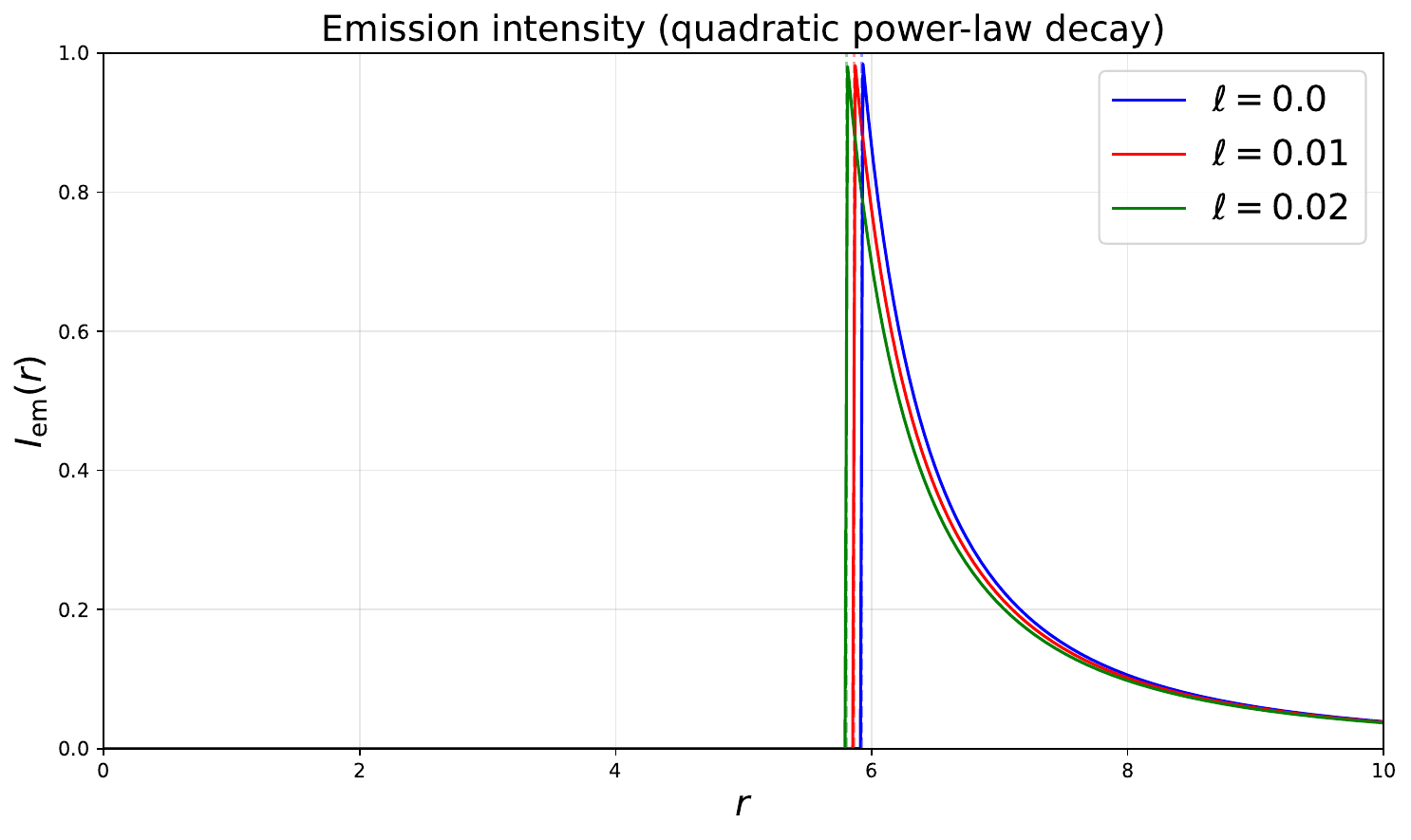}
        \makebox[\linewidth][c]{(a)}
    \end{minipage}
    \hfill
    \begin{minipage}{0.31\textwidth}
        \centering
        \includegraphics[width=\linewidth]{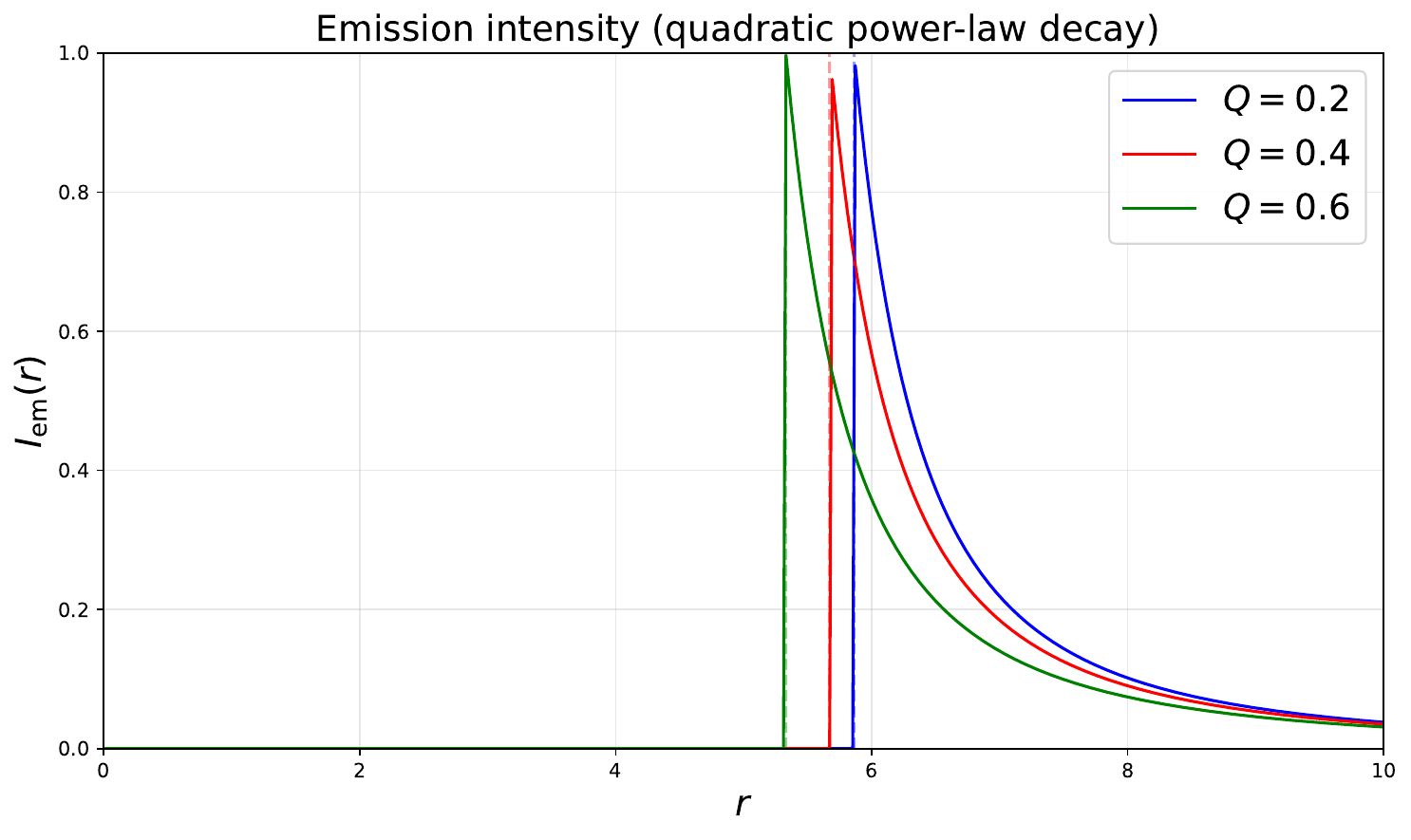}
        \makebox[\linewidth][c]{(b)}
    \end{minipage}
    \hfill
    \begin{minipage}{0.31\textwidth}
        \centering
        \includegraphics[width=\linewidth]{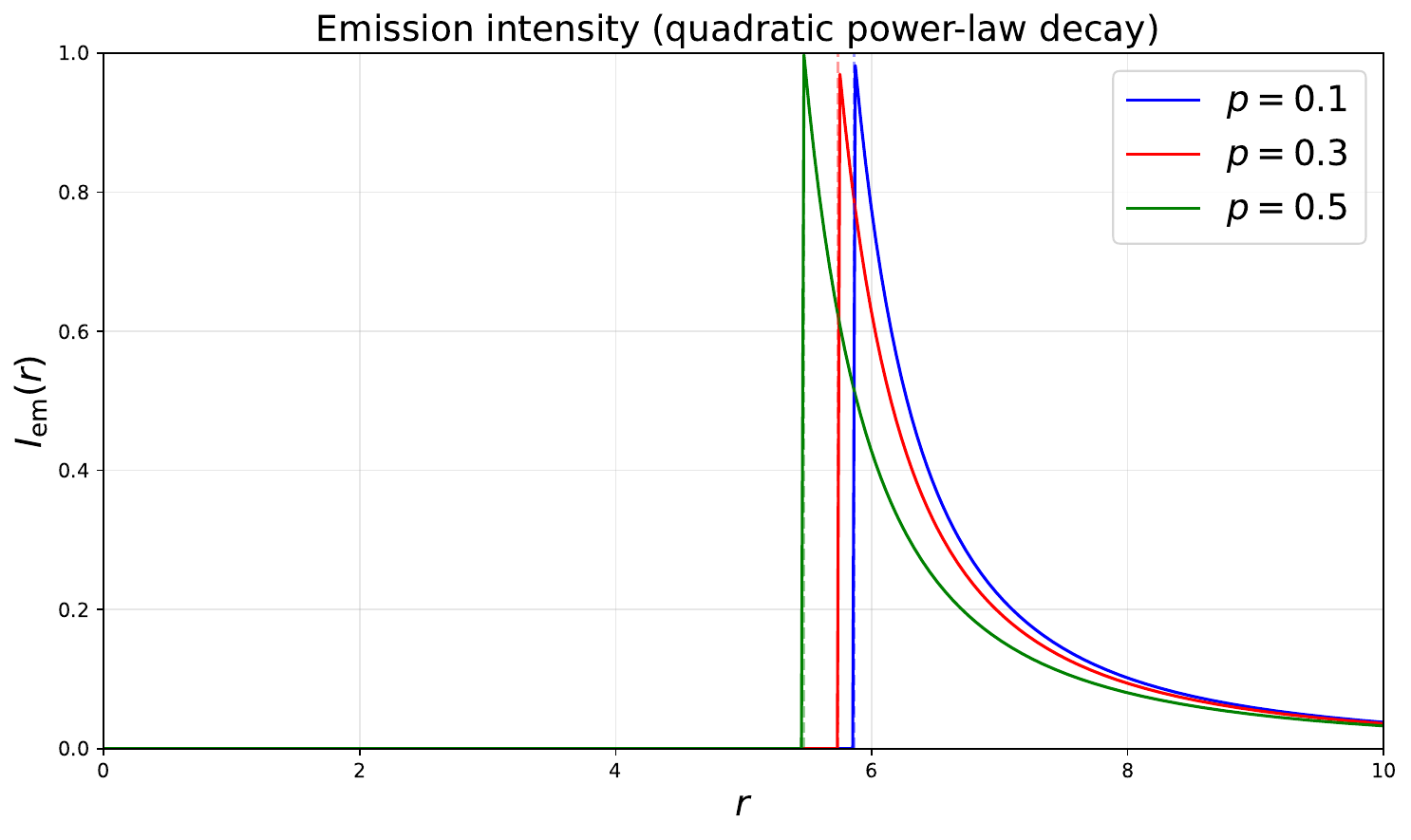}
        \makebox[\linewidth][c]{(c)}
    \end{minipage}

    \vspace{1em}

    \begin{minipage}{0.31\textwidth}
        \centering
        \includegraphics[width=\linewidth]{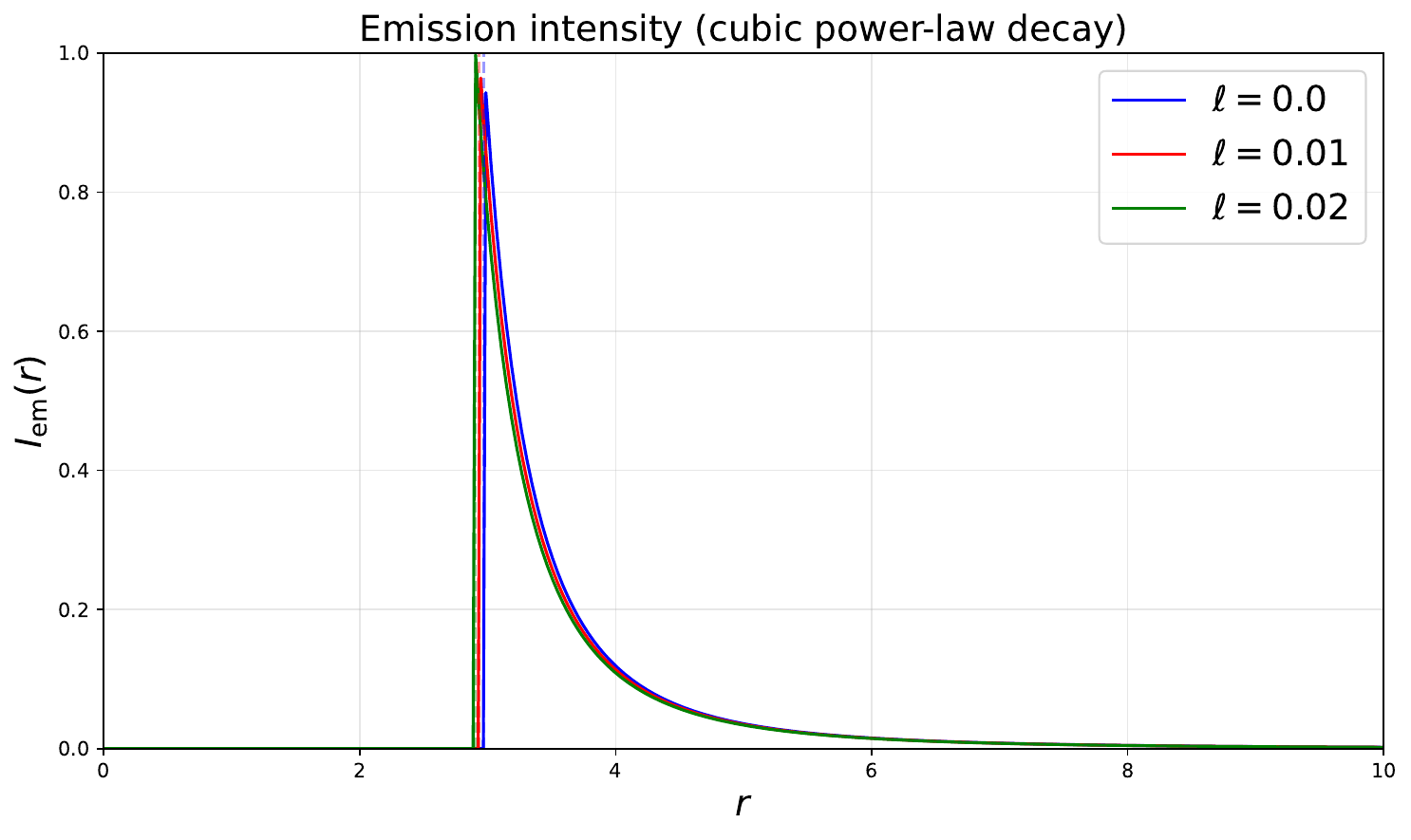}
        \makebox[\linewidth][c]{(d)}
    \end{minipage}
    \hfill
    \begin{minipage}{0.31\textwidth}
        \centering
        \includegraphics[width=\linewidth]{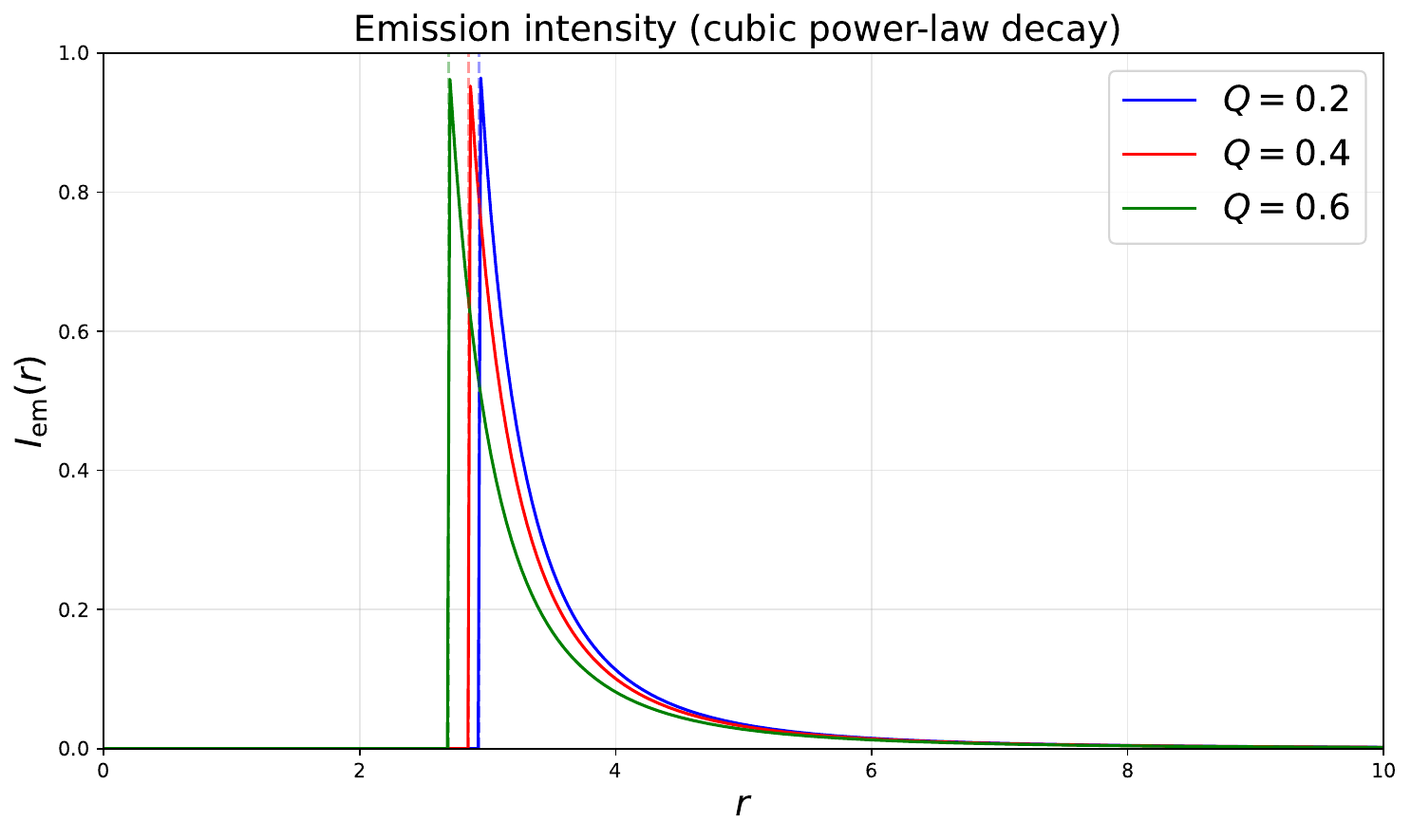}
        \makebox[\linewidth][c]{(e)}
    \end{minipage}
    \hfill
    \begin{minipage}{0.31\textwidth}
        \centering
        \includegraphics[width=\linewidth]{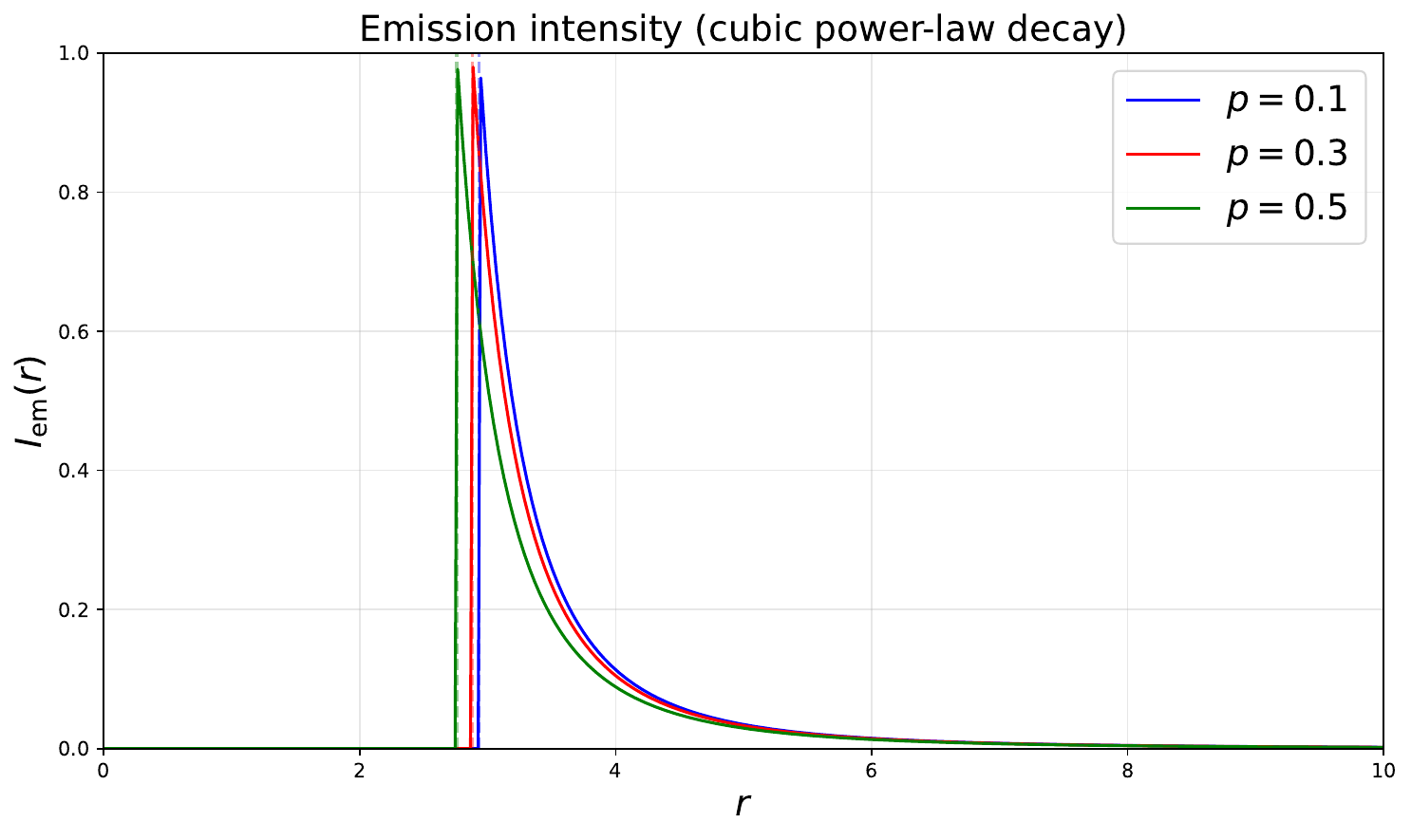}
        \makebox[\linewidth][c]{(f)}
    \end{minipage}

    \vspace{1em}

    \begin{minipage}{0.31\textwidth}
        \centering
        \includegraphics[width=\linewidth]{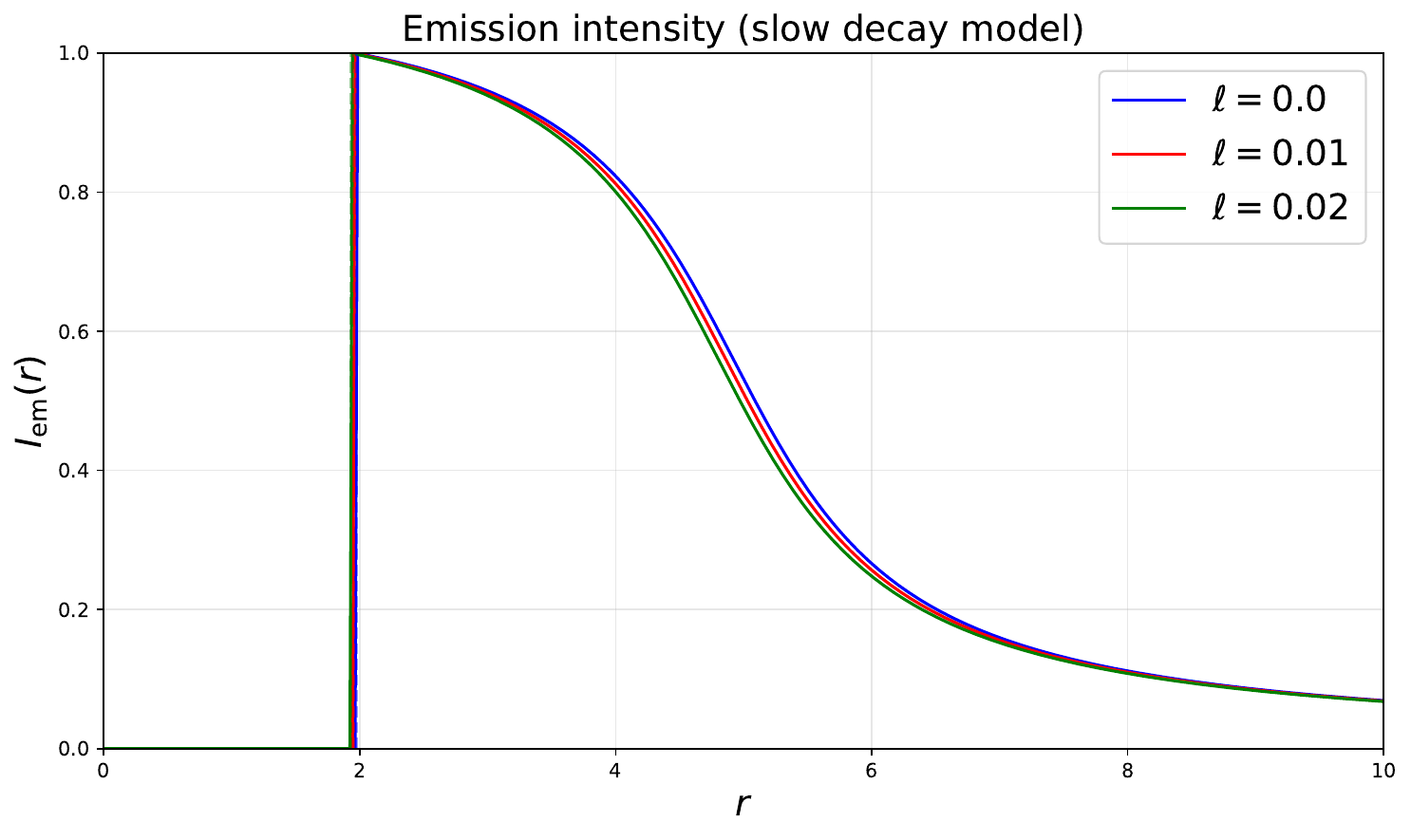}
        \makebox[\linewidth][c]{(g)}
    \end{minipage}
    \hfill
    \begin{minipage}{0.31\textwidth}
        \centering
        \includegraphics[width=\linewidth]{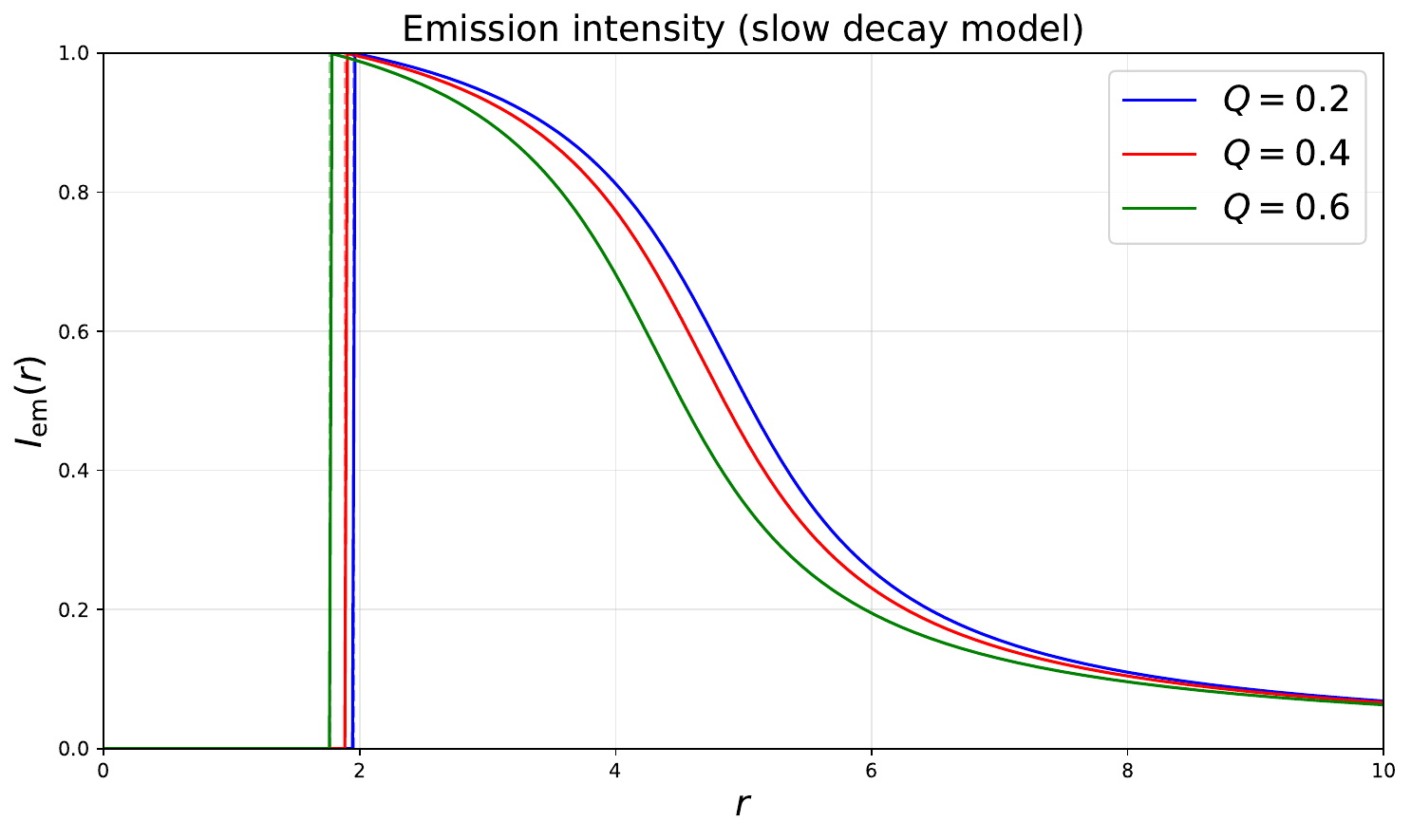}
        \makebox[\linewidth][c]{(h)}
    \end{minipage}
    \hfill
    \begin{minipage}{0.31\textwidth}
        \centering
        \includegraphics[width=\linewidth]{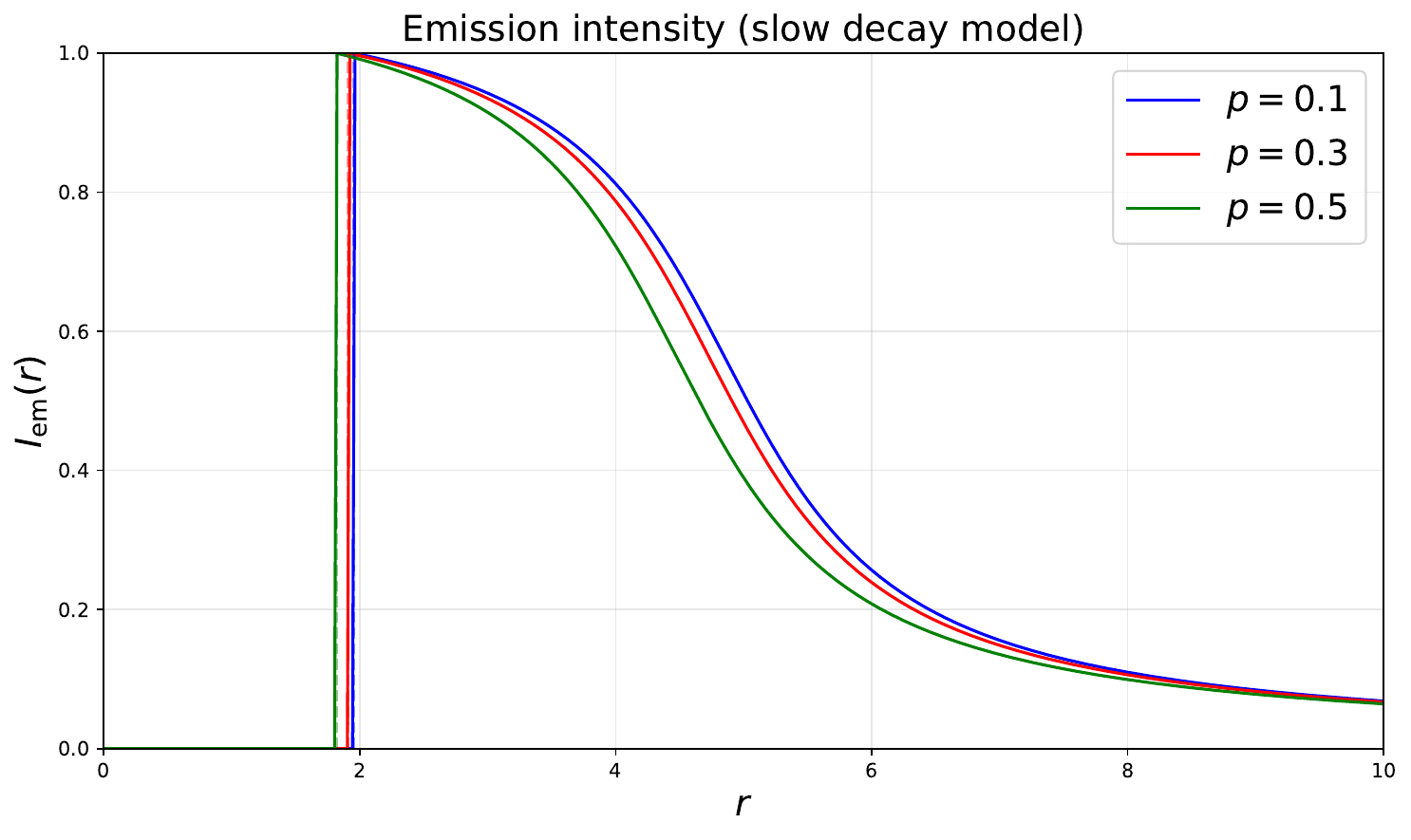}
        \makebox[\linewidth][c]{(i)}
    \end{minipage}

    \caption{Radial profiles of the emission intensity \(I_{\mathrm{em}}(r)\) for the three accretion-disk emission models. Panels (a), (d), and (g) show the results obtained by varying \(\ell\) while keeping \(Q=0.2\) and \(p=0.1\) fixed. Panels (b), (e), and (h) show the results obtained by varying \(Q\) with \(\ell=0.01\) and \(p=0.1\) fixed. Panels (c), (f), and (i) show the results obtained by varying \(p\) with \(\ell=0.01\) and \(Q=0.2\) fixed. The first, second, and third rows correspond to Models I, II, and III, respectively.}
    \label{fig:emission_curves}
\end{figure*}

Model III: Slow radial decay (cutoff at \(r_{\mathrm{h}}\))
\begin{equation}
I_{\mathrm{em}}(r) = 
\begin{cases}
I_0\frac{\pi/2 - \arctan(r - (r_{\mathrm{ISCO}} - 1))}{\pi/2 - \arctan(r_{\mathrm{h}} - (r_{\mathrm{ISCO}} - 1))}, & r > r_{\mathrm{h}}, \\
0, & r \leq r_{\mathrm{h}}.
\end{cases}
\label{eq:model3}
\end{equation}
Here, \(r_{\mathrm{h}}\), \(r_{\mathrm{ph}}\), and \(r_{\mathrm{ISCO}}\) denote the event-horizon radius, photon-sphere radius, and innermost stable circular orbit radius, respectively. Their corresponding numerical values are listed in Table \ref{tab:geometric_params}. For all three models, the emission intensity approaches \(I_0\) immediately outside the respective inner cutoff radius and decreases monotonically with increasing radius. Models I and II adopt quadratic and cubic power-law decay profiles, respectively, whereas Model III exhibits a comparatively slower radial decay. Figure ~\ref{fig:emission_curves} shows the emission-intensity profiles of the three accretion-disk models for different parameter values.

As shown in Figure ~\ref{fig:emission_curves}, the responses of the accretion-disk emission profiles to variations in the model parameters differ significantly among the three emission models.

Panels (a), (b), and (c) of Figure ~\ref{fig:emission_curves} show the emission-intensity profiles of Model I. The emission intensity approaches \(I_0\) just outside the innermost stable circular orbit and subsequently decays rapidly according to a quadratic power law. Variations in \(\ell\), \(Q\), and \(p\) shift the inner cutoff radius. Meanwhile, the emission profiles outside the cutoff radius also change accordingly. In particular, variations in \(\ell\) produce relatively small differences in the outer emission profiles, whereas variations in \(Q\) and \(p\) lead to more pronounced differences.

Panels (d), (e), and (f) of Figure ~\ref{fig:emission_curves} show the emission-intensity profiles of Model II. Owing to its cubic power-law decay, the emission is more concentrated just outside the photon-sphere radius and decays more rapidly than in Model I. As the model parameters vary, the photon-sphere radius \(r_{\mathrm{ph}}\) shifts, thereby changing the inner cutoff of the emission region. The emission profiles outside the cutoff radius also exhibit corresponding differences, which gradually diminish at larger radii.

Panels (g), (h), and (i) of Figure ~\ref{fig:emission_curves} show the emission-intensity profiles of Model III. Compared with the first two models, this model exhibits a more gradual radial decay. The emission intensity approaches \(I_0\) just outside the event horizon and remains nonzero over a relatively broad radial range. As \(\ell\), \(Q\), and \(p\) increase, the event-horizon radius generally shifts toward smaller radial values. Meanwhile, the profiles corresponding to different parameter values exhibit appreciable differences at intermediate radii, but gradually converge in the region \(r\geq 8\). This indicates that variations in the model parameters have a more pronounced effect on the emission profiles near the event horizon and at intermediate radii, whereas their influence becomes weaker at larger radii.

\subsection{\label{sec:leve4.3}Observed Intensity and Two-Dimensional Optical Appearance}

We consider a static, geometrically thin accretion disk surrounding the black hole, with radiation emitted isotropically in the rest frame of the emitting source. Let \(\nu_e\) denote the photon frequency at the emission point and \(\nu_o\) the frequency measured by the observer. According to Liouville's theorem, the specific intensities at the two locations are related by \cite{ref61,ref68,ref69,ref70,ref88}
\begin{equation}
I_o(r, \nu_o) = g^3 I_e(r, \nu_e).
\label{eq:intensity}
\end{equation}
Here, \(g = \frac{\nu_o}{\nu_e}\) is the redshift factor, which is determined by the normalized four-velocities of the observer and the emitting source. The quantities \(\nu_o\) and \(\nu_e\) denote the observed and emitted photon frequencies, respectively, while \(I_o(r, \nu_o)\) and \(I_e(r, \nu_e)\) represent the corresponding specific intensities at a given radius. For a static observer, the four-velocity satisfies
\begin{equation}
g_{\mu\nu} u^\mu u^\nu = -1,
\label{eq:four_velocity}
\end{equation}
and only its time component is nonzero. It therefore follows that
\begin{equation}
u^t = \frac{1}{\sqrt{F(r)}}.
\label{eq:u_t}
\end{equation}
Consequently, the time component of the four-velocity of a static observer at infinity is
\begin{equation}
u_o^t = \frac{1}{\sqrt{F(\infty)}} = \sqrt{1 - \ell},
\label{eq:u_o_t}
\end{equation}
whereas the time component of the four-velocity of a static emitter located at \(r_e\) is
\begin{equation}
u_e^t = \frac{1}{\sqrt{F(r_e)}}.
\label{eq:u_e_t}
\end{equation}
The photon frequency measured by an observer with four-velocity \(u^\mu\) is given by
\begin{equation}
\nu = -k_\mu u^\mu = E u^t,
\label{eq:photon_frequency}
\end{equation}
where \(k^\mu\) is the photon four-momentum. Since the conserved photon energy \(E\) remains constant along the photon trajectory, the redshift factor is given by the ratio of the time components of the four-velocities of the observer and the emitter. We thus obtain
\begin{equation}
g = \frac{\nu_o}{\nu_e} = \frac{E u_o^t}{E u_e^t} = \frac{E \sqrt{1-\ell}}{E / \sqrt{F(r_e)}} = \sqrt{F(r_e)(1-\ell)}.
\label{eq:redshift_factor}
\end{equation}
In the limit \(\ell \to 0\), this expression reduces to \(g = \sqrt{F(r_e)}\), recovering the standard result for an asymptotically flat spacetime. We note that the static-emitter approximation is adopted in this work to simplify the calculation of frequency shifts during photon propagation. In Model III, the emission region is assumed to extend toward the event horizon. However, a static observer cannot remain at rest at the event horizon. This model is therefore intended only to examine the phenomenological effects of the emission profile near the horizon, rather than to describe the actual motion of accreting matter in this region. We also neglect the Doppler effect associated with the orbital motion of the accretion disk.

The frequency-integrated total observed intensity is obtained by integrating the observed specific intensity across the entire frequency range. Since the redshift factor \(g\) remains constant for a given emission point and \(d\nu_o=g\,d\nu_e\), we obtain \cite{ref88}
\begin{equation}
\begin{split}
I_{\mathrm{obs}}(r)
&= \int I_o(r,\nu_o)\,d\nu_o
 = \int g^4 I_e(r,\nu_e)\,d\nu_e \\
&= \big[(1-\ell)F(r)\big]^2 I_{\mathrm{em}}(r).
\end{split}
\label{eq:total_intensity}
\end{equation}
Here, \(I_{\mathrm{em}}(r)=\int I_e(r,\nu_e)d\nu_e\) denotes the frequency-integrated emission intensity at the source. Thus, the above expression describes the total frequency-integrated observed intensity rather than the monochromatic specific intensity.

\begin{figure*}[t]
    \centering

    \begin{minipage}{0.31\textwidth}
        \centering
        \includegraphics[width=\linewidth]{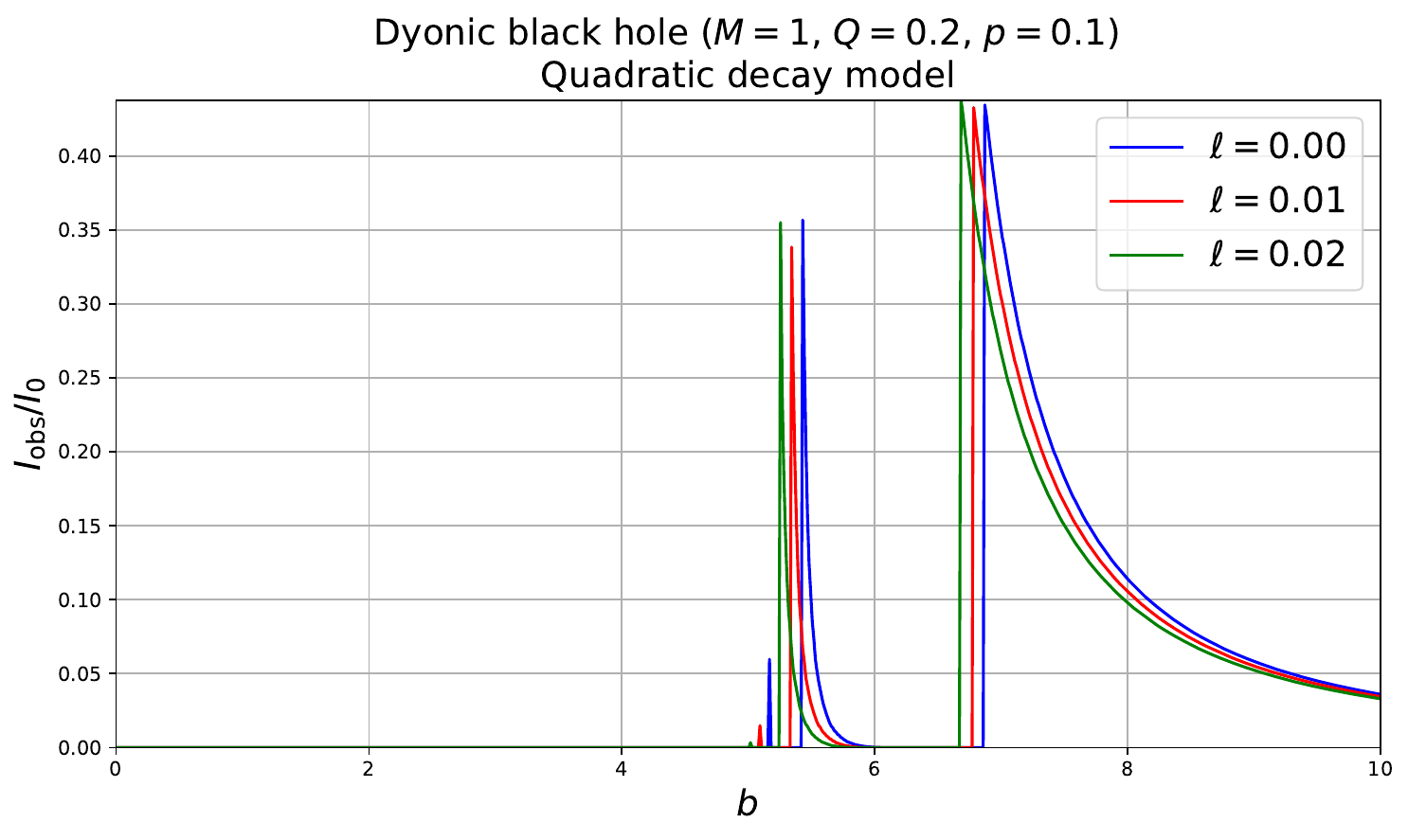}
        \\(a)
    \end{minipage}
    \hfill
    \begin{minipage}{0.31\textwidth}
        \centering
        \includegraphics[width=\linewidth]{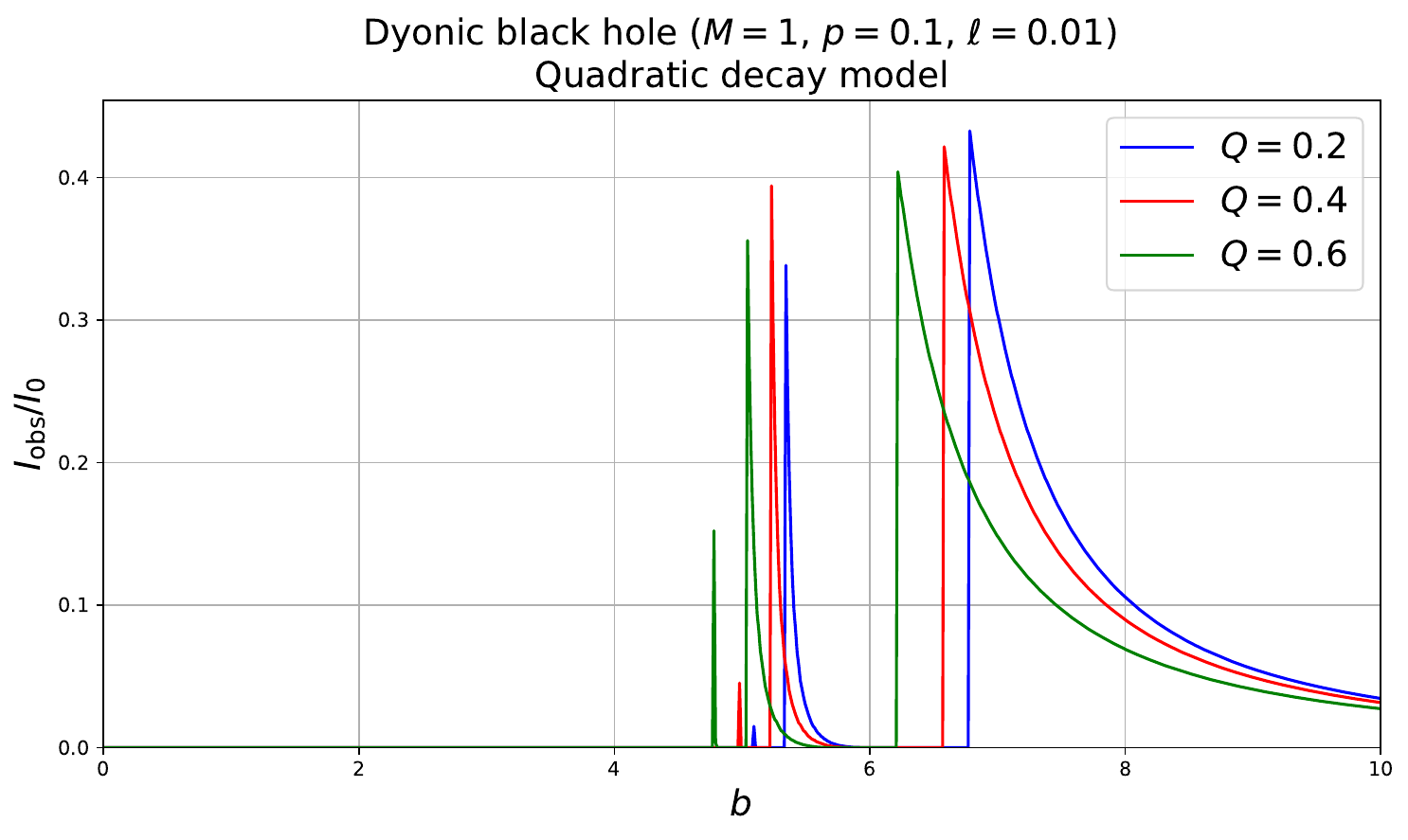}
        \\(b)
    \end{minipage}
    \hfill
    \begin{minipage}{0.31\textwidth}
        \centering
        \includegraphics[width=\linewidth]{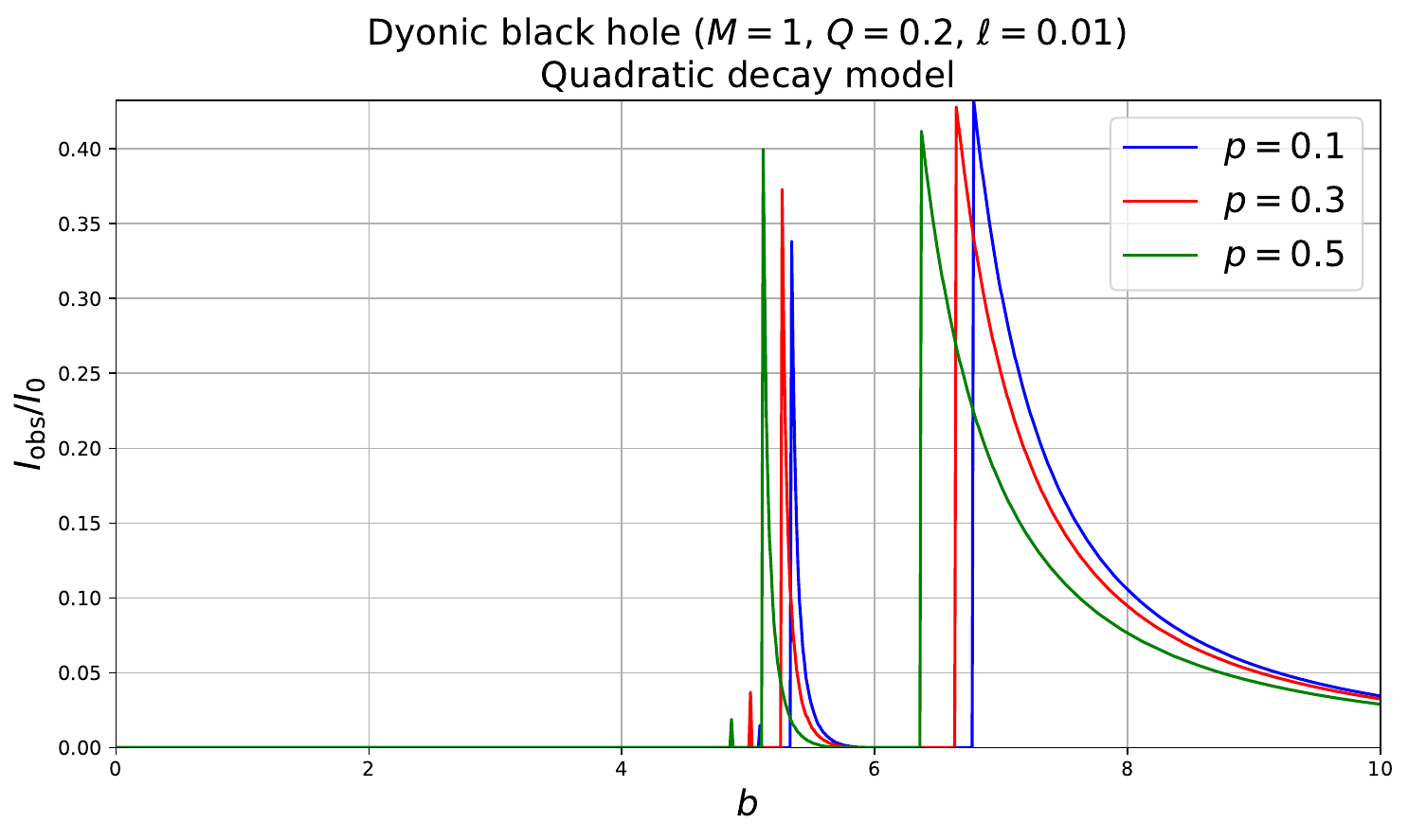}
        \\(c)
    \end{minipage}

    \vspace{0.8em}

    \begin{minipage}{0.31\textwidth}
        \centering
        \includegraphics[width=\linewidth]{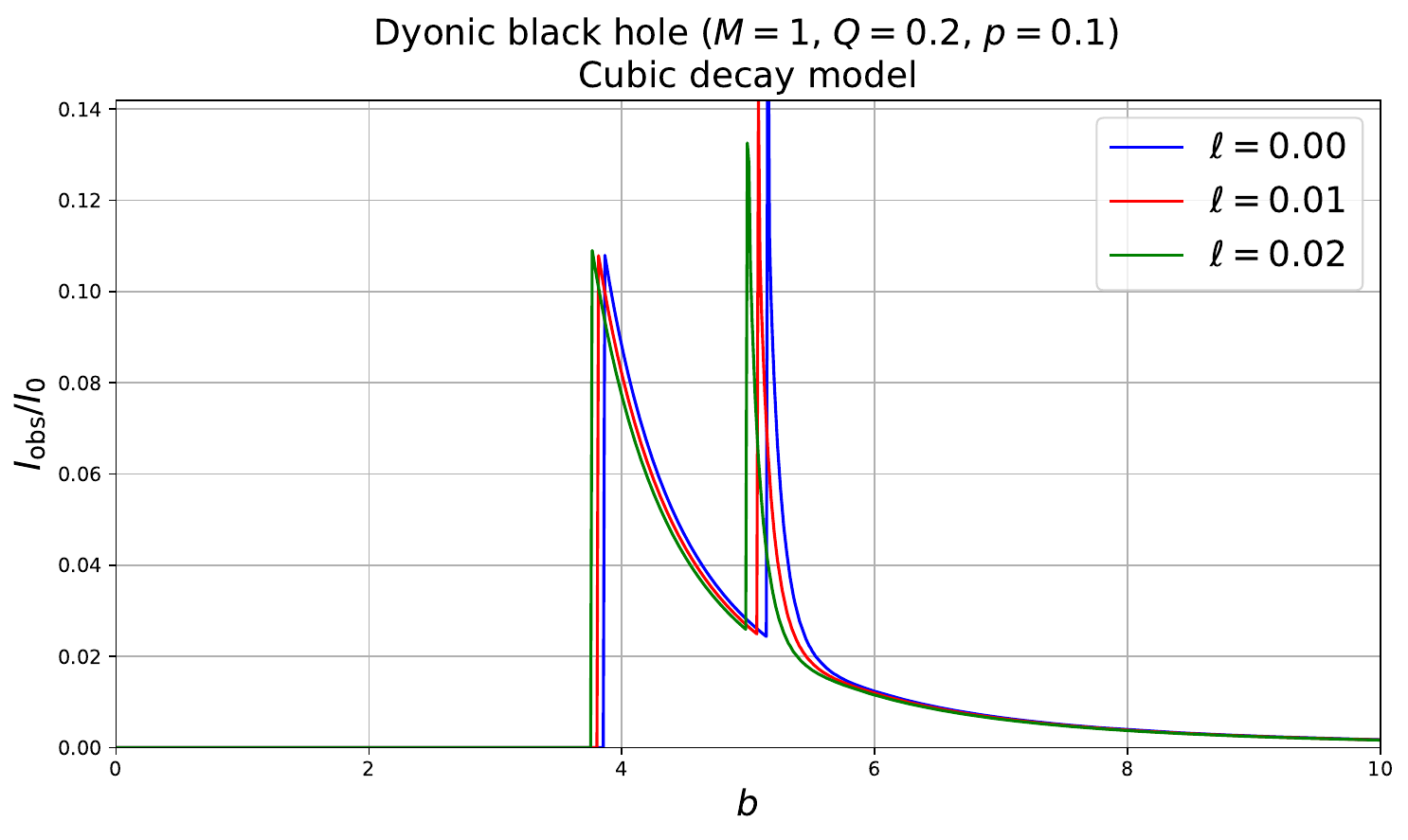}
        \\(d)
    \end{minipage}
    \hfill
    \begin{minipage}{0.31\textwidth}
        \centering
        \includegraphics[width=\linewidth]{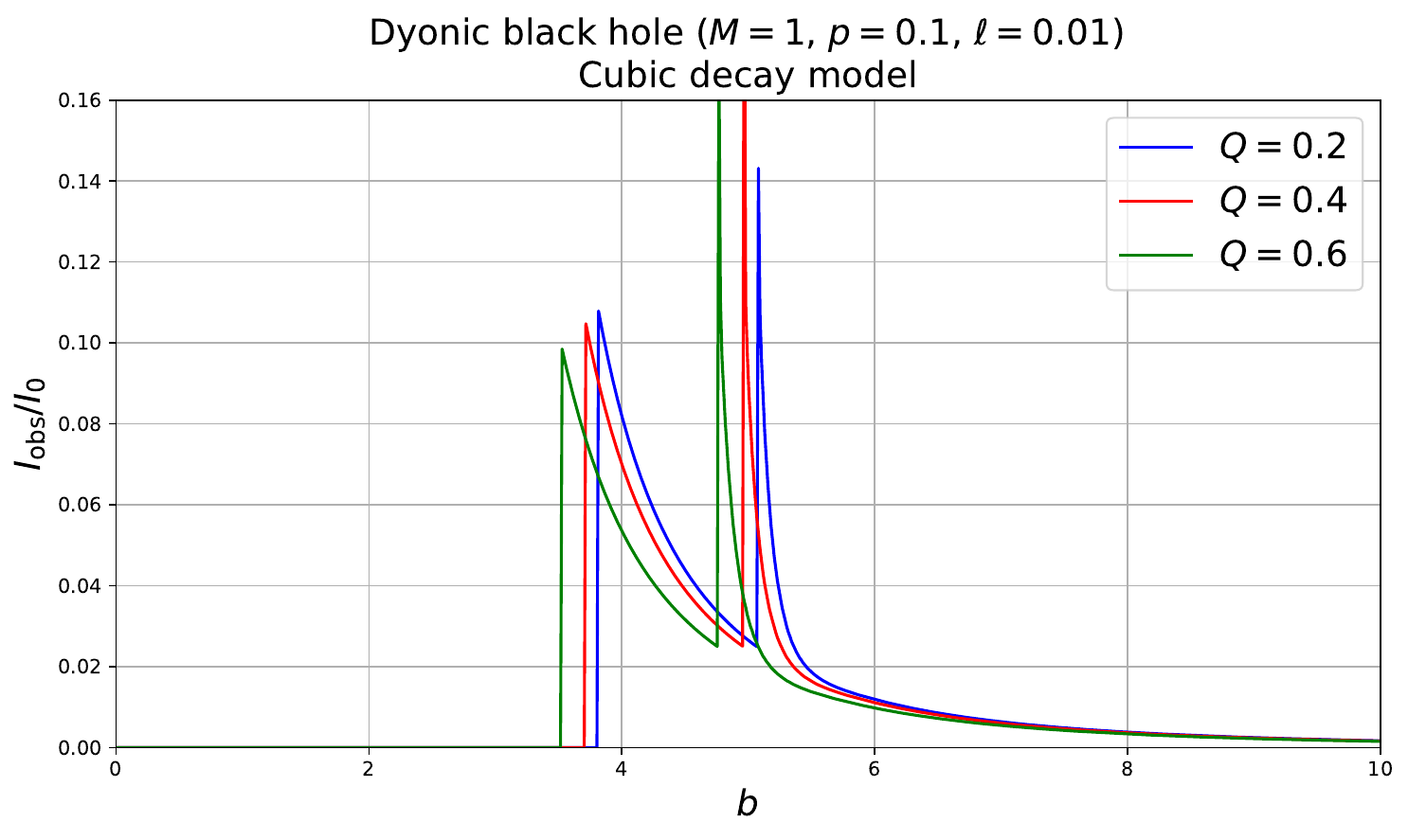}
        \\(e)
    \end{minipage}
    \hfill
    \begin{minipage}{0.31\textwidth}
        \centering
        \includegraphics[width=\linewidth]{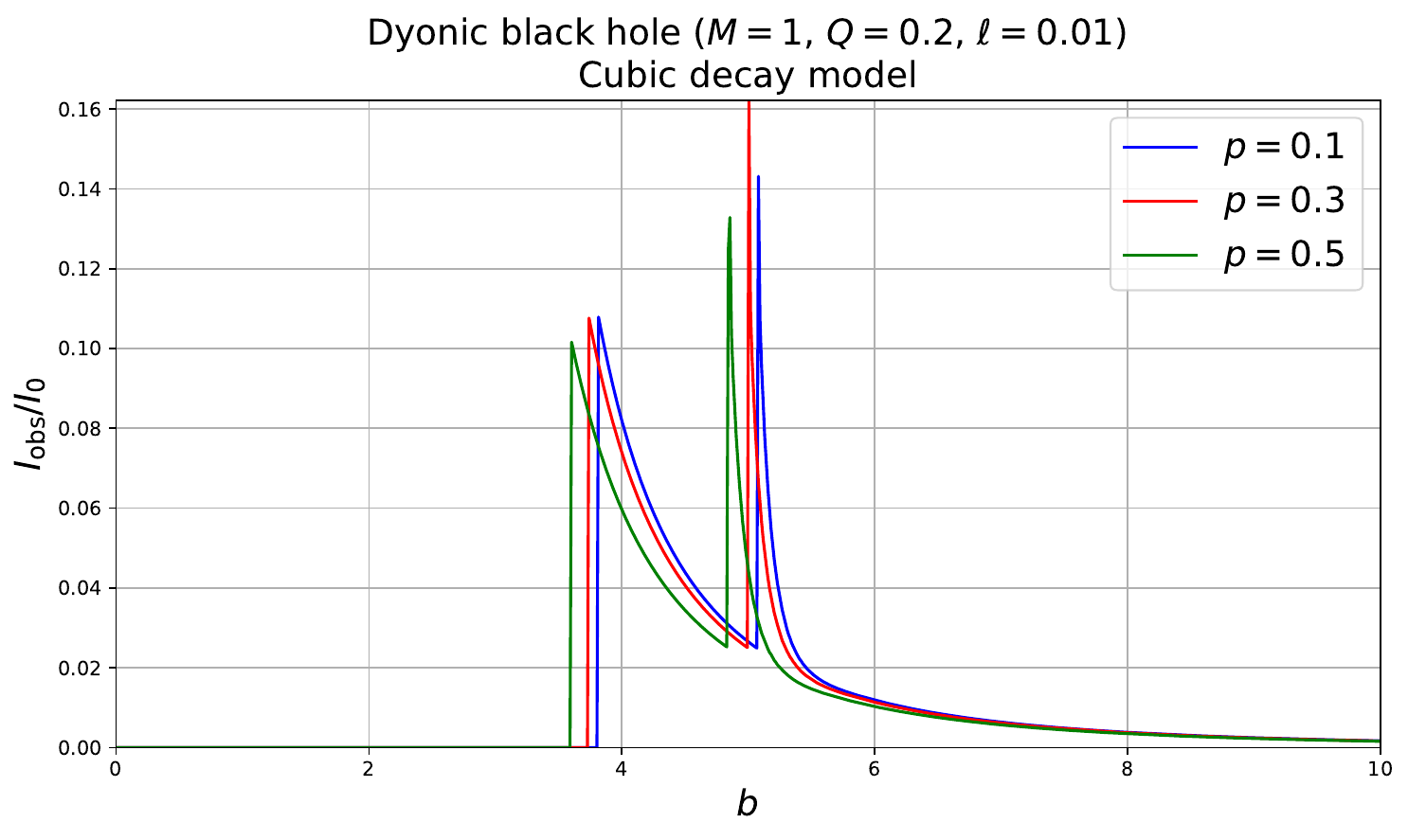}
        \\(f)
    \end{minipage}

    \vspace{0.8em}

    \begin{minipage}{0.31\textwidth}
        \centering
        \includegraphics[width=\linewidth]{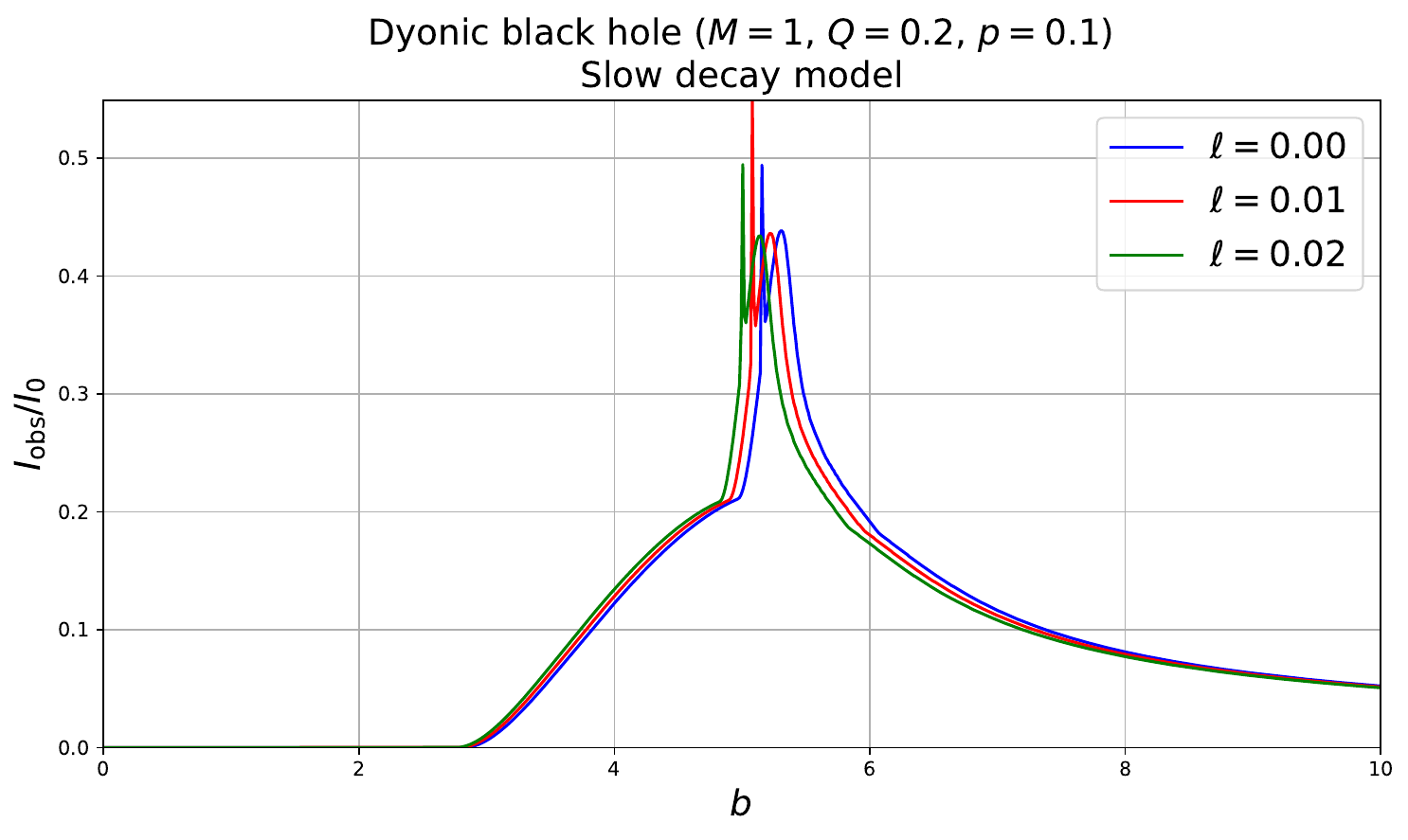}
        \\(g)
    \end{minipage}
    \hfill
    \begin{minipage}{0.31\textwidth}
        \centering
        \includegraphics[width=\linewidth]{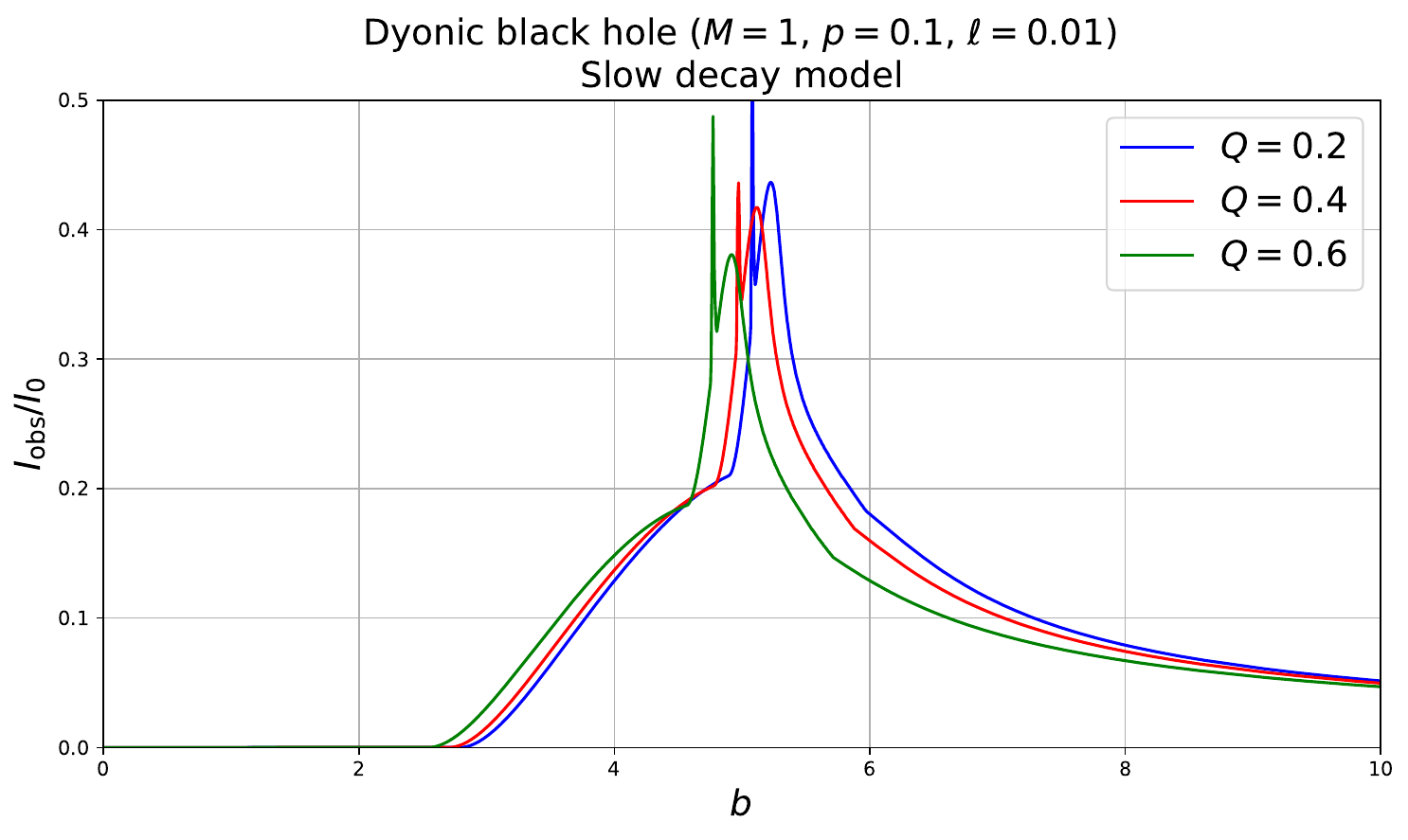}
        \\(h)
    \end{minipage}
    \hfill
    \begin{minipage}{0.31\textwidth}
        \centering
        \includegraphics[width=\linewidth]{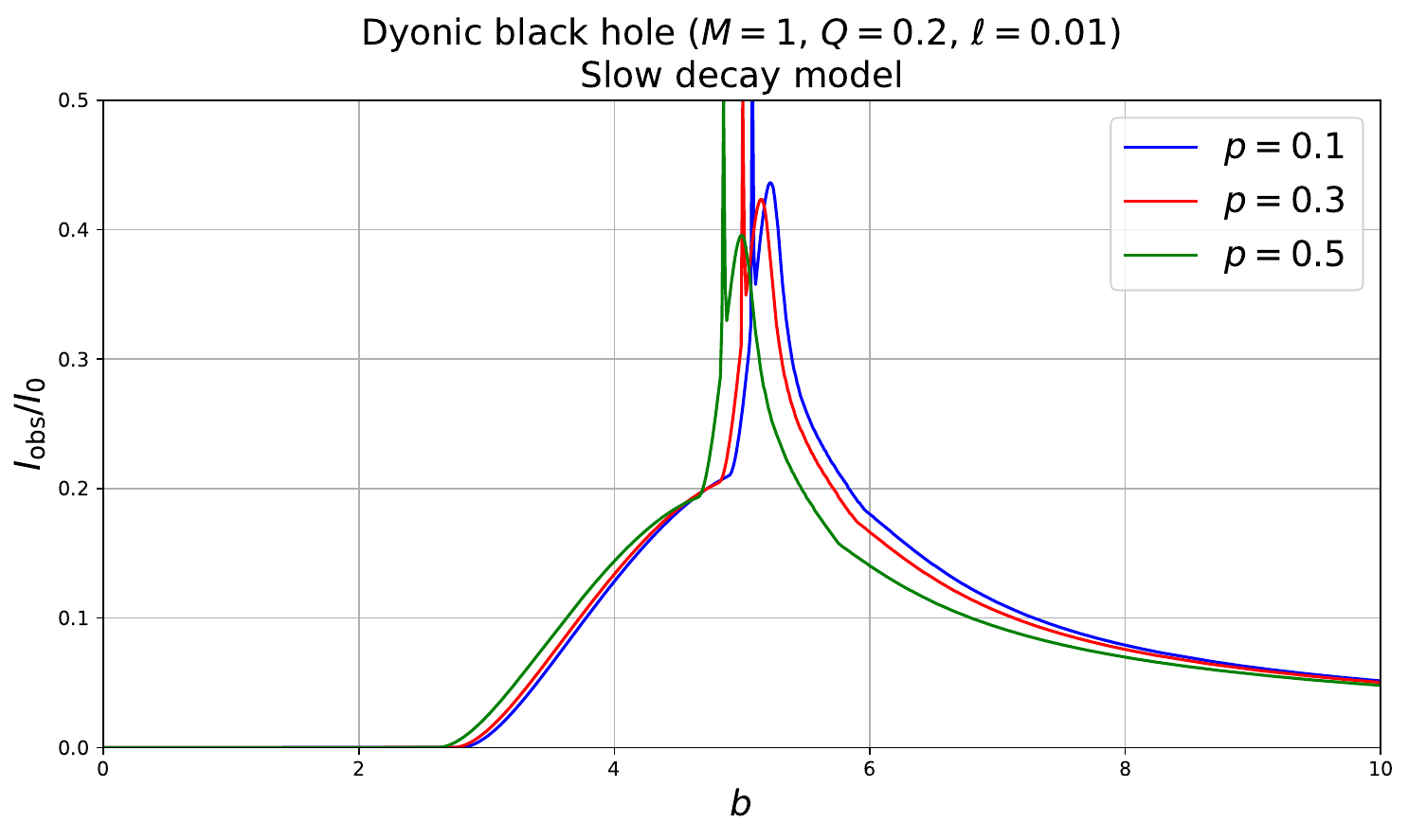}
        \\(i)
    \end{minipage}

    \caption{Total observed intensity \(I_{\mathrm{obs}}(b)\) as a function of the impact parameter for the three accretion-disk emission models and different parameter values. Panels (a), (d), and (g) show the results obtained by varying \(\ell\) while keeping \(Q=0.2\) and \(p=0.1\) fixed. Panels (b), (e), and (h) show the results obtained by varying \(Q\) with \(\ell=0.01\) and \(p=0.1\) fixed. Panels (c), (f), and (i) show the results obtained by varying \(p\) with \(\ell=0.01\) and \(Q=0.2\) fixed. The first, second, and third rows correspond to Models I, II, and III, respectively.}
    \label{fig:total_obs_intensity}
\end{figure*}

It should be noted that, during backward ray tracing, a photon traced from the observer toward the black hole may cross the accretion disk one or more times. At each intersection, the radiation emitted by the disk at the corresponding emission radius contributes to the intensity received by the observer. Since the disk is assumed to be optically thin and photon absorption and scattering during propagation are neglected, the total observed intensity can be expressed as the sum of the radiation contributions from all disk intersections along the same photon trajectory \cite{ref15,ref55,ref56,ref60,ref61}
\begin{equation}
I_{\mathrm{obs}}(b)
=\sum_{m=1}^{3}
[(1-\ell)F(r_m(b))]^2 I_{\mathrm{em}}(r_m(b)).
\label{eq:total_obs_intensity}
\end{equation}
Here, the factor \(g^4=[(1-\ell)F(r_m)]^2\) accounts for the combined effects of Liouville's theorem and gravitational redshift, \(b\) is the photon impact parameter, and \(r_m(b)\) denotes the emission radius at the \(m\)-th intersection of a backward-traced photon trajectory with the accretion disk. This quantity is determined by the photon trajectory and corresponds to the transfer functions of different image orders defined above. As the image order increases, higher-order images are generally subject to stronger demagnification, and their radiation contributions become progressively weaker. Therefore, in our numerical calculations, we retain the leading contributions from the first three image orders and neglect higher-order terms. Figure~\ref{fig:total_obs_intensity} shows the total observed intensity \(I_{\mathrm{obs}}(b)\) as a function of the impact parameter for different parameter combinations and the three accretion-disk emission models.

As shown in panels (a), (b), and (c) of Figure ~\ref{fig:total_obs_intensity}, the total observed intensity profiles of Model I exhibit three distinct peak-like structures. Based on the radiative characteristics of different image orders, these structures are associated, from left to right, with the photon-ring, lensing-ring, and direct-emission contributions, respectively. The first peak on the left is considerably weaker than the other two and does not dominate the total observed intensity profile. The second peak is relatively sharp, whereas the third peak on the right, which is mainly associated with direct emission, makes the most prominent contribution. As \(\ell\), \(Q\), and \(p\) increase, the peak positions generally shift toward smaller impact parameters, accompanied by changes in the peak heights and the corresponding intensity profiles.

Panels (d), (e), and (f) of Figure ~\ref{fig:total_obs_intensity} show the total observed intensity profiles of Model II. In contrast to Model I, this model exhibits two prominent peak-like structures. The left peak is a composite feature produced by the superposition of radiation associated with the photon ring and the lensing ring, whereas the right peak is primarily associated with direct emission. Since the inner cutoff radius in Model II is set to the photon-sphere radius \(r_{\mathrm{ph}}\), its emission profile is closely related to the location of the photon sphere. As the model parameters vary, the photon-sphere radius and the intersection positions of photon trajectories with the accretion disk change accordingly, leading to variations in the peak positions and intensity profiles of the total observed intensity.

Panels (g), (h), and (i) of Figure ~\ref{fig:total_obs_intensity} show the total observed intensity profiles of Model III. Owing to its relatively gradual radial decay, the accretion disk continues to make a substantial radiative contribution over a broad radial range. Consequently, the total observed intensity profile exhibits a broad peak-like background, with sharper local features emerging near the peak. Compared with the first two models, the peak-like structures associated with different image orders overlap more strongly in impact-parameter space, making their boundaries less distinct. Nevertheless, composite emission features associated with higher-order images and an outer peak region dominated by direct emission can still be identified. Variations in the model parameters also lead to corresponding changes in the peak positions and the intensity profiles near the peak.

Exploiting spherical symmetry, we project the one-dimensional observed intensity profile \(I_{\mathrm{obs}}(b)\) onto the two-dimensional observer's image plane \cite{ref15,ref55,ref56,ref61,ref62}
\begin{equation}
I(x, y) = I_{\mathrm{obs}}\left(\sqrt{x^2 + y^2}\right),
\label{eq:2d_intensity}
\end{equation}
where \((x,y)\) are Cartesian coordinates on the observer's sky plane. Figures 8–10 show the two-dimensional optical images obtained for different parameter combinations under the three accretion-disk emission models, respectively.

\begin{figure*}[t]
    \centering

    \begin{minipage}{0.31\textwidth}
        \centering
        \includegraphics[width=\linewidth]{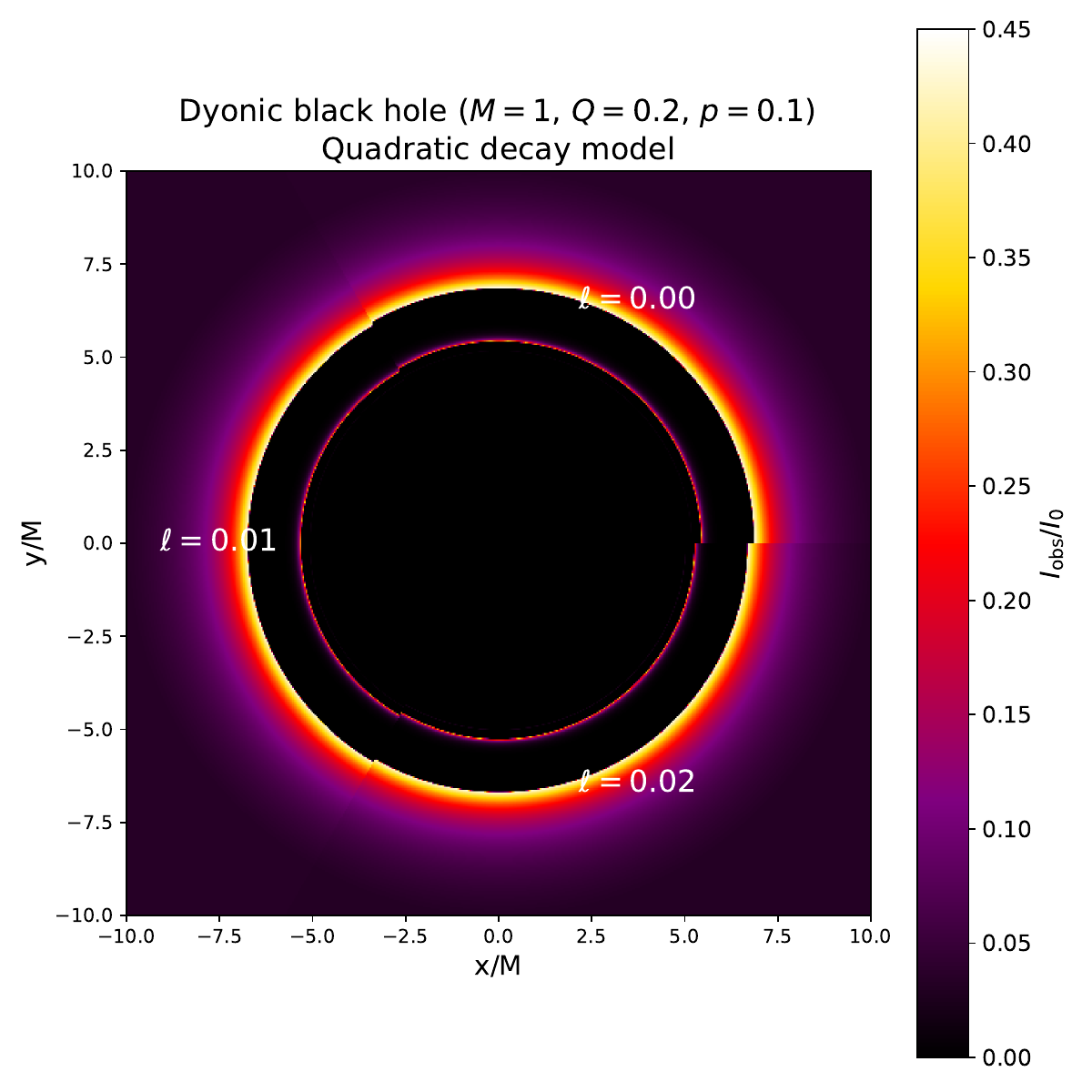}
        \\(a) \(\ell\)
    \end{minipage}
    \hfill
    \begin{minipage}{0.31\textwidth}
        \centering
        \includegraphics[width=\linewidth]{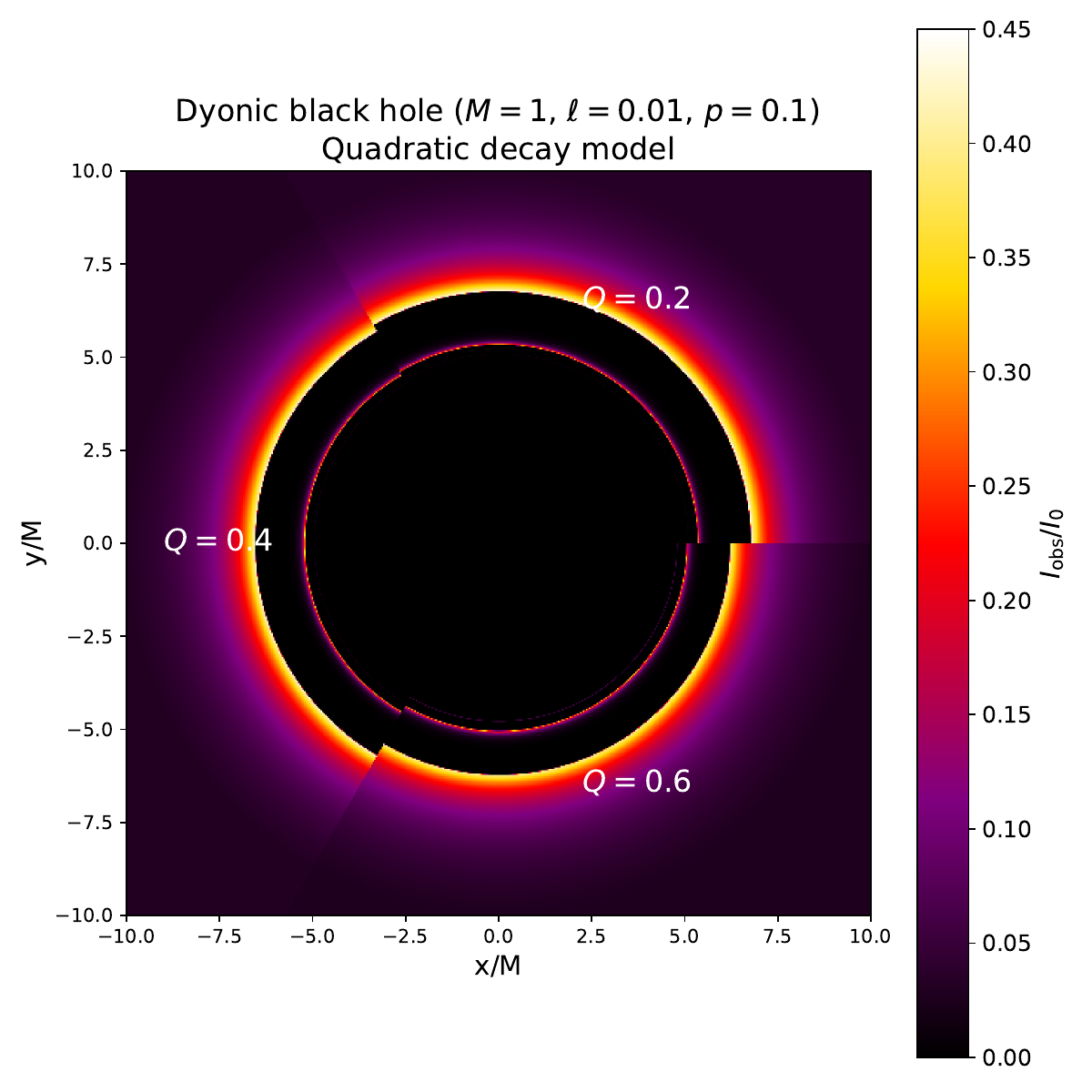}
        \\(b) \(Q\)
    \end{minipage}
    \hfill
    \begin{minipage}{0.31\textwidth}
        \centering
        \includegraphics[width=\linewidth]{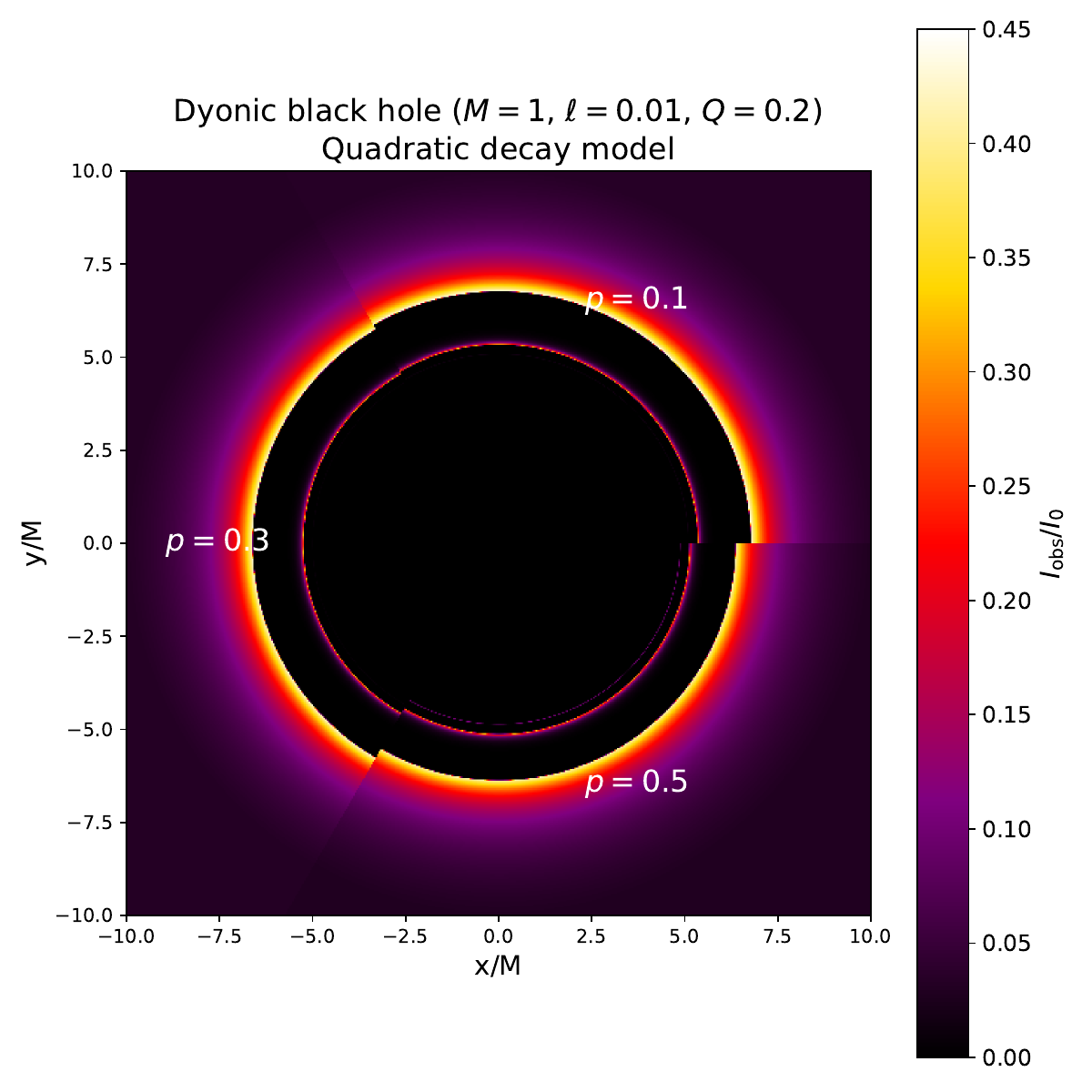}
        \\(c) \(p\)
    \end{minipage}

    \vspace{1ex}
    \caption{Two-dimensional optical images for Model I with varying model parameters. Panels (a), (b), and (c) show the images obtained by varying the Lorentz-symmetry-breaking parameter \(\ell\), the electric charge \(Q\), and the magnetic charge \(p\), respectively, while keeping the other model parameters fixed. Each panel combines the images corresponding to the different values of the respective parameter.}
    \label{fig:2d_images_model1}
\end{figure*}

As shown in Figure ~\ref{fig:2d_images_model1}, the contribution of the photon ring to the observed intensity is negligibly small. Consequently, the two-dimensional optical images exhibit two clearly distinguishable bright rings. The thin inner ring corresponds to the lensing ring, whereas the broader and fainter outer ring is associated with direct emission. The central dark region represents the black hole shadow.

A comparison of panels (a), (b), and (c) of Figure ~\ref{fig:2d_images_model1} reveals the effects of the model parameters on the image morphology. As \(\ell\) increases (panel (a)), the radii of both rings decrease appreciably, their separation becomes slightly smaller, and their brightness decreases mildly. Increasing the electric and magnetic charges (panels (b) and (c)) also reduces the ring radii, with effects more pronounced than those induced by variations in \(\ell\). As discussed above, the intensity associated with the first peak is extremely weak, leaving the contributions from the other two peaks dominant. Consequently, the double-ring structure of Model I persists throughout the parameter ranges considered, with both rings remaining clearly distinguishable.

\begin{figure*}[t]
    \centering

    \begin{minipage}{0.31\textwidth}
        \centering
        \includegraphics[width=\linewidth]{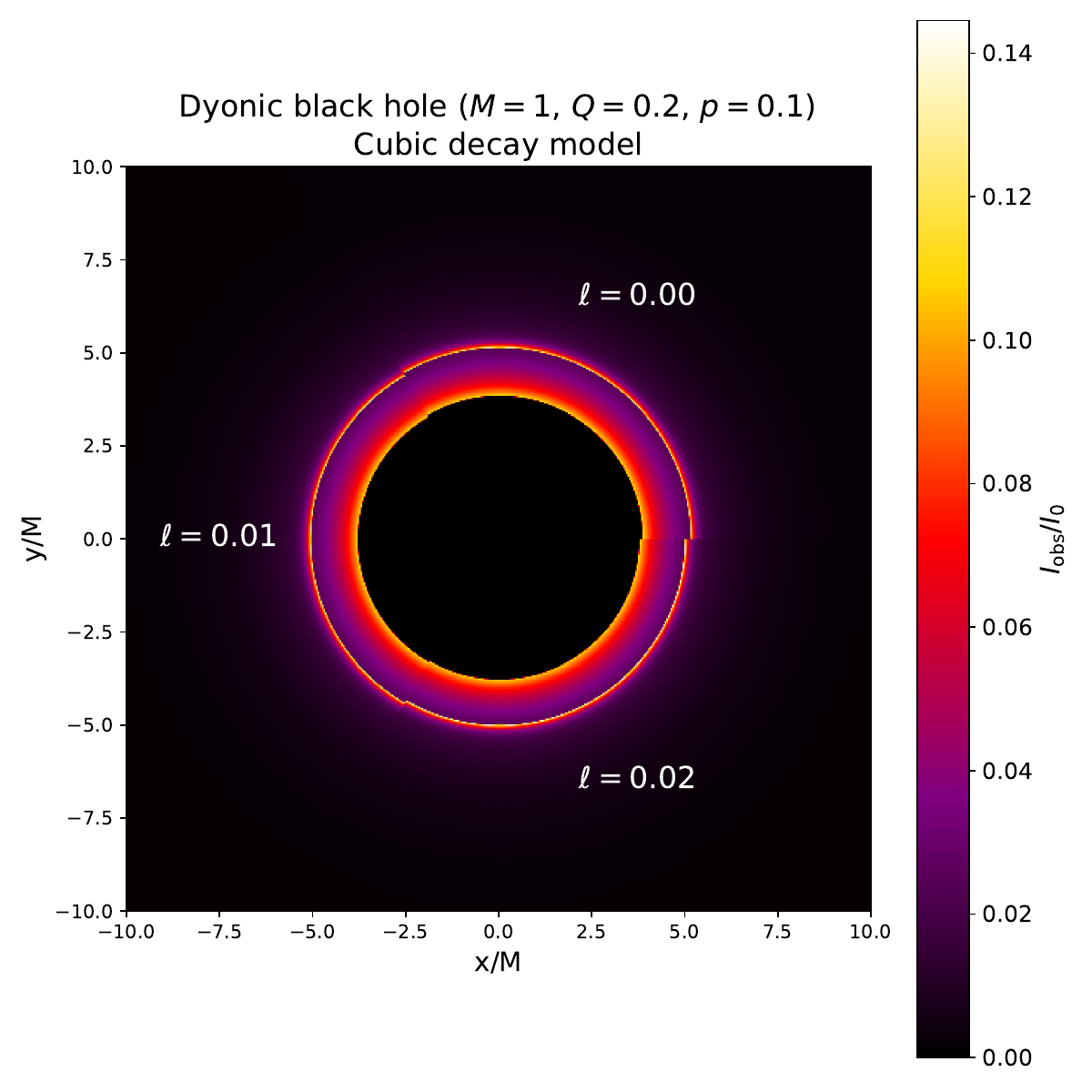}
        \\(a) \(\ell\)
    \end{minipage}
    \hfill
    \begin{minipage}{0.31\textwidth}
        \centering
        \includegraphics[width=\linewidth]{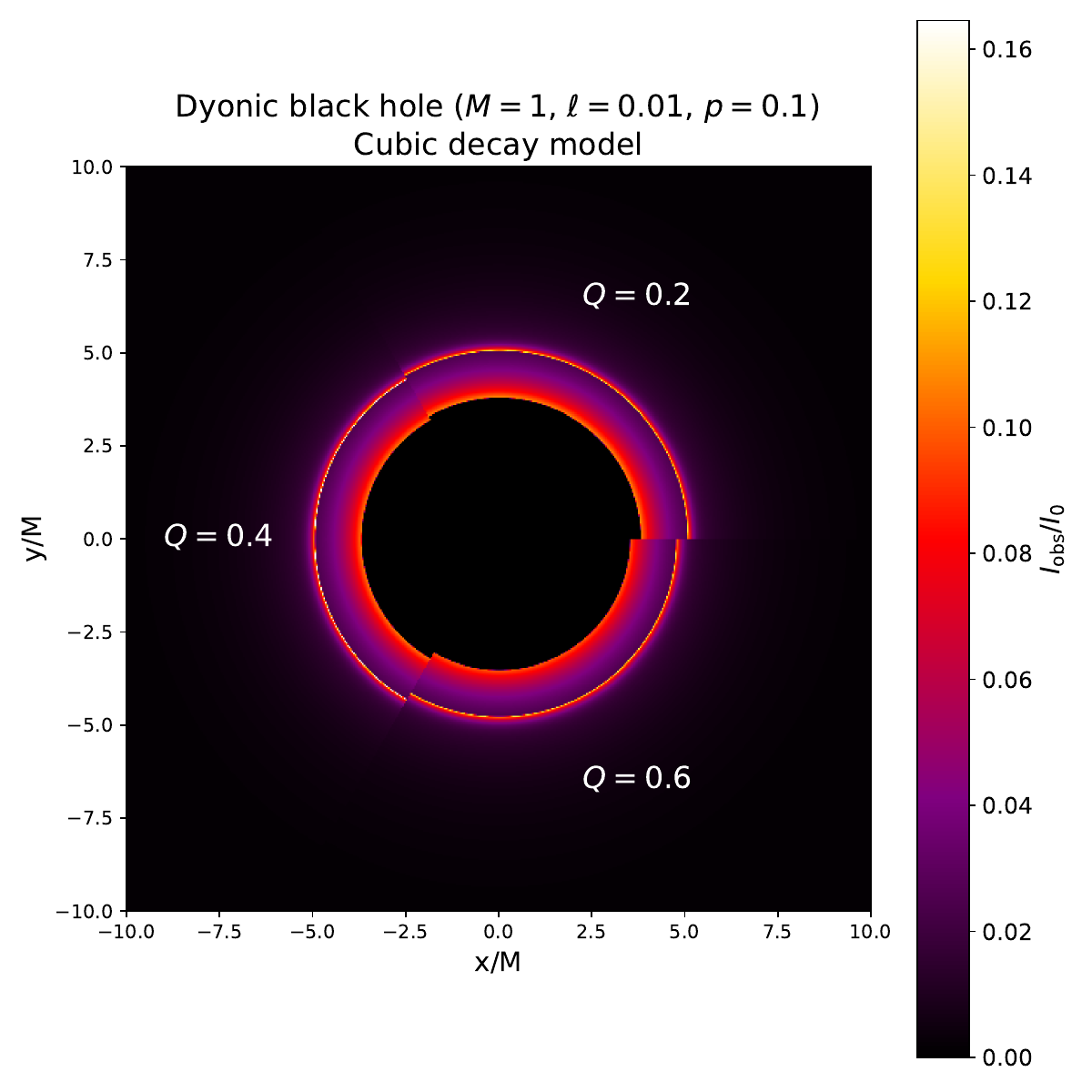}
        \\(b) \(Q\)
    \end{minipage}
    \hfill
    \begin{minipage}{0.31\textwidth}
        \centering
        \includegraphics[width=\linewidth]{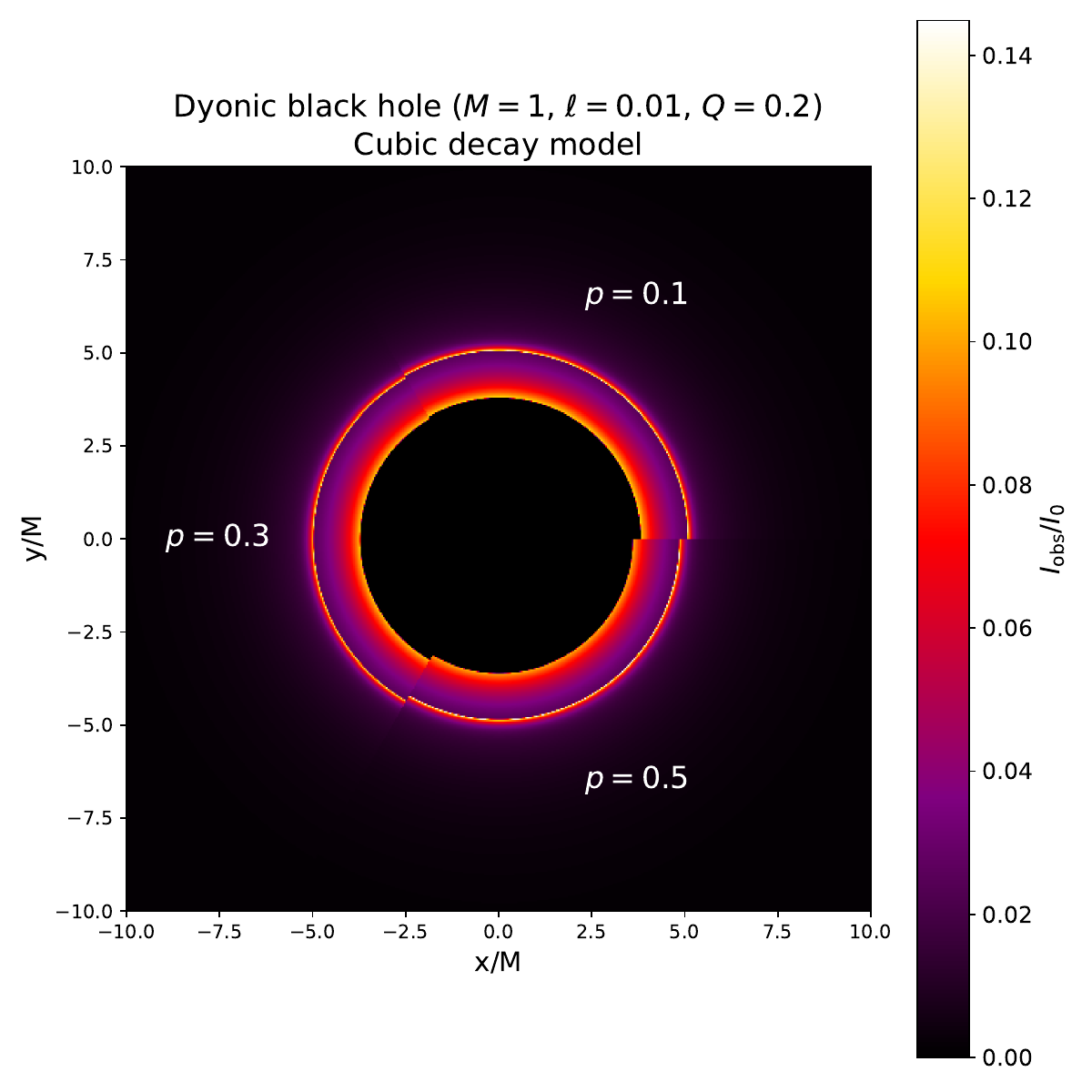}
        \\(c) \(p\)
    \end{minipage}

    \vspace{1ex}
    \caption{Two-dimensional optical images for Model II with varying model parameters. Panels (a), (b), and (c) show the images obtained by varying the Lorentz-symmetry-breaking parameter \(\ell\), the electric charge \(Q\), and the magnetic charge \(p\), respectively, while keeping the other model parameters fixed. Each panel combines the images corresponding to the different values of the respective parameter.}
    \label{fig:2d_images_model2}
\end{figure*}

As shown in Figure ~\ref{fig:2d_images_model2}, the inner photon-ring feature is substantially brighter than the outer direct-emission ring, giving rise to a high-contrast double-ring structure. This is because the inner bright ring receives superposed contributions from photon-ring and lensing-ring emission, resulting in a broader bright feature. A comparison of panels (a), (b), and (c) reveals the effects of the model parameters. As \(\ell\) increases (panel (a)), the radius of the inner photon-ring feature decreases. Increasing the electric charge and magnetic charge (panels (b) and (c)) also causes the inner ring to contract toward the center. The double-ring structure remains distinguishable even for relatively large values of the electric charge (\(Q=0.6\)) or magnetic charge (\(p=0.5\)).

\begin{figure*}[t]
    \centering

    \begin{minipage}{0.31\textwidth}
        \centering
        \includegraphics[width=\linewidth]{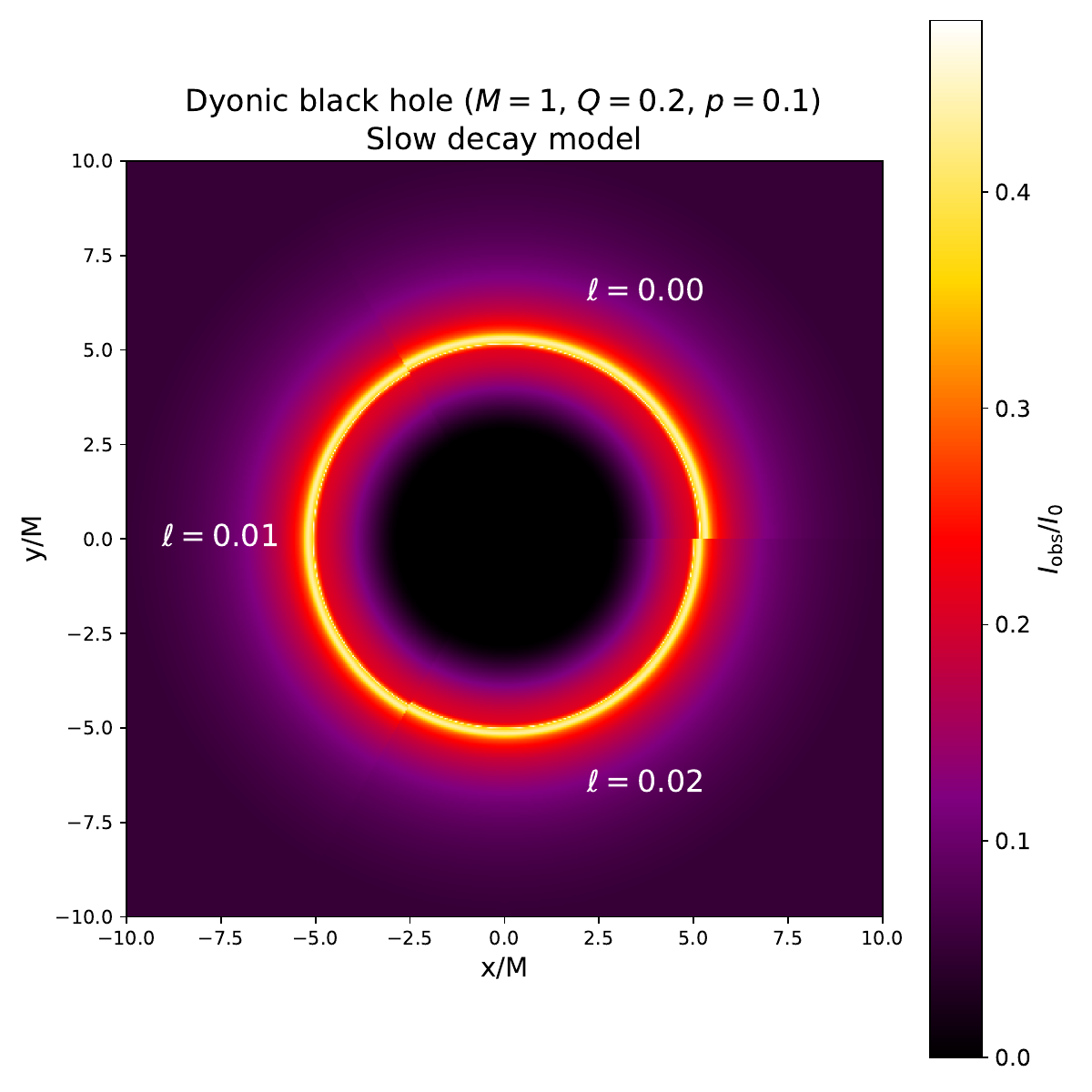}
        \\(a) \(\ell\)
    \end{minipage}
    \hfill
    \begin{minipage}{0.31\textwidth}
        \centering
        \includegraphics[width=\linewidth]{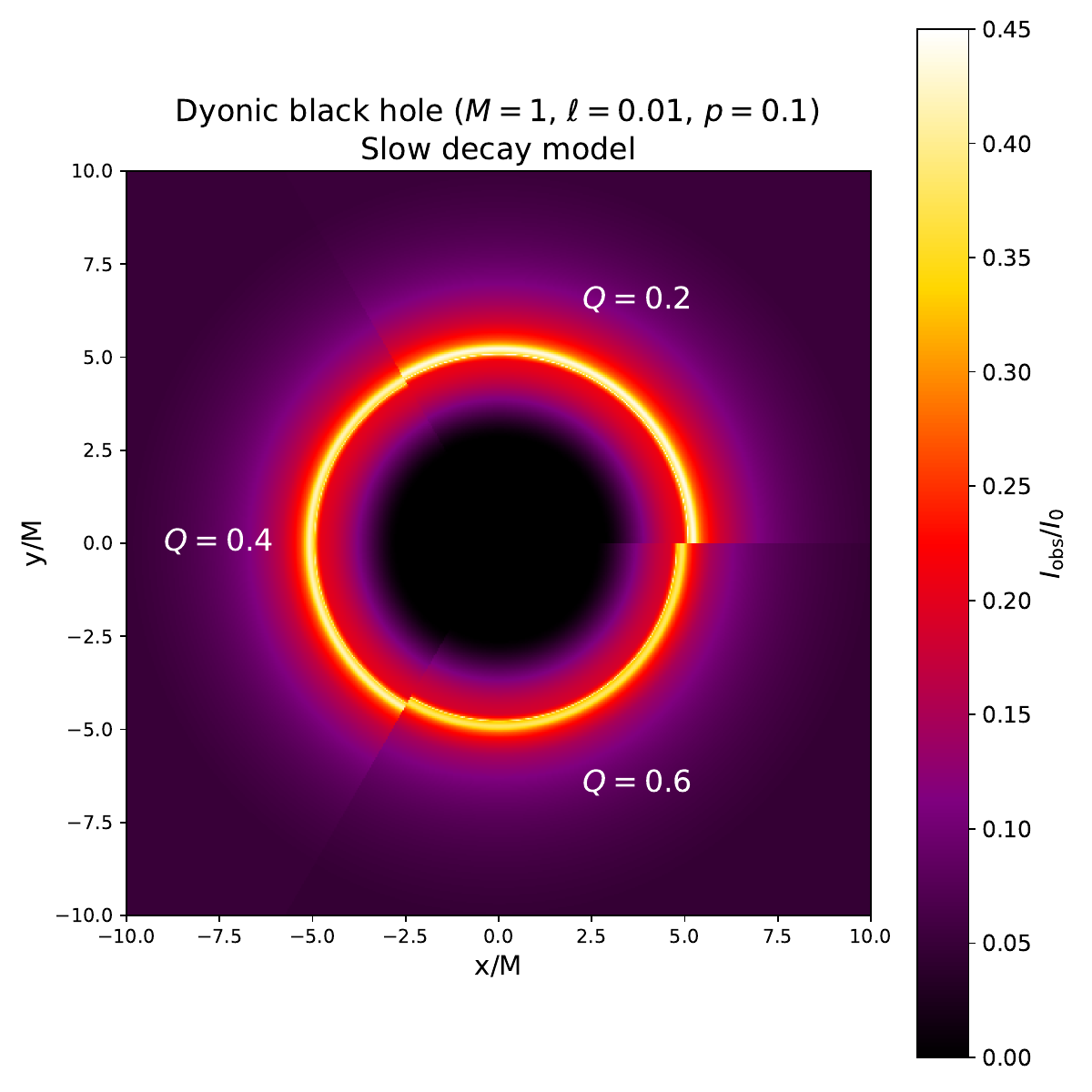}
        \\(b) \(Q\)
    \end{minipage}
    \hfill
    \begin{minipage}{0.31\textwidth}
        \centering
        \includegraphics[width=\linewidth]{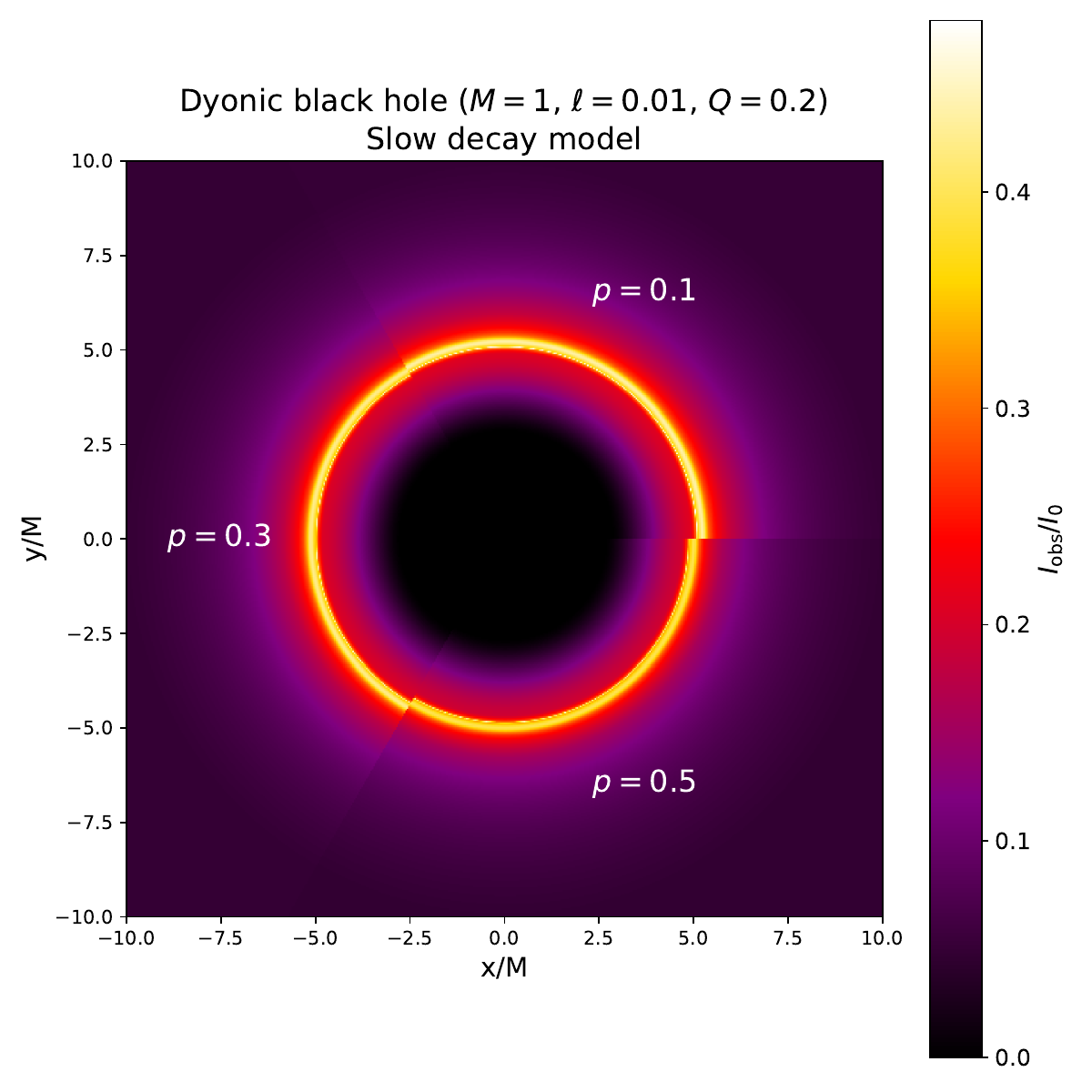}
        \\(c) \(p\)
    \end{minipage}

    \vspace{1ex}
    \caption{Two-dimensional optical images for Model III with varying model parameters. Panels (a), (b), and (c) show the images obtained by varying the Lorentz-symmetry-breaking parameter \(\ell\), the electric charge \(Q\), and the magnetic charge \(p\), respectively, while keeping the other model parameters fixed. Each panel combines the images corresponding to the different values of the respective parameter.}
    \label{fig:2d_images_model3}
\end{figure*}

As shown in Figure ~\ref{fig:2d_images_model3}, the optical images exhibit a single broad bright ring. The emission associated with the photon ring and the lensing ring overlaps because of the gradual radial decay of the emission intensity, preventing the two ring structures from being resolved separately. A comparison of panels (a), (b), and (c) reveals the effects of the model parameters. As \(\ell\) increases (panel (a)), the characteristic ring radius decreases, while the ring brightness remains relatively uniform and its width increases slightly. The increased relative contribution from larger emission radii makes the ring appear more diffuse. Increasing the electric charge and magnetic charge (panels (b) and (c)) also causes the ring to contract toward the center, while its width changes comparatively little.

Overall, the characteristic radii of the ring structures decrease with increasing \(\ell\), \(Q\), or \(p\). It should be noted that the three emission profiles adopted in this work are simplified descriptions of realistic accretion-disk radiation. The emission profiles of realistic accretion disks, such as Shakura--Sunyaev thin disks and advection-dominated accretion flows (ADAFs), depend on various complex physical processes, including viscous mechanisms, radiative transfer, and magnetic-field configurations \cite{ref65,ref66,ref67}. The aim of the present work, however, is to establish a benchmark framework: by comparing the results obtained from three idealized emission models, we investigate the sensitivity of photon-ring features to the accretion-disk emission profile and identify the emission prescriptions under which the optical appearance is most sensitive to the black-hole parameters. Similar phenomenological approaches have been adopted in previous studies of photon rings \cite{ref15,ref55,ref56,ref60,ref61,ref62}. More realistic accretion-disk models, such as those based on general-relativistic magnetohydrodynamic (GRMHD) simulations, can be incorporated in future work.

\subsection{\label{sec:leve4.4}Parameter Constraints and Observability Analysis Based on EHT Observations}

We first use single-parameter scans to illustrate how the shadow diameter depends on the model parameters and discuss the associated parameter degeneracies. We then perform a joint fit using the MCMC method to assess the constraining power of current observational data. Finally, we discuss the observability of the model parameters with future, more precise observations. Before comparing the theoretical shadow diameter with the EHT measurements, the mass calibration must be specified.

The mass estimates of M87$^*$ and Sgr A$^*$ reported by the EHT Collaboration are based on the corresponding astrophysical observations and model analyses \cite{ref9,ref11,ref12,ref13}. In this work, these estimates are adopted as reference values for the observational mass calibration. Given that the spacetime investigated in this work does not satisfy the standard asymptotic flatness condition, the observed masses cannot be directly identified with the metric parameter \(M\) in our model, nor can they be regarded as the ADM mass of this spacetime without further justification. We define the following quantities in the metric function \eqref{eq:metric_function}:
\begin{equation}
A = \frac{1}{1-\ell}, \quad C = \frac{Q^2}{(1-\ell)^2} + \frac{p^2}{1-2\ell}.
\label{eq:A_C_def}
\end{equation}
The metric function \eqref{eq:metric_function} can then be written as
\begin{equation}
F(r) = A - \frac{2M}{r} + \frac{C}{r^2}.
\label{eq:F_r_AC}
\end{equation}

Since the spacetime considered here satisfies \(F(r)\to A=1/(1-\ell)\) as \(r\to\infty\), rather than the standard asymptotically flat condition \(F(r)\to1\), the metric parameter \(M\) should not be directly identified with the ADM mass defined in an asymptotically flat spacetime. To facilitate comparisons between the theoretical results and the observational mass estimates, we introduce a normalized mass scale \(\mu\) \cite{ref81}
\begin{equation}
\mu \equiv M(1-\ell)^{3/2}.
\label{eq:53}
\end{equation}
Under the coordinate transformations \(T=\sqrt{A}\,t\) and \(R=r/\sqrt{A}\), the time-radial part of the metric can be recast into a Reissner--Nordström-type form, with \(\mu\) appearing as the mass coefficient. Thus, \(\mu\) represents the effective mass scale associated with the \(1/R\) term in the normalized metric. It should be emphasized that, in this work, \(\mu\) is used as the mass-normalization scale for the theoretical shadow diameter, and the comparison with EHT data relies on the corresponding mass-calibration assumption. This does not imply that \(\mu\) is the ADM mass of the non-asymptotically flat spacetime.

In the normalized coordinates \(T=\sqrt{A}\,t\) and \(R=r/\sqrt{A}\), the metric function \eqref{eq:metric_function} locally takes a Reissner--Nordström form in the \((T,R)\) subspace, while the angular sector retains a conical factor \(A\)
\begin{equation}
\begin{gathered}
ds^2 = -\mathcal{A}(R)dT^2 + \frac{dR^2}{\mathcal{A}(R)} + AR^2 d\Omega^2, \\
\mathcal{A}(R) = 1 - \frac{2\mu}{R} + \frac{q^2}{R^2},
\end{gathered}
\label{eq:metric1}
\end{equation}
where the effective squared charge and the dimensionless charge combination are defined as
\begin{equation}
q^2 \equiv Q^2 + \frac{(1-\ell)^2}{1-2\ell}p^2, 
\end{equation}
\begin{equation}
\zeta \equiv \frac{q^2}{\mu^2} = \frac{Q^2 + \frac{(1-\ell)^2}{1-2\ell}p^2}{M^2(1-\ell)^3}. 
\end{equation}
For the range of parameters examined in this study, provided that \(q^2\geq0\), the horizon-existence condition \eqref{eq:real_root_condition} is equivalent to \(0\leq\zeta\leq1\). Therefore, after the coordinate transformation, the metric takes a Reissner--Nordström-type form only in the time-radial sector, whereas the angular sector retains the factor \(A\). This indicates that the coordinate transformation normalizes the time and radial coordinates but does not eliminate the non-asymptotically flat nature of the spacetime. Accordingly, the quantity \(\mu\) adopted below should be understood as an effective mass scale within the mass-calibration scheme used in this work.

The EHT Collaboration has reported measurements of the angular diameters of black hole shadows, together with the corresponding distance and mass estimates. These observational inputs can be used to construct dimensionless shadow diameters normalized by the EHT mass estimates. To compare the theoretical predictions with these observationally constructed quantities under the same mass-calibration scheme, we normalize the theoretical shadow diameter by \(\mu\), i.e., \(d_{\mathrm{sh}}/\mu\), rather than by \(M\). It follows from Eq. \eqref{eq:53} that
\begin{equation}
\frac{d_{\mathrm{sh}}}{\mu} = \frac{M}{\mu} \frac{d_{\mathrm{sh}}}{M} = \frac{1}{(1-\ell)^{3/2}} \frac{d_{\mathrm{sh}}}{M}. 
\label{eq:56}
\end{equation}

If \(d_{\mathrm{sh}}/M\) were directly compared with the observational quantity constructed using \(M_{\mathrm{EHT}}\), the mass-scale conversion factor \((1-\ell)^{-3/2}\) would be omitted. For example, when \(\ell=0.1\), \(d_{\mathrm{sh}}/\mu\) is approximately \(17.1\%\) larger than \(d_{\mathrm{sh}}/M\). This conversion is therefore non-negligible at the current observational precision. Accordingly, \(d_{\mathrm{sh}}/\mu\) is used throughout the single-parameter scans, the MCMC likelihood analysis, and the posterior projections in this section. The geometric quantities discussed before Sec.~\ref{sec:level4} D, including \(r_{\mathrm{h}}/M\), \(r_{\mathrm{ph}}/M\), \(b_{\mathrm{ph}}/M\), and \(r_{\mathrm{ISCO}}/M\) in Table I, as well as the null geodesics and winding numbers in Sec.~\ref{sec:level3} and the transfer functions and images in Sec.~\ref{sec:level4} A--C, are all expressed in units of the metric parameter \(M\). These results are independent of the mass calibration and therefore remain unchanged.

\subsubsection{\label{sec:leve4.4.1}Single-Parameter Scan Constraints}

As an illustrative first step, we fix the remaining parameters and independently scan \(\ell\), \(Q\), and \(p\). These conditional constraints clearly demonstrate the dependence of \(d_{\mathrm{sh}}\) on each individual parameter. Based on the EHT Collaboration's studies of the shadow diameters of M87$^*$ and Sgr A* \cite{ref9,ref12}, we use the EHT observational data for these two black holes to constrain the Lorentz-symmetry-breaking parameter \(\ell\), the electric charge \(Q\), and the magnetic charge \(p\) of dyonic black holes in KR gravity.

Since the spacetime under consideration satisfies \(F(r_o)\to 1/(1-\ell)\ne 1\) as \(r_o\to\infty\), it does not possess asymptotic flatness in the standard Minkowski sense. Consequently, the critical impact parameter \(b_{\mathrm{ph}}\) is not generally equal to the physical shadow radius \(r_{\mathrm{sh}}\) measured on the observer's celestial sphere. In Sec.~\ref{sec:level4} C, we obtained the four-velocity of a static observer
\begin{equation}
u^\mu = \left( \frac{1}{\sqrt{F(r_o)}}, 0, 0, 0 \right),
\label{eq:u_mu_static}
\end{equation}
To define the angular radius on the observer's celestial sphere, we further introduce a local orthonormal frame. For a static observer at radial coordinate \(r_o\), the frame vectors are
\begin{equation}
\begin{gathered}
e_{\hat{t}} = \frac{1}{\sqrt{F(r_o)}} \partial_t, \quad e_{\hat{r}} = \sqrt{F(r_o)} \partial_r, \\
e_{\hat{\theta}} = \frac{1}{r_o} \partial_\theta, \quad e_{\hat{\phi}} = \frac{1}{r_o \sin\theta} \partial_\phi.
\end{gathered}
\label{eq:orthonormal_frame}
\end{equation}
The temporal basis vector is identical to the four-velocity obtained in Sec.~\ref{sec:level4} C. The photon energy measured by the observer is
\begin{equation}
\omega = -k_\mu u^\mu = \frac{E}{\sqrt{F(r_o)}},
\label{eq:omega}
\end{equation}
where \(E=-k_t\) is the conserved energy. The azimuthal component of the photon's momentum measured in the local frame is
\begin{equation}
k_{\hat{\phi}} = \frac{L}{r_o},
\label{eq:k_phi}
\end{equation}
where \(L=k_\phi\) is the conserved angular momentum. The angular radius \(\alpha_{\mathrm{sh}}\) of the shadow on the observer's celestial sphere, as determined by photons arriving from the black-hole direction, then satisfies
\begin{equation}
\sin\alpha_{\mathrm{sh}} = \frac{k_{\hat{\phi}}}{\omega} = \frac{L/r_o}{E/\sqrt{F(r_o)}} = \frac{b_{\mathrm{ph}} \sqrt{F(r_o)}}{r_o},
\label{eq:sin_alpha_sh}
\end{equation}
where \(b_{\mathrm{ph}}=L/E\) is the critical impact parameter. Accordingly, we define the projected shadow radius on the observer's celestial sphere as
\begin{equation}
r_{\mathrm{sh}} \equiv r_o \sin\alpha_{\mathrm{sh}} = b_{\mathrm{ph}} \sqrt{F(r_o)}.
\label{eq:r_sh}
\end{equation}
It is important to distinguish between the critical impact parameter \(b_{\mathrm{ph}}=L/E\), which characterizes the critical photon orbit, and \(r_{\mathrm{sh}}\), which represents the physical shadow radius measured by a static observer using a local orthonormal frame. Given that the spacetime does not satisfy the usual asymptotic flatness condition, the shadow radius obtained by a distant observer also includes a correction factor involving \(F(r_o)\). Therefore, \(b_{\mathrm{ph}}\) cannot generally be identified directly with the physical shadow radius. They coincide in the asymptotically flat limit \(\ell=0\) for an observer at infinity. Taking the limit \(r_o\to\infty\) and using the photon-sphere condition
\begin{equation}
b_{\mathrm{ph}} = \frac{r_{\mathrm{ph}}}{\sqrt{F(r_{\mathrm{ph}})}},
\label{eq:b_ph}
\end{equation}
we obtain the shadow radius of a dyonic black hole in KR gravity as \cite{ref50}
\begin{equation}
r_{\mathrm{sh}}(r_o)
= b_{\mathrm{ph}}\sqrt{F(r_o)}
= r_{\mathrm{ph}}\sqrt{\frac{F(r_o)}{F(r_{\mathrm{ph}})}}.
\label{eq:r_sh_r_o}
\end{equation}
Here, \(F(r)\) is the metric function given in Eq. \eqref{eq:metric_function}. In the limit \(r_o\to\infty\), we have \(F(r_o)\to 1/(1-\ell)\), yielding
\begin{equation}
r_{\mathrm{sh}} = \lim_{r_o \to \infty} r_{\mathrm{sh}}(r_o) = \frac{r_{\mathrm{ph}}}{\sqrt{(1-\ell)F(r_{\mathrm{ph}})}},
\label{eq:r_sh_limit}
\end{equation}
The shadow diameter in units of the metric parameter \(M\) is therefore
\begin{equation}
\frac{d_{\mathrm{sh}}}{M} = \frac{2r_{\mathrm{sh}}}{M} = \frac{2r_{\mathrm{ph}}}{M\sqrt{(1-\ell)F(r_{\mathrm{ph}})}}. 
\label{eq:67}
\end{equation}

According to Eq. \eqref{eq:dVeff_dr}, the photon-sphere radius satisfies
\begin{equation}
\frac{1}{1-\ell}r_{\mathrm{ph}}^2 - 3Mr_{\mathrm{ph}} + 2\left[\frac{Q^2}{(1-\ell)^2} + \frac{p^2}{1-2\ell}\right] = 0.
\end{equation}
We define the dimensionless photon-sphere radius as
\begin{equation}
x_{\mathrm{ph}} \equiv \frac{r_{\mathrm{ph}}}{M(1-\ell)}.
\label{eq:x_ph}
\end{equation}
The photon-sphere equation can then be rewritten as
\begin{equation}
x_{\mathrm{ph}}^2 - 3x_{\mathrm{ph}} + 2\zeta = 0,
\end{equation}
whose physical root is
\begin{equation}
x_{\mathrm{ph}} = \frac{3 + \sqrt{9 - 8\zeta}}{2}.
\end{equation}

Substituting \(r_{\mathrm{ph}}=M(1-\ell)x_{\mathrm{ph}}\) into Eq. \eqref{eq:67} and simplifying, we obtain the closed-form expression for the shadow diameter
\begin{equation}
\frac{d_{\mathrm{sh}}}{M} = 2x_{\mathrm{ph}}(1-\ell)\sqrt{\frac{2x_{\mathrm{ph}}}{x_{\mathrm{ph}}-1}}.
\end{equation}
Using Eq. \eqref{eq:56} to convert to the normalization by the effective mass scale \(\mu\), we obtain
\begin{equation}
\frac{d_{\mathrm{sh}}}{\mu} = \frac{2x_{\mathrm{ph}}}{\sqrt{1-\ell}}\sqrt{\frac{2x_{\mathrm{ph}}}{x_{\mathrm{ph}}-1}}. 
\label{eq:68}
\end{equation}
Eq. \eqref{eq:68} provides the dimensionless shadow diameter normalized by the effective mass scale \(\mu\), which is the theoretical quantity used in the subsequent comparisons with EHT observations. It should be emphasized that Eq. \eqref{eq:b_ph} specifies how the photon-sphere radius is related to the critical impact parameter, whereas Eqs. \eqref{eq:r_sh_r_o}–\eqref{eq:67} further use the static observer's local orthonormal frame to obtain the observer-measured shadow radius and its dimensionless diameter from the critical impact parameter. Since the spacetime is not asymptotically flat in the standard sense, this conversion involves a correction factor arising from the value of the metric function at the observer's location; whereas Eq. \eqref{eq:68} additionally incorporates the mass-scale conversion, ensuring a consistent normalization between the theoretical predictions and the observational data. In the limit \(\ell=0\) and \(Q=p=0\), we have \(\zeta=0\) and \(x_{\mathrm{ph}}=3\). Eq. \eqref{eq:68} then recovers the standard Schwarzschild result, \(d_{\mathrm{sh}}/\mu=6\sqrt{3}\simeq10.392\) \cite{ref15,ref23,ref71}.

The observational values adopted in this work are consistent with the results reported by the EHT Collaboration \cite{ref11,ref12} and the numerical values used in Ref. \cite{ref72}. For M87$^*$, the angular diameter of the bright ring-like emission structure observed by the EHT is \cite{ref9,ref11}
\begin{equation}
\theta_{M87^*} = (42 \pm 3)~\mu\mathrm{as},
\label{eq:theta_m87}
\end{equation}
Combining this measurement with the distance \(D_{M87^*} = 16.8_{-0.7}^{+0.8}~\mathrm{Mpc}\) and the mass estimate \(M_{M87^*} = (6.5 \pm 0.9) \times 10^9 M_\odot\) \cite{ref9}, we obtain the dimensionless shadow diameter normalized by the observed mass
\begin{equation}
D_{M87^*}^{\mathrm{obs}} = 11 \pm 1.5.
\label{eq:d_sh_m87}
\end{equation}
Similarly, for Sgr A$^*$, the angular diameter of the shadow is \cite{ref12,ref13,ref86}
\begin{equation}
\theta_{Sgr A^*} = (48.7 \pm 7)~\mu\mathrm{as},
\label{eq:theta_sgr}
\end{equation}
Combining this measurement with the distance \(D_{Sgr A^*} = (8277 \pm 33)~\mathrm{pc}\) and the mass estimate \(M_{Sgr A^*} = (4.3 \pm 0.013) \times 10^6 M_\odot\) \cite{ref12,ref87}, we obtain the corresponding dimensionless shadow diameter
\begin{equation}
D_{Sgr A^*}^{\mathrm{obs}} = 9.5 \pm 1.4.
\label{eq:d_sh_sgr}
\end{equation}

From the observed angular shadow diameter, angular-diameter distance, and black-hole mass estimate, we construct the dimensionless shadow diameter normalized by the observed mass
\begin{equation}
D_i^{\mathrm{obs}}
=\frac{D_{A,i}\theta_i^{\mathrm{obs}}}{M_{\mathrm{EHT},i}},
\end{equation}
where we adopt geometrized units with \(G=c=1\), \(D_{A,i}\) is the angular-diameter distance to the corresponding black hole, \(\theta_i^{\mathrm{obs}}\) is the observed angular shadow diameter, and \(M_{\mathrm{EHT},i}\) denotes the corresponding observational mass estimate. The corresponding quantity predicted by our theoretical model is
\begin{equation}
D_i^{\mathrm{th}}=\frac{d_{\mathrm{sh},i}^{\mathrm{th}}}{\mu_i}.
\end{equation}
To compare the theoretical predictions with the EHT observations using the same mass scale, we adopt the following conditional mass-calibration prescription
\begin{equation}
\mu_i=M_{\mathrm{EHT},i},
\end{equation}
where \(\mu_i=M_i(1-\ell)^{3/2}\) is the effective mass scale in our model, and \(M_{\mathrm{EHT},i}\) is the black-hole mass estimate reported by the EHT Collaboration. It should be emphasized that this calibration relation is a working assumption adopted for the theoretical-observational comparison in this study; it does not follow automatically from the definition of mass in a non-asymptotically flat spacetime. Under this assumption, the metric mass parameter is given by \(M_i=M_{\mathrm{EHT},i}/(1-\ell)^{3/2}\). Consequently, the theoretical dimensionless shadow diameter \(d_{\mathrm{sh},i}^{\mathrm{th}}/\mu_i\) can be compared conditionally with the observational quantity \(D_{A,i}\theta_i^{\mathrm{obs}}/M_{\mathrm{EHT},i}\).

Furthermore, we adopt the angular-diameter distances provided in the EHT analyses as observational inputs and calculate the theoretical shadow diameters in the limit of a distant observer. We do not construct a complete model of photon propagation and angular-diameter distance calibration in the non-asymptotically flat KR spacetime. Therefore, the parameter constraints obtained in this work should be interpreted as conditional constraints under the adopted distance inputs and the aforementioned mass-calibration prescription. A more complete treatment of the effects of the KR spacetime on photon propagation and angular-diameter distances would require establishing a new correspondence between the observational distances and the observer positions in the model, followed by a reassessment of the resulting parameter constraints.

\begin{figure*}[t]
    \centering

    \begin{minipage}{0.48\textwidth}
        \centering
        \includegraphics[width=\linewidth]{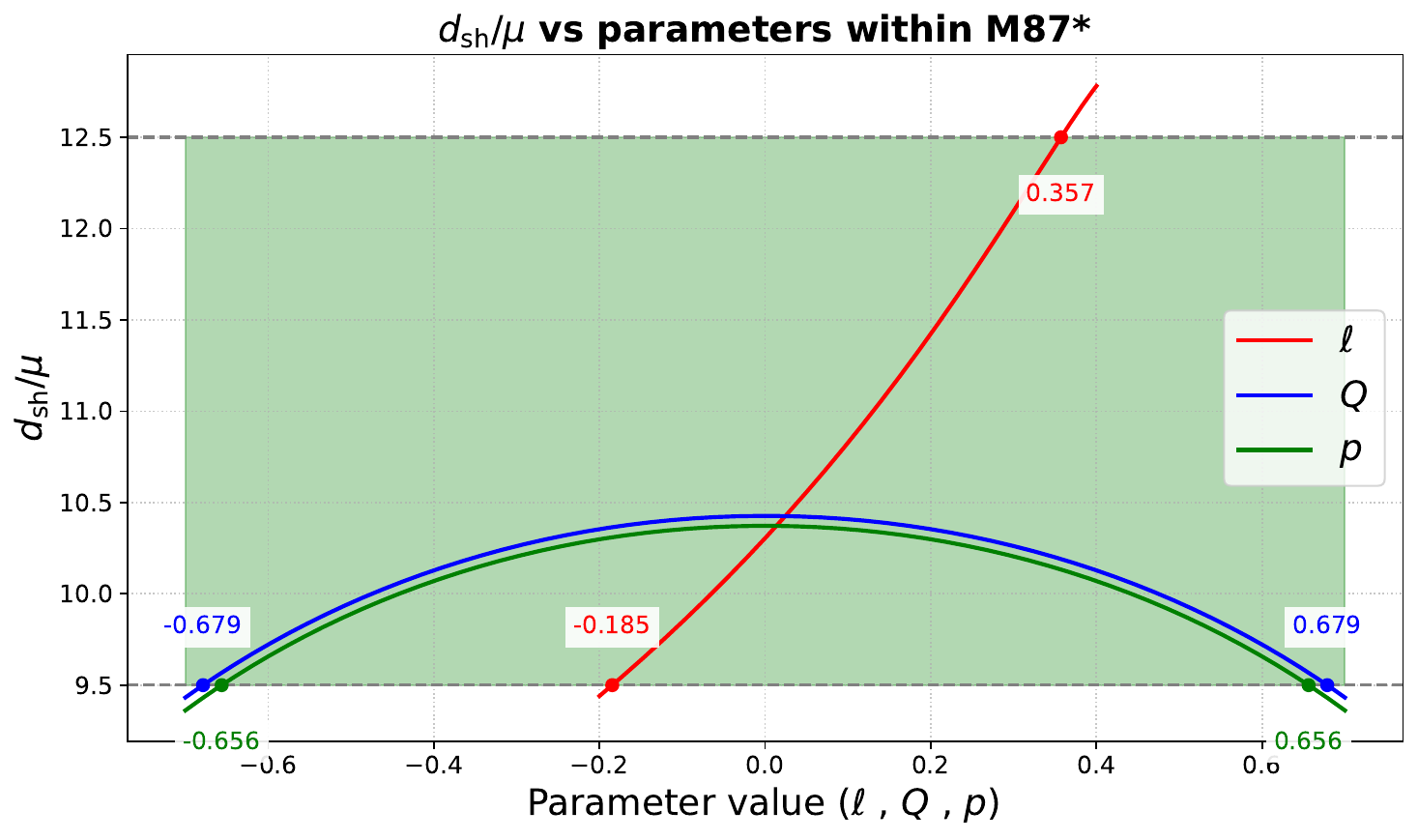}
        \\(a)
    \end{minipage}
    \hfill
    \begin{minipage}{0.48\textwidth}
        \centering
        \includegraphics[width=\linewidth]{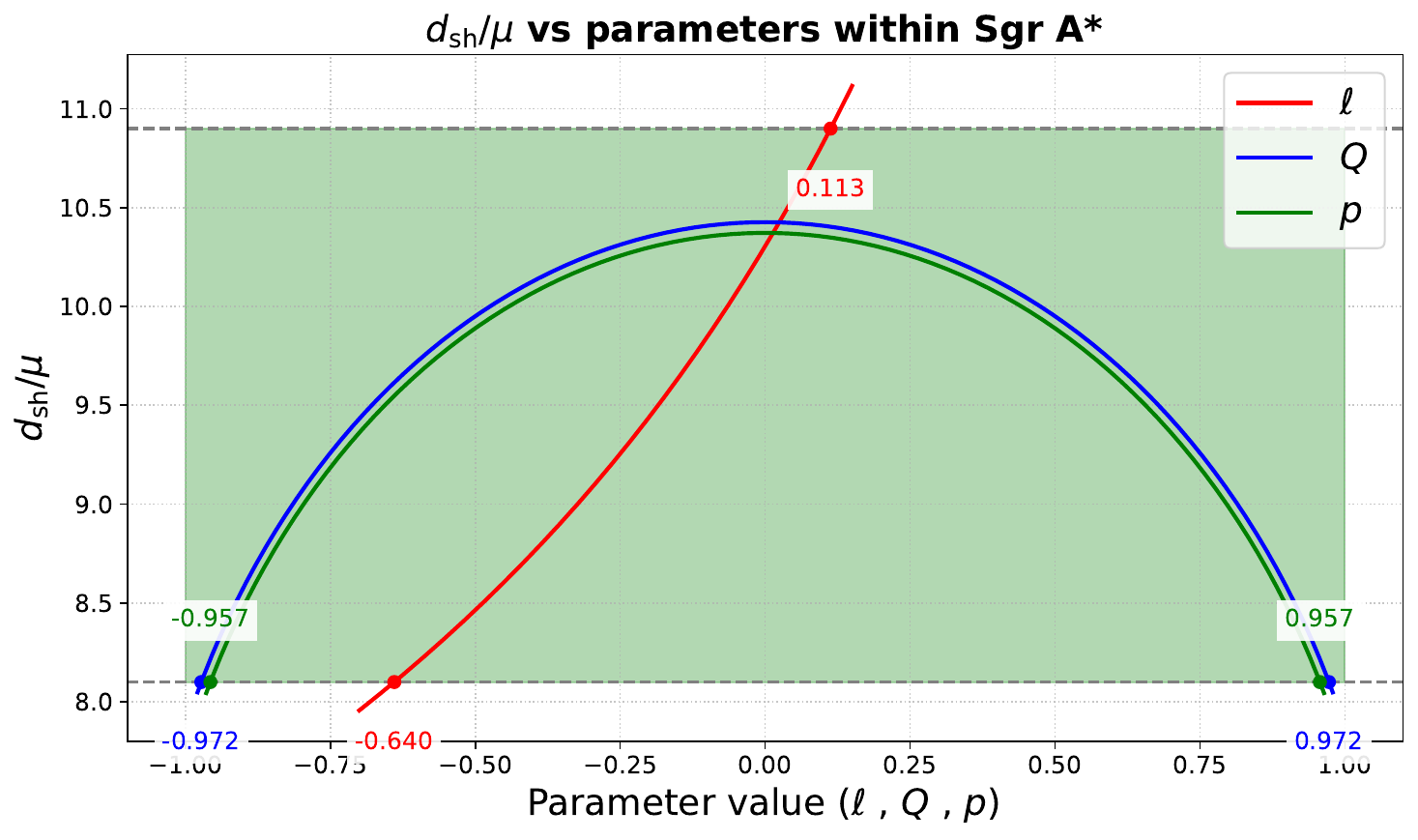}
        \\(b)
    \end{minipage}

    \vspace{1.5em}

    \begin{minipage}{0.48\textwidth}
        \centering
        \includegraphics[width=\linewidth]{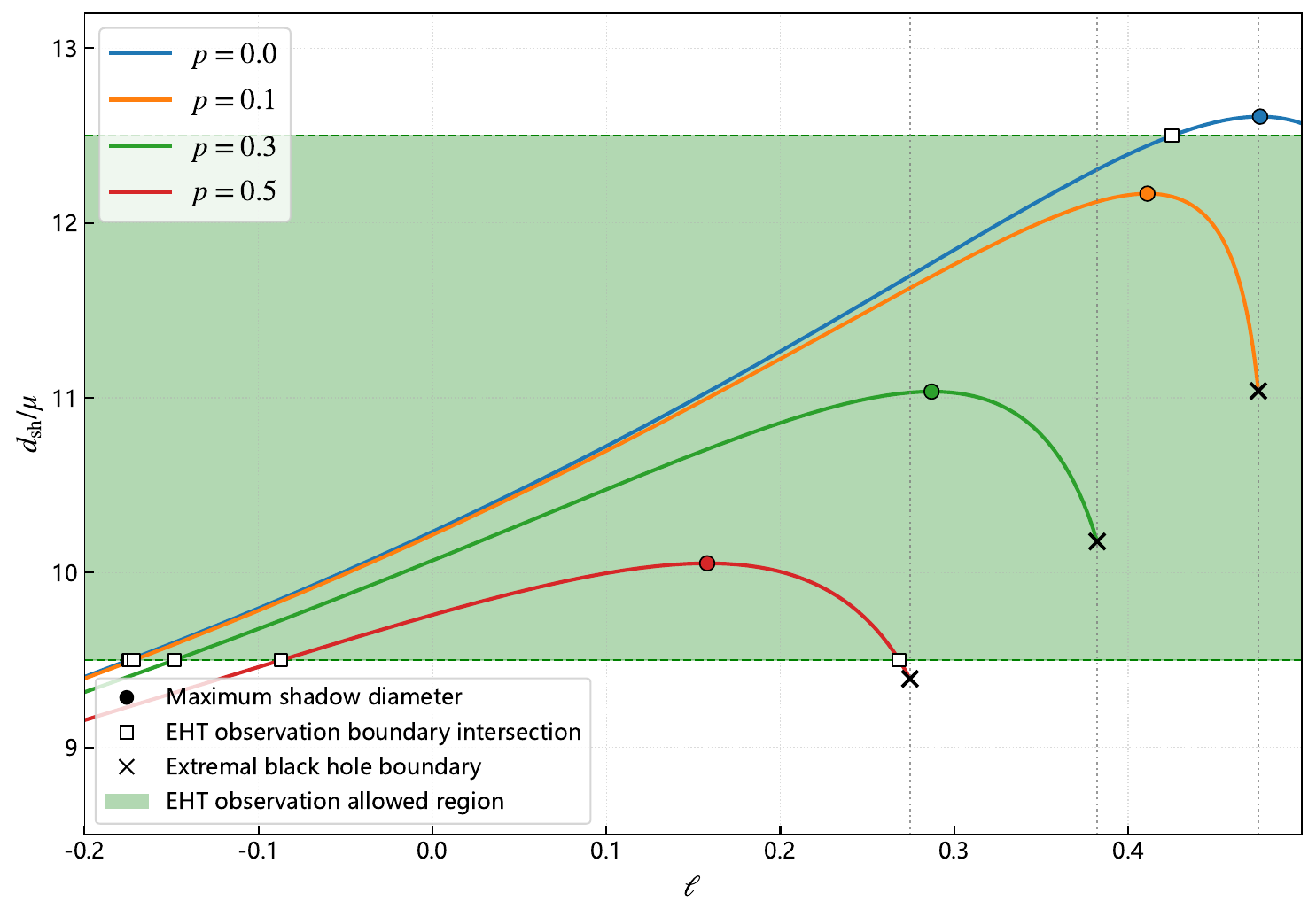}
        \\(c)
    \end{minipage}

    \vspace{1ex}
    \caption{Dependence of the black hole shadow diameter \(d_{\mathrm{sh}}/\mu\) on the model parameters for different parameter combinations. Panels (a) and (b) show the constraints on the model parameters obtained using the EHT shadow-diameter observations of M87$^*$ and Sgr A$^*$, respectively. Panel (c) illustrates the effects of different magnetic charges, \(p=0.0, 0.1, 0.3,\) and \(0.5\), on the M87$^*$ shadow diameter and the corresponding constraints on the Lorentz-symmetry-breaking parameter \(\ell\), with the electric charge fixed at \(Q=0.3\). The green shaded region indicates the \(1\sigma\) observational interval for the M87$^*$ shadow diameter, \(9.5\leq D_{M87^*}^{\mathrm{obs}}\leq12.5\). Circular markers denote the maximum values of the shadow diameter, square markers indicate the intersections with the observational boundaries, and cross markers denote the extremal black-hole boundaries.}
    \label{fig:eht_constraints_graphs}
\end{figure*}

Under the above mass-calibration prescription, comparing the theoretical dimensionless shadow diameter \(D_i^{\mathrm{th}}\) with the observationally constructed quantity \(D_i^{\mathrm{obs}}\) allows us to place observational constraints on the Lorentz-symmetry-breaking parameter \(\ell\), the electric charge \(Q\), and the magnetic charge \(p\) of dyonic black holes in KR gravity. Figure ~\ref{fig:eht_constraints_graphs} illustrates how the theoretical shadow diameter varies with the model parameters for different parameter combinations, together with the \(1\sigma\) observational intervals for M87$^*$ and Sgr A$^*$, as shown in panels (a) and (b), respectively. Furthermore, to investigate the influence of the magnetic charge on the parameter constraints and to compare our results with those for purely electrically charged black holes in Ref. \cite{ref55}, we fix the electric charge at \(Q=0.3\) and examine how the constraints on the Lorentz-symmetry-breaking parameter \(\ell\) from the M87$^*$ shadow observations change with different values of the magnetic charge \(p\), as shown in panel (c) of Figure ~\ref{fig:eht_constraints_graphs}.

As shown in Figure ~\ref{fig:eht_constraints_graphs}, when the remaining parameters are held fixed, the shadow-diameter observations of M87$^*$ and Sgr A$^*$ yield corresponding allowed intervals for the Lorentz-symmetry-breaking parameter \(\ell\), the electric charge \(Q\), and the magnetic charge \(p\). The resulting constraints are summarized in Table \ref{tab:constraint_intervals}. For the Lorentz-symmetry-breaking parameter \(\ell\), with \(Q=0.2\) and \(p=0.1\) fixed, the joint constraint from M87$^*$ and Sgr A$^*$ is\(-0.185\leq \ell\leq 0.113\). In particular, M87$^*$ provides the more stringent lower bound, whereas Sgr A$^*$ provides the more stringent upper bound. For the electric charge \(Q\), with \(\ell=0.01\) and \(p=0.1\) fixed, and for the magnetic charge \(p\), with \(\ell=0.01\) and \(Q=0.2\) fixed, the shadow diameter \(d_{\mathrm{sh}}/\mu\) decreases monotonically with increasing \(|Q|\) or \(|p|\). This behavior is consistent with the corresponding changes in the photon-sphere radius and the critical impact parameter induced by variations in these charges.

\begin{table*}[t]
    \centering
    \caption{Summary of the parameter constraints on dyonic KR black holes obtained in this work ($1\sigma$). We adopt \(D_{M87^*}^{\mathrm{obs}}=11\pm1.5\) for M87$^*$ and \(D_{Sgr A^*}^{\mathrm{obs}}=9.5\pm1.4\) for Sgr A$^*$. For the first three parameter scans, the joint constraints are determined by the intersection of the allowed intervals obtained from the two sources. For the remaining four parameter scans, the constraints are determined solely by the observational interval of M87$^*$.}
    \label{tab:constraint_intervals}
    \vspace{1ex}
    \renewcommand{\arraystretch}{1.2}
    \begin{ruledtabular}
    \begin{tabular}{cccccc}
        Fixed parameters & Constrained parameter & M87$^*$ constraint & Sgr A$^*$ constraint & Joint constraint & Interval width \\
        \(Q=0.2, p=0.1\) & \(\ell\) & \(-0.185 \leq \ell \leq 0.357\) & \(-0.640 \leq \ell \leq 0.113\) & \(-0.185 \leq \ell \leq 0.113\) & 0.298 \\
        \(\ell=0.01, p=0.1\) & \(Q\) & \(-0.679 \leq Q \leq 0.679\) & \(-0.972 \leq Q \leq 0.972\) & \(-0.679 \leq Q \leq 0.679\) & 1.358 \\
        \(\ell=0.01, Q=0.2\) & \(p\) & \(-0.656 \leq p \leq 0.656\) & \(-0.957 \leq p \leq 0.957\) & \(-0.656 \leq p \leq 0.656\) & 1.312 \\
        \(Q=0.3, p=0.0\) & \(\ell\) & \(-0.174 \leq \ell \leq 0.425\) & --- & --- & 0.599 \\
        \(Q=0.3, p=0.1\) & \(\ell\) & \(-0.172 \leq \ell \leq 0.475\) & --- & --- & 0.647 \\
        \(Q=0.3, p=0.3\) & \(\ell\) & \(-0.148 \leq \ell \leq 0.382\) & --- & --- & 0.530 \\
        \(Q=0.3, p=0.5\) & \(\ell\) & \(-0.087 \leq \ell \leq 0.268\) & --- & --- & 0.355
    \end{tabular}
    \end{ruledtabular}
\end{table*}

A further comparison of Figs. \ref{fig:eht_constraints_graphs}(a) and \ref{fig:eht_constraints_graphs}(b) shows that, for all three parameter scans considered above, the individual allowed intervals obtained from M87$^*$ are narrower than those obtained from Sgr A$^*$. This difference is particularly pronounced in the constraints on the electric charge \(Q\) and magnetic charge \(p\), indicating that, within the observational uncertainties adopted in this work, the M87$^*$ shadow-diameter measurement has greater constraining power for these two parameters. For \(\ell\), the two observations constrain different sides of the allowed interval: M87$^*$ primarily sets the lower bound, whereas Sgr A$^*$ primarily sets the upper bound. Consequently, taking the intersection of the allowed intervals from the two observations further narrows the permitted range of \(\ell\). These results are based on the \(1\sigma\) shadow-diameter intervals reported by the EHT Collaboration, namely, \(D_{M87^*}^{\mathrm{obs}} = 11 \pm 1.5\) and \(D_{Sgr A^*}^{\mathrm{obs}} = 9.5 \pm 1.4\).

In this work, the shadow diameter is calculated in the distant-observer limit \(r_o\to\infty\). At a finite observer distance, the shadow radius is given by \(r_{\mathrm{sh}}(r_o)=b_{\mathrm{ph}}\sqrt{F(r_o)}\). When the observer is sufficiently far from the black hole such that \(2M/r_o\ll A\) and \(C/r_o^2\ll A\), we may approximate \(F(r_o)\simeq A\), thereby recovering the distant-observer expression for the shadow diameter adopted in this work. It should be noted that the astronomical distances reported by the EHT do not automatically correspond to the radial coordinate \(r_o\) in our model. Therefore, the distant-observer treatment employed here is an approximation used in the local calculation of the black hole shadow, rather than a reformulation of the complete cosmological propagation process in a non-asymptotically flat spacetime. In particular, the fiducial parameter combination \((\ell,Q,p)=(0.01,0.2,0.1)\) adopted in this work lies within the corresponding EHT observationally allowed intervals.

In Figure ~\ref{fig:eht_constraints_graphs}(c) and Table \ref{tab:constraint_intervals}, we further investigate how the magnetic charge \(p\) affects the constraints on the Lorentz-symmetry-breaking parameter \(\ell\) obtained from the M87$^*$ shadow observations. To ensure a consistent comparison, we use the shadow-diameter expression in Eq. \eqref{eq:68}, which incorporates the correction associated with the non-asymptotically flat spacetime and is normalized by the effective mass scale \(\mu\). In the purely electric limit \(p=0\), the resulting allowed interval from M87$^*$ is \(-0.174\leq\ell\leq0.425\). When a nonzero magnetic charge is introduced, the boundaries of the allowed interval are determined not only by the EHT observational range but also by the extremality condition of the black hole.

Specifically, for \(p=0.1\) and \(p=0.3\), the shadow diameter at the extremal black-hole boundary remains within the \(1\sigma\) observational interval of M87$^*$. Consequently, the upper boundaries of the corresponding allowed intervals for \(\ell\) are determined by the extremality condition, giving \(\ell_{\mathrm{ext}}=0.474850\) and \(\ell_{\mathrm{ext}}=0.382199\), respectively. For \(p=0.5\), the shadow diameter reaches the lower EHT observational bound, \(d_{\mathrm{sh}}/\mu=9.5\), before the extremal black-hole boundary is reached. Its upper allowed boundary is therefore determined by this observational condition, yielding approximately \(\ell=0.268342\). For \(p=0\), the extremal black-hole boundary lies outside the parameter range considered here, \(\ell<0.5\). The upper boundary of the allowed interval is thus determined by the upper EHT observational bound, giving approximately \(\ell=0.425275\).

It should be noted that the extremal black-hole configuration does not imply the complete disappearance of the external photon sphere. From the analytical expressions for the event-horizon and photon-sphere radii, we find that, under the extremality condition \(M^2-AC=0\), the inner photon sphere coincides with the outer event horizon, whereas the outer photon sphere still exists, with radius \(r_{\mathrm{ph}}^{+}=\frac{2M}{A}.\)
Therefore, the termination of the curves at the extremal boundary in Figure ~\ref{fig:eht_constraints_graphs}(c) reflects the restriction of the parameter space to black-hole solutions possessing an event horizon, rather than the disappearance of the external photon sphere in the extremal limit. In this work, the extremal black-hole boundary is taken as the theoretical upper limit of the corresponding parameter branch, and the final allowed interval is determined by combining this condition with the EHT observational range. As shown in the figure, the extremal boundary shifts toward smaller values of \(\ell\) as the magnetic charge \(p\) increases, indicating that the introduction of magnetic charge modifies the conditional constraints on the Lorentz-symmetry-breaking parameter obtained from EHT observations.

In summary, the introduction of magnetic charge affects both the shadow diameter of dyonic black holes in KR gravity and the resulting parameter constraints. Compared with the results for purely electrically charged black holes in Ref. \cite{ref55}, the present work incorporates the additional magnetic-charge degree of freedom and employs the non-asymptotically flat shadow-diameter definition and effective-mass normalization given in Eq. \eqref{eq:68}, thereby obtaining the corresponding parameter constraints. Furthermore, the bright-ring diameter measured from EHT images is not strictly identical to the theoretical critical-curve diameter. Differences may arise from radiative transfer, accretion-flow structure, and image reconstruction. Therefore, the shadow-diameter comparison adopted in this work provides an approximate constraint based on currently available observations, and its systematic uncertainties require further assessment using more comprehensive radiative models.

We further investigate the degeneracy between the parameters \(Q\) and \(p\). Combining Eqs. \eqref{eq:Veff_rph} and \eqref{eq:dVeff_dr}, the photon-sphere radius \(r_{\mathrm{ph}}\) is determined by
\begin{equation}
A r_{\mathrm{ph}}^2 - 3 M r_{\mathrm{ph}} + 2C = 0,
\label{eq:r_ph_AC_eq}
\end{equation}
which yields
\begin{equation}
r_{\mathrm{ph}} = \frac{M[3 + \sqrt{9 - 8AC/M^2}]}{2A}.
\label{eq:r_ph_solution}
\end{equation}
Substituting Eq. \eqref{eq:r_ph_solution} and Eq. \eqref{eq:x_ph} into the shadow-diameter expression in Eq. \eqref{eq:68}, we obtain the explicit expression
\begin{equation}
\begin{split}
\frac{d_{\mathrm{sh}}(\ell,Q,p)}{\mu}
&= \frac{3+\sqrt{9-8AC/M^2}}{\sqrt{1-\ell}} \\
&\quad \times \sqrt{\frac{2\left(3+\sqrt{9-8AC/M^2}\right)}
                        {1+\sqrt{9-8AC/M^2}}}.
\end{split}
\label{eq:d_sh_explicit}
\end{equation}

\begin{figure*}[t]
    \centering
    \includegraphics[width=0.95\textwidth]{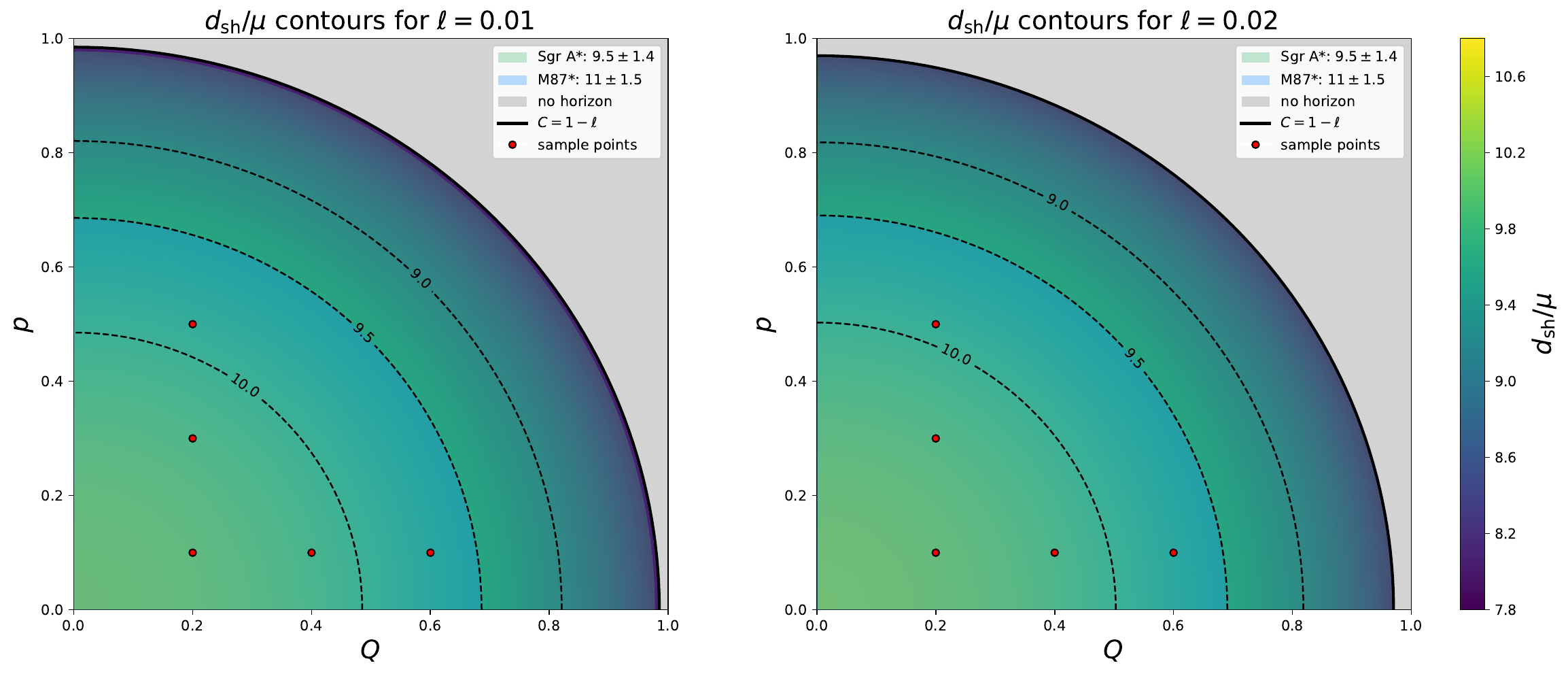}
    \caption{Contours of the shadow diameter \(d_{\mathrm{sh}}/\mu\) in the \((Q,p)\) plane for \(\ell=0.01\) and \(\ell=0.02\), normalized by the effective mass scale \(\mu\). The two panels share a common color bar on the right.}
    \label{fig:d_sh_contours}
\end{figure*}

Eq. \eqref{eq:d_sh_explicit} indicates that, at fixed \(\ell\), the shadow diameter \(d_{\mathrm{sh}}/\mu\) depends on \(Q\) and \(p\) only through the combination \(C\). Therefore, contours of constant \(d_{\mathrm{sh}}\) are also contours of constant \(C\). Figure ~\ref{fig:d_sh_contours} shows the contour distributions of the shadow diameter \(d_{\mathrm{sh}}/\mu\) in the \((Q,p)\) plane for \(\ell=0.01\) (left panel) and \(\ell=0.02\) (right panel).

In Figure ~\ref{fig:d_sh_contours}, the black dashed contours in both panels correspond to \(d_{\mathrm{sh}}/\mu=9.0\), \(9.5\), and \(10.0\). The gray regions represent the parameter space without an event horizon, \(C>1-\ell\), while the thick black curves indicate the extremal black-hole boundaries, \(C=1-\ell\). The green and blue bands represent the \(1\sigma\) observational intervals for Sgr A$^*$ and M87$^*$, respectively. The red dots mark the representative parameter combinations considered in the main text: \((Q,p)=(0.2,0.1)\), \((0.4,0.1)\), \((0.6,0.1)\), \((0.2,0.3)\), and \((0.2,0.5)\).

As follows from the expressions derived above, for fixed \(\ell\), the shadow diameter \(d_{\mathrm{sh}}/\mu\) depends on the electric charge \(Q\) and magnetic charge \(p\) only through the parameter combination \(C\). Therefore, contours of constant shadow diameter correspond to contours of constant \(C\), which satisfy the following elliptical equation in the \((Q,p)\) parameter plane
\begin{equation}
\frac{Q^2}{(1-\ell)^2}+\frac{p^2}{1-2\ell}=C_0,
\label{eq:C_ellipse}
\end{equation}
where \(C_0\) is a constant. This indicates that different combinations of electric and magnetic charges produce the same shadow diameter, provided that they yield the same value of \(C\). A comparison of the two panels shows that, as \(\ell\) increases from \(0.01\) to \(0.02\), both the contours of constant shadow diameter and the extremal black-hole boundary shift, accompanied by a corresponding change in the region without an event horizon. Nevertheless, although the size and axis ratio of the ellipses vary with \(\ell\), the degeneracy between \(Q\) and \(p\) through their combined contribution to \(C\) persists for any fixed \(\ell\). Therefore, within the shadow-diameter observable and mass-calibration scheme adopted in this work, shadow-diameter data alone cannot independently determine \(Q\) and \(p\), but can constrain only their combination \(C\) for a given value of \(\ell\). Breaking this degeneracy would require additional observables with different dependencies on the electric and magnetic charges.

\subsubsection{Joint Bayesian Analysis Based on MCMC}

The single-parameter scans presented above provide conditional constraints obtained by fixing the remaining parameters. However, the preceding analytical derivations and contour analysis reveal an intrinsic parameter degeneracy between the electric charge \(Q\) and the magnetic charge \(p\) in shadow-diameter observations. To further investigate how this degeneracy manifests itself in a joint multi-parameter analysis, and to examine the joint posterior distributions and correlations among the model parameters, we perform a three-dimensional MCMC analysis to obtain joint Bayesian constraints on \(\ell\), \(Q\), and \(p\). It should be emphasized that MCMC cannot eliminate parameter degeneracies arising from the structure of the theoretical model itself. Rather, it reveals the corresponding features of the posterior distribution under the adopted observational data and prior assumptions.

We use the EHT measurements of the shadow diameters of M87$^*$ and Sgr A$^*$, \(D_{M87^*}^{\mathrm{obs}} = 11 \pm 1.5\) and \(D_{Sgr A^*}^{\mathrm{obs}}=9.5\pm1.4\), respectively. Following the mass-calibration prescription introduced above, the theoretical dimensionless shadow diameter is defined as
\begin{equation}
D_i^{\mathrm{th}}(\ell,Q,p)
=\frac{d_{\mathrm{sh},i}^{\mathrm{th}}(\ell,Q,p)}{\mu_i},
\qquad \mu_i=M_{\mathrm{EHT},i}.
\end{equation}
We then construct the Gaussian likelihood function
\begin{equation}
L(\ell,Q,p)\propto
\exp\left[
-\frac12\sum_i
\frac{(D_i^{\mathrm{obs}}-D_i^{\mathrm{th}})^2}
{\sigma_i^2}
\right],
\label{eq:gaussian_likelihood}
\end{equation}
where the index \(i\) runs over M87$^*$ and Sgr A$^*$, and \(\sigma_i\) denotes the corresponding observational uncertainty. The log-likelihood is therefore given by
\begin{equation}
\ln L=-\frac12\left[
\frac{(11-D_{M87^*}^{\mathrm{th}})^2}{1.5^2}
+\frac{(9.5-D_{Sgr A^*}^{\mathrm{th}})^2}{1.4^2}
\right]+\mathrm{const.}
\label{eq:log_likelihood}
\end{equation}
The posterior distribution follows from Bayes' theorem
\begin{equation}
P(\ell,Q,p\mid D^{\mathrm{obs}})
\propto L(\ell,Q,p)\pi(\ell,Q,p).
\label{eq:posterior}
\end{equation}
To investigate the constraining power of the observational data over a relatively broad parameter range, we adopt uniform priors for the model parameters:\(-1<\ell<0.5, 0\leq Q<1.5, 0\leq p<1.5.\)
We also impose the horizon-existence condition given in Eq. \eqref{eq:param_condition}. The adopted prior range for \(\ell\) ensures that \(1-\ell>0\) and \(1-2\ell>0\), thereby avoiding singularities in the corresponding denominators of the metric function. It should be noted that uniform priors depend on the choice of parameterization, and the physically allowed sampling region is further restricted by the horizon-existence condition. Consequently, the resulting posterior distributions depend not only on the observational data but also on the adopted priors and physical parameter boundaries.

Since the metric function depends on \(Q\) and \(p\) only through their squared values, the present shadow-diameter observations cannot distinguish the signs of the electric and magnetic charges. To avoid redundant sampling arising from this sign degeneracy, we restrict the analysis to the non-negative parameter branches, \(Q\geq0\) and \(p\geq0\). Accordingly, the posterior constraints on the charges presented below should be interpreted as constraints on their non-negative branches, or equivalently, as constraints on \(|Q|\) and \(|p|\), respectively.

We perform the MCMC sampling using the Python package \texttt{emcee} \cite{ref79} and employ the \texttt{corner} package \cite{ref80} to visualize the marginalized posterior distributions and parameter correlations. The sampling is carried out using 32 walkers, with each walker running for 50,000 steps. The first 10,000 steps are discarded as the burn-in phase to reduce the influence of the initial positions on the posterior samples. To assess the stability of the MCMC sampling, we further calculate the integrated autocorrelation time for each parameter and examine the corresponding chain traces. After discarding the burn-in samples, we obtain a total of 1,280,000 posterior samples.

\begin{figure}[t]
    \centering
    \includegraphics[width=0.95\linewidth]{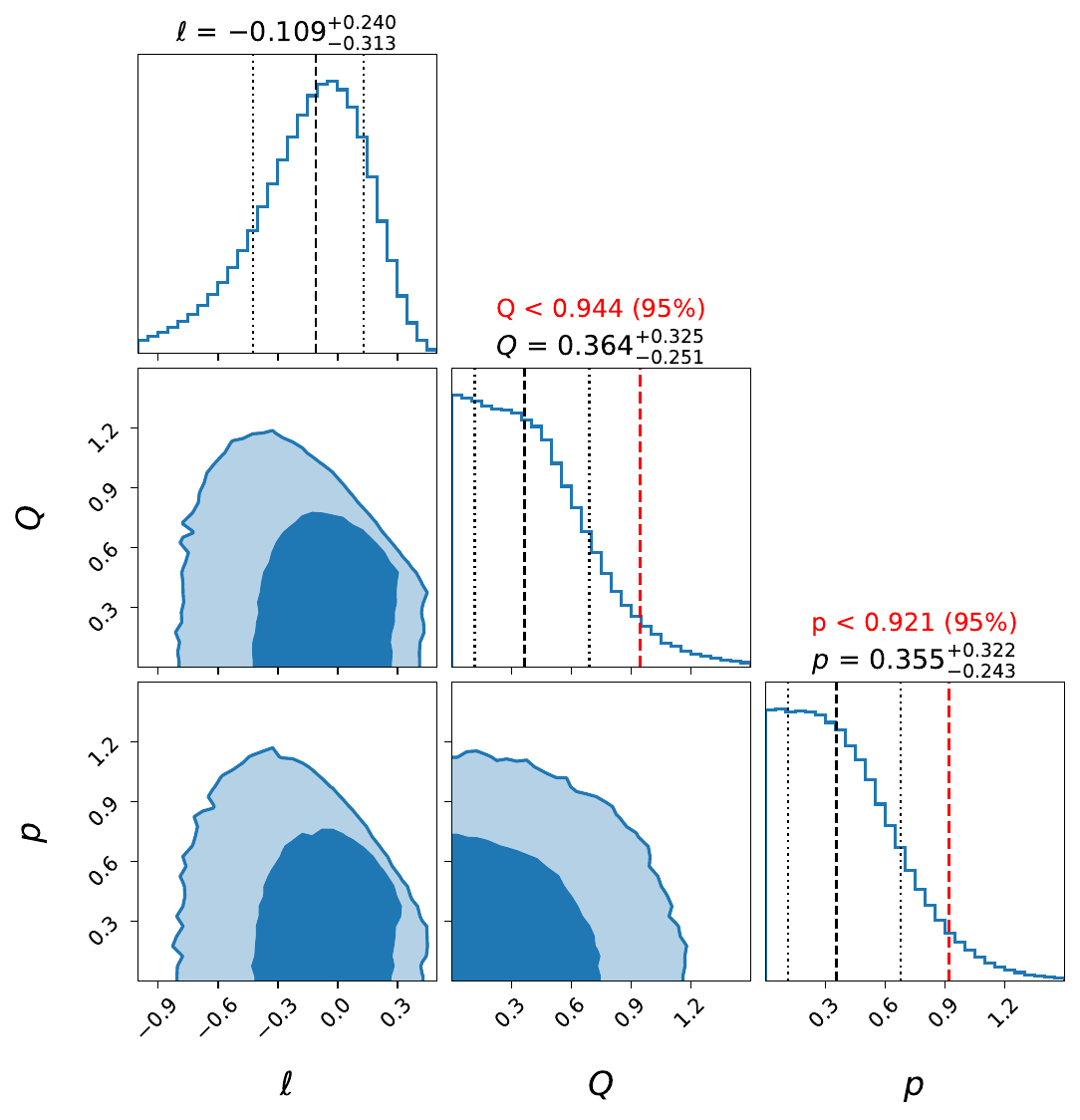}
    \caption{MCMC posterior distributions of the parameters \(\ell\), \(Q\), and \(p\) for dyonic black holes in KR gravity. The dark-blue and light-blue regions indicate the two-dimensional credible regions containing \(68\%\) and \(95\%\) of the posterior probability, respectively. In the one-dimensional marginalized distributions, the black dashed lines indicate the posterior medians, the black dotted lines mark the boundaries of the central \(68\%\) credible intervals, and the red dashed lines denote the \(95\%\) posterior upper limits of \(Q\) and \(p\).}
    \label{fig:mcmc_corner}
\end{figure}

The sampling diagnostics yield a mean acceptance fraction of 0.5553. The integrated autocorrelation times for the three parameters, \(\ell\), \(Q\), and \(p\), are 54.36, 56.72, and 57.56, respectively, corresponding to effective sample sizes of approximately 23,547, 22,568, and 22,237. The chain traces show no apparent long-term drift, indicating good statistical stability of the current sampling. The resulting posterior distributions are presented in Figure ~\ref{fig:mcmc_corner}. This figure shows the one-dimensional marginalized distributions (diagonal panels) and two-dimensional joint distributions (off-diagonal panels) of \(\ell\), \(Q\), and \(p\). The dark-blue and light-blue regions represent the two-dimensional credible regions containing \(68\%\) and \(95\%\) of the posterior probability, respectively. The results of the joint MCMC analysis are summarized in Table \ref{tab:mcmc_results}.

Since the joint analysis assumes that the two black holes share the same dimensionless model parameters \((\ell,Q,p)\), the two observational data sets jointly constrain the same theoretical dimensionless shadow diameter. Consequently, the current observations leave certain degeneracies among the three parameters. In particular, the posterior distributions of \(Q\) and \(p\) are relatively sensitive to the prior ranges and the horizon-existence condition. Therefore, the \(95\%\) upper limits reported in Table \ref{tab:mcmc_results} should be interpreted as conditional constraints within the adopted prior ranges and static, spherically symmetric model, rather than as model-independent measurements.

\begin{table*}[htbp]
    \centering
    \caption{MCMC posterior constraints on the parameters of dyonic black holes in KR gravity and the corresponding sampling diagnostics.}
    \label{tab:mcmc_results}

    \renewcommand{\arraystretch}{1.45}
    \setlength{\tabcolsep}{10pt}

    \begin{ruledtabular}
    \begin{tabular*}{\textwidth}
    {@{\extracolsep{\fill}}lccc@{}}
        \multicolumn{4}{c}{\textbf{Parameter posterior constraints}} \\
        \hline
        \textbf{Parameter} &
        \textbf{Prior distribution} &
        \textbf{Posterior result} &
        \textbf{95\% posterior upper limit} \\
        \hline
        $\ell$ &
        $U(-1,0.5)$ &
        $-0.109^{+0.240}_{-0.313}$ &
        -- \\

        $Q$ &
        $U(0,1.5)$ &
        $0.364^{+0.325}_{-0.251}$ &
        $Q<0.944$ \\

        $p$ &
        $U(0,1.5)$ &
        $0.355^{+0.322}_{-0.243}$ &
        $p<0.921$ \\
        \hline
        \multicolumn{4}{c}{\textbf{MCMC sampling diagnostics}} \\
        \hline
        \textbf{Diagnostic} &
        \textbf{Value} &
        \textbf{Diagnostic} &
        \textbf{Value} \\
        \hline
        Number of walkers & 32 &
        Total number of steps & 50000 \\

        Burn-in steps & 10000 &
        Mean acceptance fraction & 0.5553 \\

        $\tau_{\ell}$ & 54.36 &
        $N_{\mathrm{eff},\ell}$ & 23547 \\

        $\tau_Q$ & 56.72 &
        $N_{\mathrm{eff},Q}$ & 22568 \\

        $\tau_p$ & 57.56 &
        $N_{\mathrm{eff},p}$ & 22237
    \end{tabular*}
    \end{ruledtabular}

    \vspace{2mm}
    \begin{minipage}{\textwidth}
        \footnotesize
        \textit{Note:} The uncertainties in the posterior results denote the central \(68\%\) credible intervals. The upper limits on \(Q\) and \(p\) are the \(95\%\) marginalized posterior upper limits under the adopted priors and horizon-existence condition.
        Here, \(\tau\) denotes the integrated autocorrelation time, and \(N_{\mathrm{eff}}\) denotes the estimated effective sample size.
    \end{minipage}
\end{table*}

The results show that the central \(68\%\) credible interval for the Lorentz-symmetry-breaking parameter \(\ell\) is \([-0.422,\,0.131]\), which includes the general relativity limit \(\ell=0\). This indicates that, within the model, prior assumptions, and mass-calibration prescription adopted in this work, the current EHT shadow-diameter data provide no significant evidence for a deviation from the Lorentz-symmetric limit. For the electric and magnetic charges, the \(95\%\) posterior upper limits are \(Q<0.944\) and \(p<0.921\), respectively. It should be noted that these upper limits depend on the adopted prior ranges and the horizon-existence condition, and therefore should not be interpreted as independent measurements that are insensitive to the model and prior assumptions.

A further examination reveals a pronounced correlation and parameter degeneracy between the posterior distributions of \(Q\) and \(p\). This is consistent with the analytical results derived above: at fixed \(\ell\), the theoretical shadow diameter depends on \(Q\) and \(p\) only through the charge combination \(C\). Consequently, different combinations of \(Q\) and \(p\) can yield the same theoretical shadow diameter. When \(\ell\) is marginalized over, this structural degeneracy is further reflected in the joint posterior distribution of the model parameters. These results indicate that current EHT shadow-diameter observations can constrain the relevant charge combination and its allowed parameter range, but are not yet sufficient to determine the electric charge \(Q\) and magnetic charge \(p\) independently.

\subsubsection{Comparison and Discussion of the Two Methods}

A comparison between the single-parameter scan constraints in Table \ref{tab:constraint_intervals} and the joint MCMC constraints in Table \ref{tab:mcmc_results} shows that both methods yield constraints on \(\ell\) at the order of \(10^{-1}\). This is because the primary purpose of the MCMC analysis in this work is to investigate parameter correlations and degeneracies when multiple parameters vary simultaneously, rather than simply to improve the constraint precision on an individual parameter. Nevertheless, the results obtained with broad priors in Table \ref{tab:mcmc_results} reveal an important physical feature: the posterior median of \(\ell\) is \(-0.109\), with a central \(68\%\) credible interval of \([-0.422,\,0.131]\). This indicates that, after adopting the effective-mass calibration prescription and allowing \(Q\) and \(p\) to vary freely, the observational data remain fully consistent with the general relativity limit \(\ell=0\). This conclusion agrees with the results of the single-parameter scans summarized in Table \ref{tab:constraint_intervals}.

Although the posterior median is slightly shifted toward negative values of \(\ell\), this result should not be interpreted as significant observational evidence favoring negative \(\ell\). Since \(\ell\) is correlated with \(Q\) and \(p\), and the posterior distribution is jointly affected by the uniform priors and the horizon-existence condition, the marginalized posterior of \(\ell\) can be influenced by the volume of the allowed parameter space. Accordingly, the negative posterior median should be understood as a statistical outcome of the adopted model, priors, and observational data, rather than as independent physical evidence for negative \(\ell\).

For small \(\ell\), the charge combination approximately reduces to \(C\simeq Q^2+p^2\). In the joint parameter space, an increase in the positive charges \(Q\) and \(p\) can be compensated by a shift of \(\ell\) toward more negative values, thereby maintaining an approximately constant shadow diameter. The horizon-existence condition introduces a nontrivial boundary in the \((\ell,Q,p)\) parameter space, causing the allowed charge region to vary with \(\ell\). Consequently, the volumes of the allowed parameter regions differ for different values of \(\ell\) when \(Q\) and \(p\) are marginalized over. This volume effect may therefore influence the marginalized posterior distribution of \(\ell\).

The two-dimensional marginalized posterior distribution of \(Q\) and \(p\) exhibits a pronounced anticorrelated, band-like structure. This is consistent with the elliptical degeneracy relation for constant shadow diameters derived analytically above. Since marginalization also involves integration over \(\ell\), the resulting two-dimensional posterior can exhibit a curved band-like morphology. The corresponding \(95\%\) posterior upper limits are \(Q<0.944\) and \(p<0.921\), respectively.

More importantly, under the broad prior ranges, the posterior distributions of \(Q\) and \(p\) remain relatively broad, with \(1\sigma\) uncertainties of approximately \(\pm 0.25\) to \(\pm 0.33\), and exhibit a pronounced anticorrelated degeneracy. Although their \(95\%\) posterior upper limits lie below the corresponding prior upper bounds, the marginalized constraints on \(Q\) and \(p\) individually remain largely influenced by parameter degeneracies, the horizon-existence condition, and the prior volume. In the two-dimensional joint posterior distribution shown in Figure ~\ref{fig:mcmc_corner}, \(Q\) and \(p\) exhibit a strong anticorrelated, banana-shaped degeneracy. This statistical degeneracy originates from the dependence of the theoretical shadow diameter on a combination of the charge parameters. At fixed \(\ell\), the shadow diameter depends on \(Q\) and \(p\) only through the combination \(C\); consequently, different combinations of electric and magnetic charges can produce the same theoretical shadow diameter. As \(\ell\) approaches zero, the contributions of the two charges to this combination become approximately symmetric, making it difficult to determine them independently from shadow-diameter observations.

As \(\ell\) varies, the relative weights of the two charges in \(C\), as well as the response of the shadow diameter to the effective charge, also change. Consequently, correlations between \(\ell\) and \(Q,p\) may arise in the joint posterior distribution. However, these correlations do not remove the structural degeneracy between \(Q\) and \(p\) at fixed \(\ell\). Given the limited precision of the current data (approximately \(14\%\)), this degeneracy cannot be broken by the present observations. The data can therefore constrain only a band-like region of the allowed values of the combination \(C\), rather than distinguish the electric and magnetic charges individually.

In addition, appreciable correlations are also present between \(\ell\) and the charge parameters \(Q\) and \(p\). These correlations arise from both the dependence of the theoretical shadow diameter on combinations of the model parameters and the restrictions imposed by the horizon-existence condition. As \(\ell\) varies, the ranges of allowed charge parameters change accordingly, thereby affecting the shape of the marginalized posterior distributions.

Compared with the constraint of \(\ell\sim10^{-4}\) recently obtained from the orbital dynamics of the S2 star \cite{ref59}, the constraint derived in this work from EHT shadow-diameter observations is relatively weak. This difference mainly reflects the different data volumes and observational scales involved. The S2-star analysis uses more than one hundred high-precision astrometric and line-of-sight velocity measurements to probe the long-term orbital precession on stellar scales, whereas the present work relies on only two EHT shadow-diameter measurements. Nevertheless, EHT shadow observations probe the strong-field geometry on the scale of the photon sphere and are therefore complementary to orbital tests using S2. In the future, higher-resolution visibility data from the next-generation Event Horizon Telescope (ngEHT) \cite{ref73,ref74,ref75} and the Black Hole Explorer (BHEX) \cite{ref76,ref77} may enable more precise measurements of shadow structures and their temporal variations. Furthermore, combining shadow observations with photon-ring features, polarization information, time-dependent signatures, or other observables that depend differently on the electric and magnetic charges may provide additional information to break the parameter degeneracy between \(Q\) and \(p\), thereby improving constraints on the parameters of dyonic KR black holes.

\begin{table*}[htbp]
    \centering
    \caption{Comparison of constraints on the Lorentz-symmetry-breaking parameter \(\ell\) in KR gravity obtained from different observational probes. Reference \cite{ref55} does not account for the non-asymptotically flat background correction induced by \(\ell\neq0\) when calculating the shadow radius. In this work, we further consider the physical shadow radius measured by a distant static observer and introduce the effective mass scale \(\mu=M(1-\ell)^{3/2}\) to normalize the theoretical shadow diameter, ensuring a consistent mass-calibration prescription between the theoretical predictions and the EHT observables. The results obtained in this work under the same shadow-radius prescription with \(p=0\) are presented in Table \ref{tab:constraint_intervals}.}
    \label{tab:constraint_summary}
    \vspace{1ex}
    \renewcommand{\arraystretch}{1.4}
    \begin{ruledtabular}
    \begin{tabular}{ccccc}
        Observational probe & Field regime & Black-hole type & Constraint on \(\ell\) & Reference \\
        Mercury perihelion precession & Weak field & Neutral & \(-3.7 \times 10^{-12} \leq \ell \leq 1.9 \times 10^{-11}\) & \cite{ref38} \\
        Solar light deflection & Weak field & Neutral & \(-1.1 \times 10^{-10} \leq \ell \leq 5.4 \times 10^{-10}\) & \cite{ref38} \\
        Cassini Shapiro time delay & Weak field & Neutral & \(-6.1 \times 10^{-13} \leq \ell \leq 2.8 \times 10^{-14}\) & \cite{ref38} \\
        GP-B geodetic precession & Weak field & Neutral & \(-6.3 \times 10^{-12} \leq \ell \leq 3.9 \times 10^{-12}\) & \cite{ref58} \\
        S2 periapsis precession (GRAVITY) & Strong field & Neutral & \(-0.185 \leq \ell \leq 0.061\) & \cite{ref58} \\
        S2 orbital MCMC (\(1\sigma\)) & Strong field & Neutral & \(-1.292 \times 10^{-4} \leq \ell \leq 1.158 \times 10^{-4}\) & \cite{ref59} \\
        M87$^*$ shadow & Strong field & Static, purely electric & \(-0.142 \leq \ell \leq 0.047\) & \cite{ref55} \\
        EHT photon sphere/shadow & Strong field & Rotating, purely electric & \(-0.019 \leq \ell \leq 0.075\) & \cite{ref57} \\
        EHT shadow (joint QPO+EHT analysis) & Strong field & Static, dyonic & \(\ell = 0.09_{-0.05}^{+0.07}\) & \cite{ref51} \\
        EHT shadow & Strong field & Static, dyonic & \(\ell = 0.05_{-0.05}^{+0.07}\) & \cite{ref51} \\
        EHT shadow & Strong field & Rotating, neutral & \(-0.08 \leq \ell \leq 0.01\) & \cite{ref40} \\
        EHT shadow (single-parameter scan) & Strong field & Static, dyonic & \(-0.185 \leq \ell \leq 0.113\) & This work \\
        EHT shadow (joint MCMC analysis) & Strong field & Static, dyonic & \(\ell = -0.109_{-0.313}^{+0.240}\) & This work
    \end{tabular}
    \end{ruledtabular}
\end{table*}

For comparison with previous studies, Table \ref{tab:constraint_summary} summarizes recent constraints on \(\ell\) obtained from different observational probes. As shown in the table, constraints from weak-field tests are typically at the \(10^{-13}\)–\(10^{-10}\) level, whereas those from strong-field tests span approximately \(10^{-5}\)–\(10^{-1}\). Although these ranges appear to differ substantially, they are not contradictory. Weak-field tests constrain the perturbative effects of KR modifications on Solar System scales, whereas strong-field tests probe spacetime geometry in the vicinity of black holes, ranging from the orbital scale of S2 to the photon-sphere scale. Since these tests probe different gravitational-field strengths and characteristic length scales, their sensitivities to \(\ell\) differ accordingly. Therefore, the resulting numerical constraints should not be compared directly without accounting for the different physical regimes and observational assumptions.

As shown in Table \ref{tab:constraint_summary}, the EHT-only constraint reported in Ref. \cite{ref51}, \(\ell=0.05^{+0.07}_{-0.05}\), differs to some extent from the posterior median obtained in our MCMC analysis. However, the two studies adopt different statistical settings and treatments of the model parameters. Reference \cite{ref51} considers a static dyonic KR black hole surrounded by a Letelier cloud of strings. Its EHT shadow analysis, QPO analysis, and joint QPO--EHT analysis employ different combinations of observational data and parameter-estimation settings. By contrast, the present work does not introduce a cloud-of-strings parameter, treats the electric charge \(Q\) and magnetic charge \(p\) as independent free parameters, and adopts uniform priors over \(\ell\in(-1,0.5)\), using only EHT shadow-diameter data to obtain joint constraints. Furthermore, the EHT-only analysis in Ref. \cite{ref51} differs from the present work in its treatment of the charge parameters and the adopted prior ranges.

Therefore, the constraints on \(\ell\) obtained in these two studies should not be compared on a one-to-one basis, and their interval widths cannot be used directly to assess the relative constraining power of the two models. It should also be emphasized that both results depend on their respective model assumptions, parameter priors, and choices of observational data. They should thus be interpreted as conditional constraints within the corresponding model frameworks, rather than as model-independent measurements of the Lorentz-symmetry-breaking parameter.

It is worth emphasizing that the above constraints are obtained under the assumptions of a static, spherically symmetric spacetime, a thin accretion disk, and the neglect of black-hole spin and plasma effects. Astrophysical black holes, such as M87$^*$ and Sgr A$^*$, may possess nonzero spin, which introduces additional degrees of freedom and can modify both the shape and size of the shadow. It should also be noted that the statistical uncertainties derived here account only for the observational uncertainties in the shadow diameters. Systematic uncertainties associated with black-hole spin, viewing inclination, variations in accretion-disk models, and mass--distance calibration have not been marginalized over in the likelihood analysis. These systematic effects may broaden the posterior intervals and alter the orientations of parameter degeneracies. Therefore, the constraints obtained in this work primarily reflect the impact of the current observational statistical uncertainties within the adopted theoretical model and mass-calibration prescription; they do not fully account for systematic uncertainties arising from astrophysical modeling and observational calibration. The actual uncertainties in the model parameters may consequently be larger, and the results should be interpreted as conditional constraints under the specific assumptions adopted here. Future studies incorporating rotating dyonic black-hole solutions in KR gravity may help obtain more stringent constraints.

\section{Conclusions and Outlook}
\label{sec:level5}

In this work, we have systematically investigated the photon rings and optical appearance of dyonic black holes. We have examined the effects of the Lorentz-symmetry-breaking parameter \(\ell\), the electric charge \(Q\), and the magnetic charge \(p\) on the black hole shadow, photon-ring structure, and observed intensity. We have also derived conditional constraints on the model parameters using EHT observations under the mass-calibration prescription and observational assumptions adopted in this work. Our main conclusions can be summarized as follows:

(i) Geometric properties: When \(\ell\neq0\), the metric function \(F(r)\) approaches \(1/(1-\ell)\) as \(r\to\infty\). Therefore, the spacetime does not satisfy the standard asymptotic-flatness condition. Within the parameter ranges investigated in this work, our numerical results show that the event-horizon radius \(r_+\), photon-sphere radius \(r_{\mathrm{ph}}\), critical impact parameter \(b_{\mathrm{ph}}\), and ISCO radius \(r_{\mathrm{ISCO}}\) all decrease as \(\ell\), \(|Q|\), and \(|p|\) increase (see Table \ref{tab:geometric_params}).

(ii) Classification of photon rings: Based on the winding number \(n(b)\) and the corresponding impact-parameter intervals, the observed radiation contributions are classified into direct emission, lensing rings, and photon rings. Our numerical results show that, within the parameter ranges considered in this work, increasing \(\ell\), \(|Q|\), or \(|p|\) decreases the critical impact parameter \(b_{\mathrm{ph}}\) and shifts the center of the impact-parameter interval associated with the photon ring, \((b_3^-,b_3^+)\), toward smaller values. The width of this interval gradually decreases with increasing \(\ell\), whereas it increases slightly with increasing \(|Q|\) or \(|p|\). The corresponding results are summarized in Table \ref{tab:impact_params}.

(iii) Transfer functions and observed intensity: Our numerical results show that the slopes of the transfer functions \(r_m(b)\) increase with image order \(m\). This indicates that the range of impact parameters corresponding to a given radial emission structure in the accretion disk becomes progressively narrower on the observer's screen, reflecting the increasingly pronounced radial demagnification of higher-order photon-ring contributions. Among the three emission models adopted in this work, the cubic power-law decay model, with an inner cutoff radius at \(r_{\mathrm{ph}}\), exhibits a relatively pronounced response of the observed intensity profile to variations in the model parameters. As \(\ell\), \(|Q|\), or \(|p|\) increases, both the positions and heights of the observed-intensity peaks change. This indicates that the black-hole parameters affect not only the geometric structure of the photon rings but also the observed intensity through their combined influence on photon propagation and the radial emission profile. These results demonstrate that the response of the observed intensity to the black-hole parameters depends on the adopted accretion-disk emission model.

(iv) Optical appearance: Under the three phenomenological emission models adopted in this work, the two-dimensional images all exhibit a central dark region surrounded by bright rings, although the number of discernible rings and their brightness contrast depend on the emission model. In Model I, the photon-ring contribution is relatively weak, and the image is dominated by a double-ring structure consisting of a lensing ring and a direct-emission ring. In Model II, the inner bright ring is mainly produced by the superposition of photon-ring and lensing-ring emission, whereas the outer ring corresponds to direct emission. In Model III, the photon-ring and lensing-ring contributions are difficult to distinguish in the image, resulting in a single, relatively broad bright ring. Within the parameter ranges investigated in this work, the apparent radii of the bright rings in all three models tend to decrease as \(\ell\), \(|Q|\), or \(|p|\) increases.

At the level of the transfer functions, the critical impact-parameter interval associated with the photon ring shifts toward smaller values as the model parameters increase. Its width decreases with increasing \(\ell\), whereas it increases slightly with increasing \(|Q|\) or \(|p|\). These results indicate that the resolvability of photon-ring features in two-dimensional images is strongly influenced by the accretion-disk emission model. Therefore, systematic uncertainties associated with the emission prescription need to be taken into account when using photon-ring observations to constrain black-hole parameters.

(v) EHT constraints on the model parameters: Using the observed shadow diameters of M87$^*$ and Sgr A$^*$, we first obtain conditional allowed intervals for \(\ell\), \(Q\), and \(p\) through single-parameter scans (Figure ~\ref{fig:eht_constraints_graphs} and Table \ref{tab:constraint_intervals}). We then perform a three-dimensional MCMC analysis to obtain the corresponding marginalized posterior distributions (Figure ~\ref{fig:mcmc_corner} and Table \ref{tab:mcmc_results}). For the single-parameter scans, the allowed intervals obtained from M87$^*$ and Sgr A$^*$ differ when the other parameters are held fixed. For example, with \(Q=0.2\) and \(p=0.1\), the joint constraint from the two sources gives \(-0.185\leq\ell\leq0.113\). For \(\ell=0.01\) and \(p=0.1\), the joint conditional allowed interval for the electric charge is \(-0.679\leq Q\leq0.679\), whereas for \(\ell=0.01\) and \(Q=0.2\), the corresponding interval for the magnetic charge is \(-0.656\leq p\leq0.656\). Furthermore, at fixed \(Q=0.3\), as \(p\) increases from \(0\) to \(0.5\), the allowed interval for \(\ell\) shifts overall toward smaller values, while its width first increases slightly and then decreases. These results indicate that EHT shadow-diameter observations can provide conditional constraints on the model parameters, but the resulting intervals depend on the values adopted for the other fixed parameters.

Building on these results, the three-dimensional MCMC analysis further accounts for the simultaneous variation of the parameters and their correlations. Under the priors, horizon-existence condition, and likelihood function adopted in this work, the posterior median and central \(68\%\) credible interval for \(\ell\) are \(\ell=-0.109^{+0.240}_{-0.313}\). The general relativity limit, \(\ell=0\), lies within this interval, indicating that the current shadow-diameter data are consistent with the \(\ell=0\) case. For the electric and magnetic charges, the resulting \(95\%\) marginalized posterior upper limits are \(Q<0.944\) and \(p<0.921\), respectively. However, the posterior distributions of \(Q\) and \(p\) remain relatively broad and exhibit pronounced parameter correlations and degeneracies. Therefore, current EHT shadow-diameter observations are not yet sufficient to determine these two charge parameters independently with high precision. The resulting upper limits should instead be interpreted as marginalized posterior constraints within the model, prior ranges, and horizon-existence condition adopted in this work. In addition, the joint analysis assumes a common set of dimensionless model parameters for M87$^*$ and Sgr A$^*$ and relies on the effective mass-calibration prescription introduced above. The resulting constraints should therefore be understood within these model assumptions. Overall, the conditional constraints from the single-parameter scans and the marginalized posterior constraints from the MCMC analysis provide complementary statistical information, and both indicate that current shadow-diameter data alone are insufficient to determine the dyonic charge parameters precisely.

Dyonic black holes carry the additional Lorentz-symmetry-breaking parameter \(\ell\) and electromagnetic charges \(Q\) and \(p\). These additional ``hair'' parameters leave potentially observable signatures in the photon-ring radius, the locations of observed-intensity peaks, and the ring structure. Within the parameter ranges investigated in this work, both the photon-ring radius and the peak intensity exhibit monotonic variations with all three parameters. High-resolution observations of photon rings may therefore help constrain different combinations of these parameters, providing a new avenue for testing the validity of general relativity in the strong-field regime. If future observations tightly constrain the parameter space toward \(\ell\to0\), this would indicate that Lorentz-symmetry-breaking effects are insignificant at the corresponding observational precision and that the results are consistent with the predictions of general relativity. Conversely, if \(\ell\) is found to be nonzero, modifications to the classical black-hole picture within the framework of Lorentz-symmetry-breaking would be required.

In this work, we have systematically investigated the effects of the Lorentz-symmetry-breaking parameter and the electric and magnetic charges on the photon-ring structure and optical appearance of dyonic black holes in the framework of KR gravity. By analyzing the photon-sphere radius, critical impact parameter, transfer functions of different image orders, and observed intensity, we have elucidated the combined influence of spacetime-geometric parameters and accretion-disk emission models on the optical features of black holes. We have also adopted three phenomenological accretion-disk emission models to compare the appearance of photon rings in two-dimensional images for different radiation profiles. Furthermore, using the EHT shadow-diameter observations of M87$^*$ and Sgr A$^*$, we have performed conditional parameter scans and joint posterior estimation. These results provide a theoretical reference for understanding the optical signatures of dyonic black holes in KR gravity and their potential observational implications.

Future work may extend the static, spherically symmetric black-hole solution considered in this study to slowly rotating and, ultimately, fully rotating configurations, in order to investigate the effects of angular momentum on photon-ring structures, black-hole shadow morphology, and observed-intensity distributions. Regarding the radiation models, the phenomenological emission prescriptions adopted here have the advantages of involving relatively few parameters, possessing clear mathematical forms, and facilitating comparisons with previous studies. However, they cannot fully describe the dynamical structure and radiative processes of realistic accretion flows. Future investigations may incorporate accretion-flow models such as Shakura--Sunyaev thin disks and ADAFs \cite{ref65,ref66,ref67}, as well as accretion-flow structures obtained from GRMHD simulations \cite{ref82,ref83}. Combining these models with GRMHD-based radiative prescriptions and more comprehensive radiative-transfer calculations \cite{ref84} would enable the construction of synthetic images that can be compared more directly with EHT observations. Furthermore, polarization observations could be incorporated to investigate the polarization signatures of photon rings and their relationship with spacetime-geometric parameters \cite{ref17}, thereby providing additional observational information about the strong gravitational fields surrounding black holes.

The present work has focused primarily on the optical features of the first three image-order contributions. Future studies could further explore the radiative contributions of higher-order photon rings (\(m>3\)) and their observational feasibility. Although higher-order photon rings are generally faint, their structures may encode additional information about the spacetime geometry in the vicinity of the event horizon. On the other hand, the parameter constraints derived from EHT shadow-diameter data in this work rely on a specific effective mass-calibration prescription and treatment of the observational distance. Since the spacetime considered here is not asymptotically flat in the standard sense, further investigation is needed into light propagation in the far-field region and the relationship between the theoretical angular shadow scale and the actual observables. Building on such developments, future EHT observations, together with those from the ngEHT \cite{ref73,ref74,ref75,ref96} and the BHEX \cite{ref76,ref78}, may provide further opportunities to test Lorentz-symmetry-breaking effects in the framework of KR gravity and improve the observational constraints on the associated model parameters.

\begin{acknowledgments}
This work was supported by National Natural Science Foundation of
China (Grant No. 12365008), the Guizhou Provincial
Basic Research Program (Natural Science) (Grant No. QianKeHe-
JiChu[2024]Young166), the Guizhou Provincial Basic Research
Program (Natural Science) (Grant No. QianKeHeJiChu-ZK[2024]
YiBan027 and QianKeHeJiChuMS[2025]680), the Guizhou Provincial
Major Scientific and Technological Program XKBF (2025) 010
(Hosted by Professor Xu Ning), the Guizhou Provincial Major Science
and Technological Program XKGF (2025) 009 (Hosted by Professor
Xiang Guoyong) and Guizhou Provincial Major Scientific and technological Program (Teacher Fan Lu Lu moderated).  
\end{acknowledgments}
\nocite{*}
\bibliographystyle{unsrt}
\bibliography{ref}
\end{document}